\documentclass[submission, Phys]{SciPost}

\usepackage[utf8]{inputenc}
\usepackage{hyperref}
\usepackage[dvipsnames]{xcolor}
\hypersetup{
    colorlinks,
    linkcolor={red!50!black},
    citecolor={blue!50!black},
    urlcolor={blue!80!black}
}
\usepackage{graphicx} 
\usepackage{amsmath,amssymb,amsthm,mathtools}
\usepackage{tikz} 
\usetikzlibrary{positioning}
\usetikzlibrary{arrows}
\usepackage{geometry}
\usepackage{contour}
\usepackage[normalem]{ulem}
\usepackage{moresize}
\usepackage{fp}
\usepackage{comment}
\usepackage{tikz-cd}
\usetikzlibrary{cd}

\contourlength{0.9pt}
\usepackage{tikz}
\usepackage{pgfplots}
\usepackage{subcaption} 

\usetikzlibrary{decorations.markings}

\usepackage{pgfgantt}

\newcommand{\be}{\begin{equation}}
\newcommand{\ee}{\end{equation}}
\def \tr{\operatorname{tr}}

\newcommand{\C}{\mathbb{C}}
\newcommand{\Z}{\mathbb{Z}}

\newcommand{\R}{\mathbb{R}}

\newcommand{\Gr}{\operatorname{Gr}}

\theoremstyle{definition}

\usepackage{bm}

\begin{document}

\begin{center}{\Large \textbf{
Classifying spaces and topological invariants of multifold band degeneracies\\
}}\end{center}

\begin{center}
Askar Iliasov$^*$\textsuperscript{1} and
Tom\'{a}\v{s} Bzdu\v{s}ek\textsuperscript{1}
\end{center}

\begin{center}
{\bf 1} Department of Physics, University of Zurich, Winterthurerstrasse 190, 8057 Zurich, Switzerland
\\
${}^\star$ {\small \sf askar.iliasov@physik.uzh.ch}
\end{center}

\section*{Abstract}
{\bf
While the topology of conventional band degeneracies is governed by homogeneous classifying spaces such as Grassmannians and flag manifolds, multifold band degeneracies cannot be described by any single homogeneous space. To overcome this limitation, we construct multifold classifying spaces across all ten Altland--Zirnbauer classes with local action of symmetries using stratification of matrix spaces. Generalized spectral flattening allows one to express the classifying spaces as diagrams of spaces glued from flag manifolds or other homogeneous spaces. We compute (co)homology groups and lowest nontrivial homotopy groups for a general multifold degeneracy in finite-band and stable regimes for classes $\mathrm{A}$ and $\mathrm{AII}$. For classes $\mathrm{AI}$ and $\mathrm{AIII}$, we focus on the classifying spaces describing the minimal multifold degeneracies. We express the corresponding topological charges as band invariants using characteristic classes and differential forms.
}

\vspace{10pt}
\noindent\rule{\textwidth}{1pt}
\tableofcontents\thispagestyle{fancy}
\noindent\rule{\textwidth}{1pt}
\vspace{10pt}

\section{Introduction}

The topological classification of band structures relies on identifying the classifying space of symmetry-allowed Hamiltonians. For gapped phases, such as topological insulators and superconductors, across the ten Altland--Zirnbauer (AZ) symmetry classes~\cite{Altland:1997}, spectral flattening retracts the space of Hamiltonians onto a single homogeneous space~\cite{Schnyder:2008,Kitaev:2009,Ryu:2010,Chiu:2016}. The same homogeneous spaces also describe minimal band degeneracies~\cite{Volovik:2003,Horava:2005,Zhao:2013} (twofold crossings, supplemented by Kramers or particle-hole doubling where required). In crystalline solids, these degeneracies form nodal points~\cite{Murakami:2007,Wan:2011,Young:2012,Armitage:2018}, nodal lines~\cite{Burkov:2011,Fang:2015,Bzdusek:2016}, and nodal surfaces~\cite{Agterberg:2017,Wu:2018}, with analogous realizations in photonic~\cite{Lu:2013,Lu:2015} and acoustic~\cite{Xiao:2015,He:2018} crystals. Such nodal manifolds give rise to anomalous electromagnetic responses~\cite{Nielsen:1983} and protected boundary modes such as Fermi arcs~\cite{Wan:2011,Xu:2015} and drumhead states~\cite{Heikkila:2011,Kim:2015}. The relation to gapped phases follows from a simple construction: for a given nodal manifold, one can enclose or link it with a sphere $S^\ell$ of appropriate dimension on which the relevant gap stays open. The topological characterization of the nodal manifold therefore reduces to that of a gapped Hamiltonian on $S^\ell$. For AZ symmetries with local action, namely those preserving the parameter vector $\boldsymbol{k}$ (whether $\boldsymbol{k}$ collects control parameters, or crystal momenta when symmetries are combined with spatial inversion), this classification of minimal nodal manifolds is complete across all ten classes~\cite{Zhao:2016,Bzdusek:2017}, yielding topological invariants including $\mathbb{Z}_2$ monopole charges~\cite{Fang:2015} and Pfaffian invariants~\cite{Agterberg:2017}.

This homogeneous-space picture naturally extends in the cases when multiple energy gaps stay open simultaneously. Spectral flattening then replaces single-gap Grassmannians with flag manifolds or related homogeneous spaces~\cite{Lim:2026}. This multigap setting supports non-Abelian frame charges, braiding of nodes across consecutive gaps, Euler and Pontryagin invariants, and delicate or fragile topological phases~\cite{Ahn:2019,Wu:2019,Bouhon:2020,Tiwari:2020,Bouhon:2020b,Nelson:2021,Lapierre:2021,Lim:2023,Davoyan:2024,Jankowski:2024,Jankowski:2024b,Jankowski:2025}. In parallel, multiband quantum geometry has been formulated through gauge-invariant spectral projector calculus~\cite{Avdoshkin:2025,Mitscherling:2025} and bundle gerbes, which express three-dimensional multigap invariants via Dixmier--Douady classes and tensor monopoles~\cite{Palumbo:2019,Jankowski:2026,Bzdusek:2026}.

In multiband systems, one can also go beyond minimal crossings and study higher-order, $k$-fold band degeneracies ($k \ge 3$ in Wigner--Dyson classes, supplemented by Kramers doubling where required), where several bands meet simultaneously. Prominent examples include multifold band crossings protected by crystalline symmetries~\cite{Heikkila:2015,Yang:2014,Wieder:2016,Bradlyn:2016,Zhu:2016,Lenggenhager:2021,Lenggenhager:2022,Yu:2022}, which have been realized experimentally~\cite{Lv:2017,Ma:2018,Rao:2019,Sanchez:2019,Schroter:2019,Schroter:2020}. By contrast, generic $k$-fold degeneracies stabilized solely by local AZ symmetries were examined only recently~\cite{Iliasov:2026,Frank:2026}. Across all ten AZ classes with local symmetries, their codimension grows quadratically with $k$~\cite{Iliasov:2026} (unlike the linear scaling of non-Hermitian multifold exceptional points~\cite{Wojcik:2020,Delplace:2021,Yoshida:2025,Yoshida:2026}), so that realizing multifold degeneracies requires higher-dimensional parameter spaces built from crystal momenta combined with tuning parameters, adiabatic pumping~\cite{Kraus:2012,Lohse:2018,Zilberberg:2018}, or synthetic dimensions~\cite{Celi:2014,Yuan:2018,Ozawa:2019,Wang:2020}.

Unlike the single-gap and multigap settings, a general $k$-fold band degeneracy admits no description in terms of a single homogeneous space. All homogeneous classifying spaces require the relevant gaps to stay open, whereas a $k$-fold band degeneracy lies at the intersection of lower-fold degeneracy loci on which energy gaps can close. Because these lower-fold loci intersect every enclosing sphere $S^{\ell}$, no spectral gap remains open over all of $S^{\ell}$ in general case, and the restricted Hamiltonian cannot be flattened onto any homogeneous space. In minimal $k$-band models, removing the single $k$-fold point from the traceless matrix space leaves a sphere $S^{\ell}$ carrying an integer winding number $\pi_{\ell}(S^{\ell}) \cong \mathbb{Z}$, and our companion paper~\cite{Iliasov:2026} analyzed these minimal models across all ten classes through the linking of lower-fold nodal manifolds on $S^{\ell}$. Once additional bands are included, however, this identification breaks down, leaving open the question of how to construct multifold classifying spaces for arbitrarily many bands and how to extract global band-bundle invariants from their topology.

In this work, we therefore construct the classifying spaces $M$ of multifold band degeneracies across local AZ symmetry classes using homogeneous multigap spaces as building blocks, and we analyze their topology in both the finite-band case and the limit of an infinite number of bands. Using the spectral stratification of symmetry-constrained matrix spaces~\cite{Arnold:1995,Pinter:2024}, we decompose the matrix space into eigenvalue degeneracy cells carrying symmetry-adapted homogeneous spaces (typically flag manifolds), glued along cell boundaries by gap-closing projections. In mathematics, this eigenvalue-multiplicity stratification has been used to study the geometry of degenerate-eigenvalue loci and the cohomology of spaces of Hermitian and real symmetric matrices with nondegenerate eigenvalues via Alexander maps, spectral sequences, and order-complex resolutions~\cite{Arnold:1995,Shapiro:1995,Vassiliev:1999,Vassiliev:2003,Breiding:2018}. Analogous stratification of non-Hermitian matrices have been also studied~\cite{Arnold:1971,Edelman:1997,Edelman:1999} and applied to eigenvalue degeneracies of non-Hermitian Hamiltonians and their topological invariants~\cite{Konig:2026,Mailybaev:2005,Starkov:2026,Hu:2023}, including $\mathcal{PT}$-symmetric ones~\cite{Yang:2024}. In our band-theory setting, the stratification of Hermitian matrices extends directly to all ten local AZ symmetry classes and to spaces that forbid only a specified $k$-fold degeneracy while keeping lower-fold crossings allowed. Removing the forbidden $k$-fold strata and applying generalized spectral flattening retracts $M$ onto a compact topological space constructed from glued homogeneous spaces: a double mapping cylinder for minimal multifold degeneracies and a mapping simplex for general $k$-fold degeneracies.

We compute (co)homology of the constructed classifying spaces via the Mayer--Vietoris exact sequence and extract the lowest nontrivial homotopy groups using the van Kampen and Hurewicz theorems~\cite{Hatcher}. For arbitrary $k$ in classes $\mathrm{A}$ and $\mathrm{AII}$, and for fourfold zero-energy degeneracies in class $\mathrm{AIII}$, the integral cohomology is torsion-free, and the lowest homotopy group remains $\mathbb{Z}$ independent of the number of bands. In class $\mathrm{AI}$, $\mathbb{Z}_2$-torsion obstructs a cohomology calculation with integer coefficients. Nevertheless, combining real and mod-$2$ Mayer--Vietoris sequences establishes a stable integer charge for triple degeneracies, while Alexander duality shows that invariants can become unstable for higher $k$. Finally, representing the lowest cohomology generators by differential forms gives explicit band invariants in terms of Berry connections, curvatures, and winding invariants.

The remainder of this paper is organized as follows. In Sec.~\ref{sec:setup}, we formulate our general strategy, relating the defect-complement classifying space to homotopy groups, cohomology pullbacks, spectral stratifications, and the Mayer--Vietoris sequence.  In Sec.~\ref{sec:class_A}, we analyze class $\mathrm{A}$ in detail: we start with triple degeneracies as the simplest multifold example, then study the stable limit of infinitely many bands and generalize to arbitrary $k$-fold degeneracies. We next treat classes $\mathrm{AII}$, $\mathrm{AI}$, and $\mathrm{AIII}$ in Secs.~\ref{sec:class_AII}--\ref{sec:class_AIII}. Class $\mathrm{AII}$ (Sec.~\ref{sec:class_AII}) follows class $\mathrm{A}$ directly, whereas for class $\mathrm{AI}$ (Sec.~\ref{sec:class_AI}) the necessity to use real flag manifolds complicates the integral cohomology, leading us to determine only the lowest homotopy group of triple degeneracies (alongside the $\mathbb{Z}_2$ cohomology, stable limit, and $k$-fold mapping simplex). In class $\mathrm{AIII}$ (Sec.~\ref{sec:class_AIII}), we treat zero-energy degeneracies, computing the cohomology of fourfold degeneracies, their stable limit, and the mapping simplex for higher-order degeneracies. For the remaining local symmetry classes (classes $\mathrm{BDI}$, $\mathrm{CII}$, $\mathrm{D}$, $\mathrm{C}$, $\mathrm{CI}$, and $\mathrm{DIII}$), we only outline the classifying-space constructions in Sec.~\ref{sec:remaining_classes} without carrying out cohomology calculations. In Sec.~\ref{sec:invariants}, we construct explicit differential-form invariants for the lowest homotopy group in classes $\mathrm{A}$, $\mathrm{AII}$, $\mathrm{AI}$, and $\mathrm{AIII}$, and we discuss the results and further perspectives in Sec.~\ref{sec:conclusion}. Supporting derivations are placed in Apps.~\ref{app:flag_cohomology}--\ref{app:AI_class}, while App.~\ref{app:alexander_duality} presents a complementary homology calculation via Alexander duality.

\section{General strategy}\label{sec:setup}
The topological classification of defects is essentially the study of topological invariants of the corresponding classifying space. Hence, the first step in finding the proper topological invariants is to determine the classifying space $M$. The underlying idea guiding all of our calculations is that defects form a subspace $\mathcal{M}_{\mathrm{def}}$ inside a larger total space $\mathcal{M}_{\mathrm{tot}}$. Removing the subspace of defects from the total space then yields the classifying space. In other words, the classifying space is the complement of the defect space in the total space,
\begin{equation}\label{eq:class_complement}
 M = \mathcal{M}_{\mathrm{tot}} \setminus \mathcal{M}_{\mathrm{def}}.
\end{equation}

To characterize a nodal manifold in a model with local symmetries, one first needs a map from a parameter space $\mathrm{BZ}$ (usually the Brillouin zone) to the space of matrices satisfying the given local symmetry conditions. Since our defects are band degeneracies in this matrix space, the total space $\mathcal{M}_{\mathrm{tot}}$ is the space of matrices subject to the relevant constraints such as local symmetries, and the defect subspace $\mathcal{M}_{\mathrm{def}}$ consists of matrices with the targeted degeneracies.

Accordingly, the global topological classification of a Hamiltonian avoiding the defect on a parameter space $\mathrm{BZ}$ can be formulated as studying the homotopy classes of maps to the classifying space, $[\mathrm{BZ}, M]$. However, such a full classification can be difficult and may even be unnecessary if one is interested only in a local property of a defect inside $\mathrm{BZ}$. In that case, one studies maps from spheres $S^d$ enclosing the defect in $\mathrm{BZ}$, which leads directly to the homotopy groups $\pi_d(M)$ of the classifying space. Even with this reformulation, the problem remains hard because homotopy groups are complicated to compute even for spaces as simple as spheres. Nevertheless, the lowest nontrivial homotopy groups can often be determined. Moreover, the cohomology groups of $M$ provide a partial answer to the classification of a topological defect because they are homotopy invariants.

Specifically, any continuous map $f \colon X \to M$ from a parameter manifold $X$ (such as $\mathrm{BZ}$ or an enclosing sphere $S^d$) induces a pullback homomorphism on cohomology,
\begin{equation}\label{eq:cohom_pullback}
 f^* \colon H^r(M; G) \longrightarrow H^r(X; G),
\end{equation}
for every degree $r$ and coefficient group $G$ (such as $\mathbb{Z}$, $\mathbb{R}$, or $\mathbb{Z}_2$). Since cohomology is homotopy-invariant~\cite{Hatcher}, homotopic maps $f_0 \simeq f_1$ induce the same pullback $f_0^* = f_1^*$, so $f^*\alpha \in H^r(X; G)$ is a topological invariant of $[f]$ for any class $\alpha \in H^r(M; G)$. This classification is only partial; however, because distinct homotopy classes can induce the same map in cohomology. Nevertheless, a practical advantage of cohomology invariants is that, over $\mathbb{R}$, de Rham's theorem~\cite{BottTu:1982} represents classes $\alpha \in H^r(M; \mathbb{R})$ by closed differential $r$-forms $\omega$. Their pullbacks $f^*\omega$ can be expressed directly in terms of Berry connections or spectral projectors, and integrating $f^*\omega$ over a closed oriented $r$-dimensional submanifold $C \subset X$ yields a computable, homotopy-invariant charge.

To determine the topology of $M$ explicitly across AZ symmetry classes with local action of symmetries, we represent the matrix space $\mathcal{M}_{\mathrm{tot}}$ through its spectral stratification~\cite{Arnold:1995,Pinter:2024}. Grouping matrices by their patterns of eigenvalue degeneracy decomposes $\mathcal{M}_{\mathrm{tot}}$ into cells, each carrying the homogeneous space, glued along cell boundaries. Removing $\mathcal{M}_{\mathrm{def}}$ deletes the forbidden $k$-fold degeneracy strata while leaving lower-fold degeneracies. Performing generalized spectral flattening then retracts $M$ onto a double mapping cylinder for minimal multifold degeneracies, and a mapping simplex for higher-order degeneracies.

Using this representation, we focus on two targets: the lowest nontrivial homotopy group $\pi_\ell(M)$ and the cohomology groups $H^*(M)$. Although homotopy groups are linked most directly to homology via the Hurewicz theorem~\cite{Hatcher} (giving $\pi_\ell(M) \cong H_\ell(M; \mathbb{Z})$ in the lowest nontrivial degree $\ell$ when $M$ is simply connected), cohomology is much easier to compute here because the corresponding homogeneous spaces have well-known cohomology rings. Moreover, by the universal coefficient theorem~\cite{Hatcher}, the lowest cohomology groups still detect the lowest integral homology and homotopy groups. One might also expect to obtain $\pi_\ell(M)$ more directly by other means, but cohomology also provides a systematic way to construct the corresponding band invariants. We therefore carry out our calculations primarily in cohomology, using the Mayer--Vietoris exact sequence~\cite{Hatcher} as our main computational tool.

In Sec.~\ref{sec:class_A}, we begin with class $\mathrm{A}$, where there are no additional symmetry constraints. The corresponding homogeneous spaces are complex flag manifolds, which are simply connected and have torsion-free cohomology concentrated in even degrees. Class $\mathrm{A}$ is therefore the cleanest setting to work through our construction. We then adapt the same approach to the other local AZ symmetry classes in Secs.~\ref{sec:class_AII}--\ref{sec:remaining_classes}, and construct explicit differential-form invariants from the resulting cohomology classes in Sec.~\ref{sec:invariants}.

\section{Class $\mathrm{A}$}\label{sec:class_A}
\subsection{Stratification structure and classifying space of triple degeneracies}

We consider the space of traceless $n\times n$ Hermitian matrices $\mathcal{M}_n$ (class $\mathrm{A}$) and the classifying spaces of $k$-fold degeneracies.\footnote{The traceless condition does not affect the subsequent analysis, but it is useful for analyzing minimal cases, where $k=n$.} Throughout the paper, we denote the classifying space of $k$-fold degeneracies in $\mathcal{M}_n$ by $M_n^{(k)}$, with the main focus on $M_n^{(3)}$. Sometimes we will omit all subscripts and indices, and just write $\mathcal{M}$ or $M$ whenever the context is clear.

The matrix space $\mathcal{M}_n$ naturally has a stratification structure induced by the cell decomposition of the space of ordered eigenvalues $\Lambda_n$, where to each cell one attaches the corresponding flag manifold. A convenient way to represent this stratification is to assign to each cell of the space of ordered eigenvalues an ordered partition of $n$ \cite{Pinter:2024, Arnold:1995}.

We describe this construction in detail. The space $\mathcal{M}_n$ can be seen as a vector space spanned by $n^2-1$ basis matrices, whose precise form depends on $n$. Each of the matrices can be written as a conjugation of the diagonal matrix of eigenvalues by the matrix formed by eigenvectors
\be
H=VDV^{-1},
\ee
where $D=\mathrm{diag}(\lambda_1,\lambda_2,\ldots, \lambda_n)$ and the matrix $V$ is an element of the unitary group $\mathrm{U}(n)$. In that way, we see that we can parametrize each matrix in $\mathcal{M}_n$ as a pair
\begin{equation*}
\bigl(\text{set of eigenvalues},\; \text{an element of } \mathrm{U}(n)\bigr).
\end{equation*}
There are several subtleties connected to the fact that this parametrization is not unique, because there are several groups that can act on the pair and leave the Hamiltonian $H$ unchanged.

The first subtlety is that the eigenvalues of $H$ have no intrinsic labeling and can be freely permuted. Once we choose a particular enumeration of the $n$ eigenvalues, they form a point $(\lambda_1, \lambda_2, \ldots, \lambda_n)$ in $\mathbb{R}^n$, with different enumerations related by the permutation group $S_n$. The actual space of eigenvalues is therefore the quotient $\Lambda_n = \mathbb{R}^n / S_n$. Geometrically, the action of $S_n$ divides $\mathbb{R}^n$ into $n!$ identical conical regions, and we can identify $\Lambda_n$ with one of them by fixing the ordering $\lambda_1 \ge \lambda_2 \ge \cdots \ge \lambda_n$ (which amounts to permuting the columns of $V$; also note that larger indices correspond to lower energies in this ordering). We should also note that the traceless condition requires $\sum^n_{i=1}\lambda_i=0$, so formally $\Lambda_n$ is the intersection of the conical region with the plane, but this condition will never be invoked in our analysis.

The second subtlety comes from the fact that the group $\mathrm{U}(n)$ does not specify the Hamiltonian uniquely. More precisely, whenever there is a degeneracy of eigenvalues of order $n_i$, there exists a subgroup $\mathrm{U}(n_i)\subset \mathrm{U}(n)$ that leaves the Hamiltonian $H$ unchanged. Therefore, in order to make the parameterization of Hamiltonians one-to-one, one has to make a proper quotient of the group $\mathrm{U}(n)$ by the group $\mathrm{U}(n_1)\times \mathrm{U}(n_2)\times\ldots \times \mathrm{U}(n_r)$, where $n_i$ denotes the degeneracy of the $i$th block of eigenvalues. One can note that the numbers $n_1$, $n_2$, $\ldots$, $n_r$ give an ordered integer partition of $n$. Thus, we denote the quotient space giving the correct parametrization, which is a flag manifold, as
\be
F (n_1,n_2,\ldots,n_r)=\frac{\mathrm{U}(n)}{\mathrm{U}(n_1)\times \mathrm{U}(n_2)\times\ldots \times \mathrm{U}(n_r)}.
\ee

The described construction induces the stratification of the matrix space $\mathcal{M}_n$. Nonetheless, to set the stage, we first focus on the induced stratification only on the space of ordered eigenvalues $\Lambda_n$. The space $\Lambda_n$ is decomposed into open cells, where each cell is a set of eigenvalues, with some of the eigenvalues being degenerate. The set of open cells is in one-to-one correspondence with the set of ordered integer partitions of $n$. Each of these open cells can be described by exactly one ordered partition, and for each ordered partition, there is an open cell in $\Lambda_n$. Moreover, the edges of an open cell are given by coarser partitions, and the dimensions of corresponding cells are given by the number of summands in a partition minus one (without the traceless condition, the dimension is equal to the number of summands). This construction fully describes the cell decomposition of $\Lambda_n$. 

The stratification of the matrix space becomes complete when we attach a corresponding flag manifold to each open cell in $\Lambda_n$. Each of these manifolds is also completely described by the ordered integer partition; therefore we can use partitions to describe the stratification of $\mathcal{M}_n$. The last step is to describe how the full strata (containing cells in $\Lambda_n$ and attached flag manifolds) are glued to each other along the boundaries of the cells in $\Lambda_n$. The answer is given by the construction intimately connected to \textit{mapping cylinder} \cite{Hatcher}, which has the following definition.
Let $f \colon A \to X$ be a continuous map between topological spaces.
  The \emph{mapping cylinder} of \(f\) is
  \be
    \operatorname{Cyl}(f)\;:=\;
    \bigl((A \times I)\,\sqcup\, X\bigr)\Big/\!\sim,
    \qquad (a,1)\sim f(a)\quad (a\in A).
  \ee
  Geometrically, we take the cylinder $A \times I$ and glue its ``top''
  boundary $A \times \{1\}$ to $X$ using the map $f$.
  The ``bottom'' boundary $A \times \{0\}$ remains a copy of $A$ \cite{Hatcher}.

We can adapt this definition to our case. For each cell in $\Lambda_n$, the attachment of its boundary faces is fixed by the cell structure of $\Lambda_n$. One can also note that the map from a flag manifold to another one formed by a coarser partition is continuous and is essentially a projection given by collapsing the bands with fixed eigenvectors. Therefore, we construct the total space by identifying a full edge (a cell in $\Lambda_n$ with attached flag manifold) with the image of the corresponding projection maps. This gives us the necessary topology.\footnote{More precisely, identifying equivalent pairs $(D,V)$ reproduces the exact topology of $\mathcal{M}_n$ because $\mathrm{U}(n)$ is compact; the continuous bijection from the quotient onto $\mathcal{M}_n$ is automatically a homeomorphism. The same holds after removing any defect locus $\Sigma \subset \Lambda_n$.}
Combining these ingredients, we obtain the stratification of $\mathcal{M}_n$ and are ready to study classifying spaces of degeneracy points by removing the corresponding degeneracy strata.

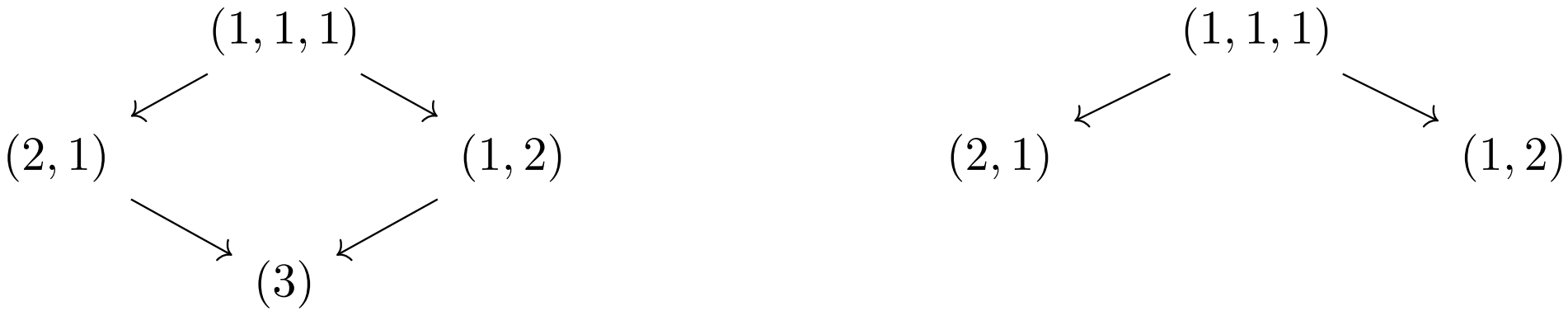
\begin{figure}[t]
\centering
\captionsetup{aboveskip=6pt, belowskip=0pt}
\captionsetup[subfigure]{skip=2pt}
\begin{subfigure}[t]{0.48\textwidth}
\centering
\begin{tikzcd}[row sep=small, column sep=small]
& (1,1,1) \arrow[dl] \arrow[dr] & \\
(2,1) \arrow[dr] & & (1,2) \arrow[dl] \\
& (3) &
\end{tikzcd}
\caption{Full stratification of $\Lambda_3$}
\label{fig:Lambda_3_strata}
\end{subfigure}
\hfill
\begin{subfigure}[t]{0.48\textwidth}
\centering
\begin{tikzcd}[row sep=small, column sep=scriptsize]
& (1,1,1) \arrow[dl] \arrow[dr] & \\
(2,1) & & (1,2) \\
& \phantom{(3)} &
\end{tikzcd}
\caption{Without $\lambda_1 = \lambda_2 = \lambda_3$}
\label{fig:Lambda_3_strata_tripledeg}
\end{subfigure}
\caption{Stratification of $\Lambda_3$. (a)~Full stratification of $\Lambda_3$, where arrows denote projections to adjacent strata of one dimension lower. (b)~Stratification of $\Lambda_3$ without the $3$-fold degeneracy, obtained by removing $(3)$ together with its incoming arrows.}
\label{fig:Lambda_3}
\end{figure}

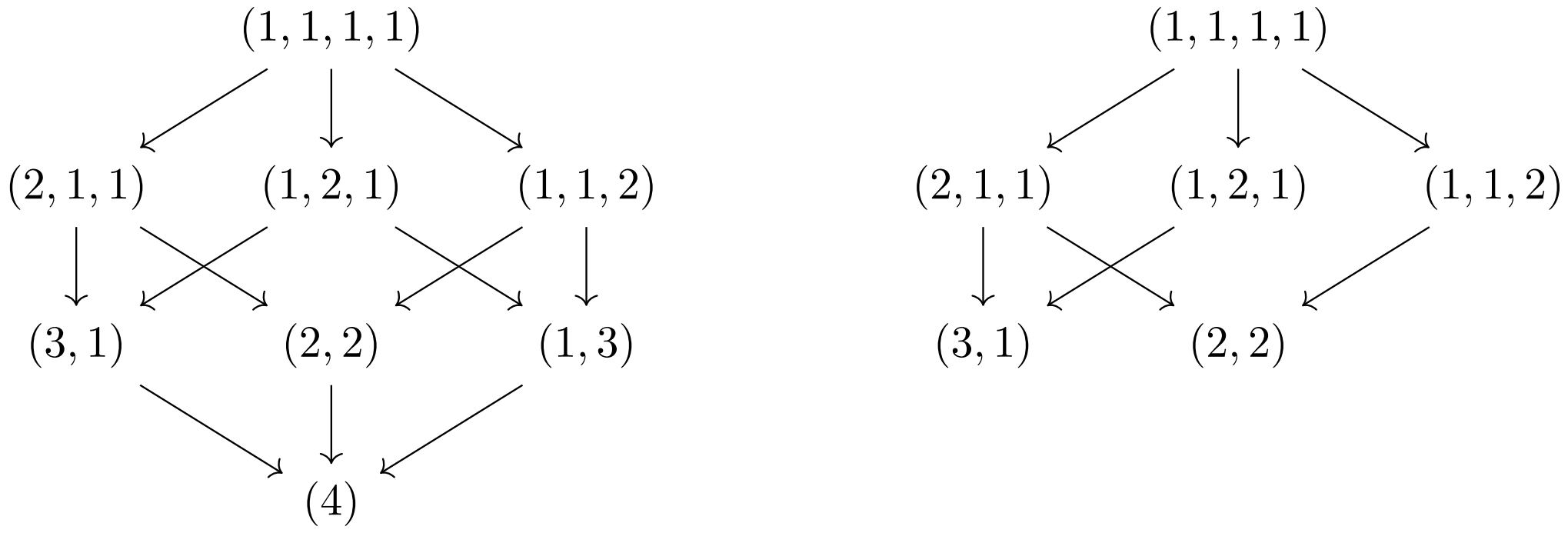
\begin{figure}[t]
\centering
\captionsetup{aboveskip=6pt, belowskip=0pt}
\captionsetup[subfigure]{skip=2pt}
\begin{subfigure}[t]{0.48\textwidth}
\centering
\begin{tikzcd}[column sep=small]
& (1,1,1,1) \arrow[dl] \arrow[d] \arrow[dr] & \\
(2,1,1) \arrow[dr] \arrow[d]
& (1,2,1) \arrow[dl] \arrow[dr]
& (1,1,2) \arrow[dl] \arrow[d] \\
(3,1) \arrow[dr]
& (2,2) \arrow[d]
& (1,3) \arrow[dl] \\
& (4) &
\end{tikzcd}
\caption{Full stratification of $\Lambda_4$}
\label{fig:Lambda_4_strata}
\end{subfigure}
\hfill
\begin{subfigure}[t]{0.48\textwidth}
\centering
\begin{tikzcd}[column sep=small]
& (1,1,1,1) \arrow[dl] \arrow[d] \arrow[dr] & \\
(2,1,1) \arrow[dr] \arrow[d]
& (1,2,1) \arrow[dl]
& (1,1,2) \arrow[dl] \\
(3,1)
& (2,2)
& \phantom{(1,3)} \\
& \phantom{(4)} &
\end{tikzcd}
\caption{Without $\lambda_2 = \lambda_3 = \lambda_4$}
\label{fig:Lambda_4_strata_tripledeg}
\end{subfigure}
\caption{Stratification of $\Lambda_4$. (a)~Full stratification of $\Lambda_4$. (b)~Stratification of $\Lambda_4$ without the $3$-fold degeneracy of the lower three bands ($\lambda_2 = \lambda_3 = \lambda_4$), obtained by removing $(1,3)$ and $(4)$ together with their incoming arrows.}
\label{fig:Lambda_4}
\end{figure}

To study the classifying spaces of triple degeneracies, we consider a few examples, which we illustrate with diagrams of partitions and the associated spaces,\footnote{In algebraic topology, such a collection of spaces linked by continuous maps is formally called a \emph{diagram of spaces}, and the topological space obtained by gluing them along these maps via mapping cylinders and higher-dimensional simplices is its \emph{homotopy colimit} (see Refs.~\citenum{Hatcher, BousfieldKan:1972,Welker:1999}). In particular, the double mapping cylinder of a diagram $A \leftarrow X \rightarrow B$ is rigorously its homotopy colimit $\operatorname{hocolim}(A \leftarrow X \rightarrow B)$ (also called a homotopy pushout). Throughout this paper, we omit the $\operatorname{hocolim}$ symbol for brevity and use the diagram and the space constructed from it interchangeably, when the context allows.} as shown in Figs.~\ref{fig:Lambda_3} and \ref{fig:Lambda_4}. Each partition $(n_1,n_2,\ldots,n_r)$ in the diagrams represents a stratum consisting of a pair: a cell in $\Lambda_n$ with degeneracies described by the partition, and the corresponding flag manifold $F(n_1,n_2,\ldots,n_r)$. By arrows, we denote only the maps to the neighboring cells of one dimension lower than a given cell in $\Lambda_n$. However, it is important to note that a given cell has as its neighbors all its descendants in the diagram. Throughout the paper we will use the notions of the diagrams and the spaces constructed from them interchangeably.

We begin with the minimal case of a triple degeneracy in the space of $3\times 3$ matrices. The four ordered partitions $(1,1,1)$, $(2,1)$, $(1,2)$, and $(3)$ are shown in Fig.~\ref{fig:Lambda_3_strata}. Removing the triple-degeneracy stratum $(3)$ leaves only the nondegenerate stratum $(1,1,1)$ together with the two boundary strata $(2,1)$ and $(1,2)$ as shown in Fig.~\ref{fig:Lambda_3_strata_tripledeg}. After normalizing the overall energy scale, the classifying space $M_3^{(3)}$ retracts directly onto the \textit{double mapping cylinder}, represented by the diagram
\be\label{eq:dmc_3band}
F(2,1) \leftarrow F(1,1,1) \rightarrow F(1,2).
\ee
Here, $F$ is a complex flag manifold, and the left and right arrows correspond to the two ways of merging $1+1+1$ bands into $2+1$ and $1+2$ bands, respectively. The double mapping cylinder is obtained as a union of two mapping cylinders $\operatorname{Cyl}\bigl(F(1,1,1)\rightarrow F(2,1)\bigr)$ and $\operatorname{Cyl}\bigl(F(1,1,1)\rightarrow F(1,2)\bigr)$ glued at their bottoms.

In the case of $4\times 4$ matrices, the diagram of the total matrix space is shown in Fig.~\ref{fig:Lambda_4_strata}. 
Without the strata $(1,3)$ and $(4)$, corresponding to the $3$-fold degeneracy of the lower three bands ($\lambda_2 = \lambda_3 = \lambda_4$), the matrix space has the stratification given in Fig.~\ref{fig:Lambda_4_strata_tripledeg} (note that the $3$-fold degeneracy $(3,1)$ of the upper three bands remains allowed). This diagram can be retracted to the diagram representing the double mapping cylinder\footnote{In Fig.~\ref{fig:Lambda_4_strata_tripledeg}, the ``square" spanned by vertices $(1,1,1,1)$, $(1,2,1)$, $(3,1)$, $(2,1,1)$ is retracted onto the edge $(2,1,1) \to (3,1)$, and similarly for one more square.}
\be
F(3,1)\leftarrow F(2,1,1)\rightarrow F(2,2).
\ee

\noindent
In the general case, the classifying space of a triple degeneracy takes the form
\be\label{eq:doblemapcyl}
M(l,m)\simeq \Bigl(F(l+1,m)\leftarrow F(l,1,m)\rightarrow F(l,m+1)\Bigr),
\ee
where we introduce notation $M(l,m)$ for the classifying space of the triple degeneracy $\lambda_l = \lambda_{l+1} = \lambda_{l+2}$, with $l+m+1=n$, where $n$ is the number of bands.

To see explicitly why the full stratification retracts onto the double mapping cylinder~\eqref{eq:doblemapcyl}, it is convenient to introduce the adjacent spectral gaps $\delta_i = \lambda_i - \lambda_{i+1} \ge 0$ ($i = 1,\ldots,n-1$). In standard single-gap topology, forbidding a twofold degeneracy requires $\delta_l > 0$ and allows one to perform spectral flattening: holding the eigenvectors fixed, one continuously shrinks all other gaps $\delta_i \to 0, \,i \neq l$ and normalizes $\delta_l = 1$, collapsing the classifying space onto the single Grassmannian. For the excluded triple degeneracy $\lambda_l = \lambda_{l+1} = \lambda_{l+2}$, the forbidden condition is instead $\delta_l + \delta_{l+1} = 0$, so every matrix in the classifying space satisfies $\delta_l + \delta_{l+1} > 0$. One can therefore perform a \emph{generalized spectral flattening}: holding the eigenvectors fixed, we continuously shrink all gaps outside the triple-degeneracy block ($\delta_i \to 0$ for $i \notin \{l, l+1\}$) and normalize $\delta_l + \delta_{l+1} = 1$. Since no closed gap is opened and $\delta_l + \delta_{l+1}$ stays positive throughout, this deformation stays inside the classifying space and collapses every stratum continuously onto one of the three subspaces of Eq.~\eqref{eq:doblemapcyl} according to which of the two internal gaps remain open. Strata with $\delta_l = 0$ and $\delta_{l+1} > 0$ collapse onto $(l+1,m)$, strata with $\delta_l > 0$ and $\delta_{l+1} = 0$ collapse onto $(l,m+1)$, and strata with both $\delta_l > 0$ and $\delta_{l+1} > 0$ collapse onto $(l,1,m)$.

\begin{figure}[t]
\centering
\includegraphics[width=0.92\textwidth]{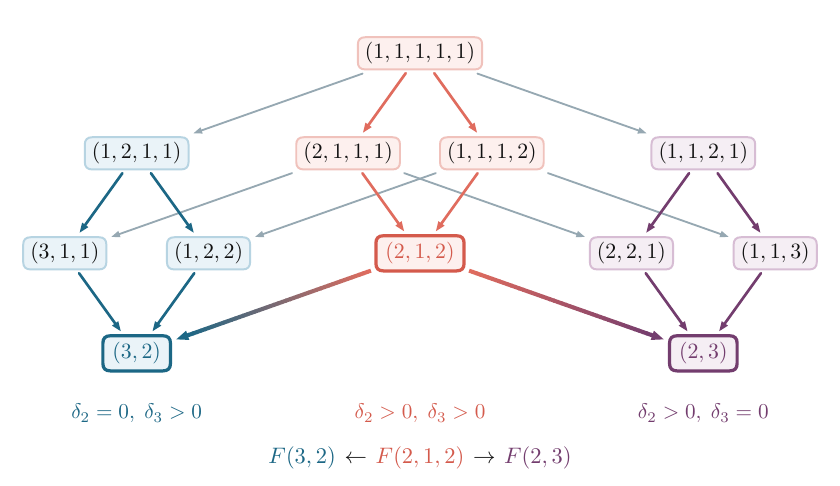}
\caption{Stratification diagram of $\Lambda_5$ without the middle $3$-fold degeneracy $\lambda_2 = \lambda_3 = \lambda_4$. Rows are ordered by cell dimension in $\Lambda_5$ (which is equivalent to the number of blocks in the partition minus one), and the partitions are grouped and colored by the subspace of the double mapping cylinder onto which they collapse under generalized spectral flattening.}
\label{fig:fiveband_flattening}
\end{figure}

In terms of the stratification diagram, one can also view this retraction directly as follows [illustrated for $n = 5$ and $(l,m) = (2,2)$ in Fig.~\ref{fig:fiveband_flattening}]: the strata corresponding to the partitions $(l+1,m)$ and $(l,m+1)$ are the only strata at the bottom of the diagram, and the only stratum of one dimension higher that has both of these strata as its descendants is $(l,1,m)$. Under the generalized spectral flattening, all other cells with $3$ blocks are mapped to one of the two bottom cells with $2$-blocks, and all finer partitioned cells are mapped directly to one of the corresponding strata of the double mapping cylinder.

\subsection{Fundamental group  of classifying space of triple degeneracies}\label{sec:class_A_pi1}

To find the fundamental group of a double mapping cylinder $M$ corresponding to the classifying space of a triple degeneracy, we can use the van Kampen theorem \cite{Hatcher}. The theorem states that if a space $X$ can be represented as a union of two subspaces $A$ and $B$ with path-connected non-empty intersection, then the fundamental group of $X$ is the free product of $\pi_1(A)$ and $\pi_1(B)$ with amalgamation over $\pi_1(A\cap B)$\footnote{Given two group presentations $G_i = \langle S_i \mid R_i \rangle$ (with generators $S_1, S_2$ and relators $R_1, R_2$) and homomorphisms $\phi_i \colon H \to G_i$, the amalgamated free product is $G_1 *_H G_2 = \langle S_1, S_2 \mid R_1, R_2, R_H \rangle$, where $R_H = \{\phi_1(h)\,\phi_2(h)^{-1} : h \in H\}$ imposes $\phi_1(h) = \phi_2(h)$~\cite{Hatcher}. Here $\phi_1, \phi_2$ are induced by the inclusions of $A \cap B$ into $A$ and $B$.}
\be\label{eq:van_Kampen}
\pi_1(X)=\pi_1(A)*_{\pi_1(A\cap B)}\pi_1(B).
\ee

A convenient division of the double mapping cylinder $M$ into regions $A$ and $B$ can be done as follows. The region $A$ is given by the first mapping cylinder $F(l+1,m)\leftarrow F(l,1,m)$, the region $B$ is given by the second mapping cylinder $F(l,1,m)\rightarrow F(l,m+1)$, and these regions have a nontrivial intersection at the base of the corresponding mapping cylinders. The regions $A$, $B$ and their intersection $A\cap B$ are homotopically equivalent to the corresponding flag manifolds.

The van Kampen theorem gives us the trivial fundamental group for the classifying spaces of triple degeneracies of class $\mathrm{A}$, because the fundamental groups of $A \simeq F(l+1,m)$ and $B \simeq F(l,m+1)$ are trivial. Intuitively one can argue it as follows. Any complex Grassmannian can be written as
\begin{equation*}
F(r, n-r) = \frac{\mathrm{SU}(n)}{\mathrm{S}\bigl(\mathrm{U}(r) \times \mathrm{U}(n-r)\bigr)}.
\end{equation*}
Since $\mathrm{SU}(n)$ is simply connected and the stabilizer $\mathrm{S}(\mathrm{U}(r)\times\mathrm{U}(n-r))$ is path-connected, any closed loop in the quotient lifts to a path in $\mathrm{SU}(n)$ whose endpoints can be joined inside the stabilizer to form a contractible loop; formally, this follows from the homotopy long exact sequence of the fibration~\cite{Hatcher}.

Because $\pi_1(A)=0$ and $\pi_1(B)=0$, their free product with amalgamation in Eq.~\eqref{eq:van_Kampen} is also trivial
\be
\pi_1(M)=0.
\ee

\subsection{(Co)homology groups of classifying space of triple degeneracies}\label{sec:class_A_cohomology}

To find the cohomology groups of the double mapping cylinder $M = M(l,m)$ in Eq.~\eqref{eq:doblemapcyl}, we use the Mayer--Vietoris exact sequence with the same division $M = A \cup B$ as in the van Kampen calculation. Throughout this subsection, all cohomology and homology groups are taken with integer coefficients $\mathbb{Z}$. In cohomology, the Mayer--Vietoris sequence takes the form~\cite{Hatcher}
\begin{align}
 0 &\longrightarrow H^0(M)
    \xrightarrow{\;(j_A^*,\, j_B^*)\;} H^0(A) \oplus H^0(B)
    \xrightarrow{\;u^* - v^*\;} H^0(A \cap B)
    \xrightarrow{\;\delta\;} H^1(M)
    \longrightarrow \cdots \nonumber\\
 \cdots &\longrightarrow H^i(M)
    \xrightarrow{\;(j_A^*,\, j_B^*)\;} H^i(A) \oplus H^i(B)
    \xrightarrow{\;u^* - v^*\;} H^i(A \cap B)
    \xrightarrow{\;\delta\;} H^{i+1}(M)
    \longrightarrow \cdots ,
 \label{eq:A_MV_cohom}
\end{align}
where $u \colon A \cap B \hookrightarrow A$, $v \colon A \cap B \hookrightarrow B$, $j_A \colon A \hookrightarrow M$, and $j_B \colon B \hookrightarrow M$ are the natural inclusions, and $\delta$ is the connecting homomorphism.\footnote{The connecting homomorphism is so named because it connects (co)homology groups of adjacent degrees and links the three-term exact sequences at each degree into a single long exact sequence, such as the Mayer--Vietoris sequence.} Here $(j_A^*, j_B^*)(\gamma) = (j_A^* \gamma, j_B^* \gamma)$ and $(u^* - v^*)(\alpha, \beta) = u^* \alpha - v^* \beta$. The subspaces $A$, $B$, and $A \cap B$ can be replaced by the homotopically equivalent flag manifolds $A \simeq F(l+1, m)$, $B \simeq F(l, m+1)$, and $A \cap B \simeq F(l, 1, m)$. Under these equivalences, $u$ and $v$ correspond to the forgetful projections $u \colon F(l, 1, m) \to F(l+1, m)$ and $v \colon F(l, 1, m) \to F(l, m+1)$, which close the upper and lower internal gaps, respectively.

Class $\mathrm{A}$ is particularly convenient for analysis because every complex flag manifold admits a cell decomposition consisting solely of even-dimensional cells~\cite{Borel:1953,Fulton:1997}. As a result, its odd integral (co)homology groups vanish, while its even groups are free abelian and completely determined by the Betti numbers $\beta_{2i}(F) = \operatorname{rank} H^{2i}(F)$. It is therefore convenient to work with the generating function of Betti numbers, the Poincaré polynomial~\cite{Hatcher}
\begin{equation*}
 P_X(t) = \sum_{d \ge 0} \beta_d(X)\, t^d.
\end{equation*}
For any complex partial flag manifold $F(n_1, \ldots, n_r)$ with $\sum_{j=1}^r n_j = n$, the Poincaré polynomial is given by a $q$-multinomial coefficient with $q = t^2$ (see App.~\ref{app:flag_cohomology})
\begin{equation}\label{eq:pp_flags}
 P_{F(n_1,\ldots,n_r)}(t) = \frac{[n]!_{t^2}}{\prod_{j=1}^{r} [n_j]!_{t^2}},
\end{equation}
where we use the $q$-analogs of integers and factorials,
\begin{align}\label{eq:r_factorials}
 [x]_q &= \frac{1 - q^x}{1 - q} = 1 + q + \cdots + q^{x-1}, \\
 [x]!_q &= \prod_{j=1}^{x} [j]_q = (1 + q)(1 + q + q^2)\cdots(1 + q + \cdots + q^{x-1}),
\end{align}
with the convention $[0]!_q = 1$.

Before proceeding with the calculation, let us note two important facts. First, since the odd cohomology groups of $A$, $B$, and $A \cap B$ vanish, the Mayer--Vietoris sequence splits into independent four-term exact sequences for each $i \ge 0$:
\begin{equation}\label{eq:A_MV_fourterm}
 0 \longrightarrow H^{2i}(M)
   \xrightarrow{\;(j_A^*,\, j_B^*)\;} H^{2i}(A) \oplus H^{2i}(B)
   \xrightarrow{\;u^* - v^*\;} H^{2i}(A \cap B)
   \xrightarrow{\;\delta\;} H^{2i+1}(M)
   \longrightarrow 0.
\end{equation}
In Eq.~\eqref{eq:A_MV_fourterm}, the cohomology groups of $A$, $B$, and $A \cap B$ are the free abelian groups $\mathbb{Z}^{\beta_{2i}(A)}$, $\mathbb{Z}^{\beta_{2i}(B)}$, and $\mathbb{Z}^{\beta_{2i}(A \cap B)}$.

Second, the map $u^* - v^* \colon H^{2i}(A) \oplus H^{2i}(B) \to H^{2i}(A \cap B)$ is injective for every $i > 0$. The idea behind this statement is the following. The cohomology ring of the flag manifolds is generated by Chern classes of the band blocks, subject to the triviality of the total $n$-band bundle (see App.~\ref{app:flag_cohomology}). On $A \cap B \simeq F(l, 1, m)$, the bands split into three blocks $E_l \oplus L \oplus E_m$, where $E_l, E_m$ and $L$ are the quotient complex bundles of the flag manifold with ranks $l,m$ and $1$ respectively. On $A \simeq F(l+1, m)$, the Whitney sum relation $c(E_{l+1})\,c(E_m) = 1$ allows us to generate $H^*(A)$ solely by the Chern classes of $E_m$, and likewise, $H^*(B)$ is generated by the Chern classes of $E_l$. Because $E_l$ and $E_m$ are separated from each other, the two subrings in $H^*(A \cap B)$ share no nontrivial classes in positive degrees, making $u^* - v^*$ injective for all $i > 0$. To make this argument rigorous, one should also check that ring generators under the projection also define the cohomology group generators at each degree, which can be done by explicitly constructing the basis of cohomology groups. We discuss the construction of such a basis in App.~\ref{app:schubert_basis}.

We can now evaluate Eq.~\eqref{eq:A_MV_fourterm} degree by degree. For $i = 0$, the spaces $A$, $B$, and $A \cap B$ are path-connected, so their zeroth cohomology groups are all isomorphic to $\mathbb{Z}$ and Eq.~\eqref{eq:A_MV_fourterm} becomes
\begin{equation*}
 0 \longrightarrow H^0(M)
   \xrightarrow{\;(j_A^*,\, j_B^*)\;} \mathbb{Z} \oplus \mathbb{Z}
   \xrightarrow{\;u^* - v^*\;} \mathbb{Z}
   \xrightarrow{\;\delta\;} H^1(M)
   \longrightarrow 0.
\end{equation*}
Here $u^* - v^*$ acts as $(\alpha, \beta) \mapsto \alpha - \beta$, which maps onto $\mathbb{Z}$ with kernel given by the diagonal subgroup $\{(\alpha, \alpha) : \alpha \in \mathbb{Z}\} \cong \mathbb{Z}$. Exactness therefore yields $H^0(M) \cong \mathbb{Z}$ and $H^1(M) = 0$. This confirms that $M$ has a single connected component and agrees with $\pi_1(M) = 0$ from Sec.~\ref{sec:class_A_pi1}.

For $i > 0$, the middle map $u^* - v^*$ in Eq.~\eqref{eq:A_MV_fourterm} is injective, so its kernel vanishes. By exactness, the image of $(j_A^*, j_B^*)$ is $0$. Since exactness at $H^{2i}(M)$ also forces $(j_A^*, j_B^*)$ to be injective, we obtain $H^{2i}(M) = 0$. Equation~\eqref{eq:A_MV_fourterm} thus reduces to the short exact sequence
\begin{equation*}
 0 \longrightarrow \mathbb{Z}^{\beta_{2i}(A)} \oplus \mathbb{Z}^{\beta_{2i}(B)}
   \xrightarrow{\;u^* - v^*\;} \mathbb{Z}^{\beta_{2i}(A \cap B)}
   \xrightarrow{\;\delta\;} H^{2i+1}(M)
   \longrightarrow 0.
\end{equation*}
Exactness identifies $H^{2i+1}(M)$ with the free quotient group\footnote{Over $\mathbb{Z}$, injectivity of $u^* - v^*$ fixes the rank of $H^{2i+1}(M)$ but could still leave finite torsion in the quotient (just as $\mathbb{Z} \xrightarrow{\times 2} \mathbb{Z}$ has cokernel $\mathbb{Z}_2$). Because $u^* H^{2i}(A)$ and $v^* H^{2i}(B)$ are spanned by disjoint subsets of the basis of so-called \textit{Schubert polynomials} for $H^{2i}(A \cap B)$ (Refs.~\cite{Bernstein:1973,Fulton:1997,Manivel:2001}, see also App.~\ref{app:schubert_basis}), their sum is a direct summand of $H^{2i}(A \cap B)$ and no torsion arises.}
\begin{equation}\label{eq:A_triple_quotient}
 H^{2i+1}(M)
 \cong \frac{H^{2i}(A \cap B)}{u^* H^{2i}(A) \oplus v^* H^{2i}(B)},
 \qquad i > 0,
\end{equation}
which therefore takes the form
\begin{equation*}
 H^{2i+1}(M) \cong \mathbb{Z}^{\beta_{2i}(A \cap B) - \beta_{2i}(A) - \beta_{2i}(B)},
 \qquad i > 0.
\end{equation*}
Because all integral cohomology groups of $M$ are finitely generated and torsion-free, the universal coefficient theorem~\cite{Hatcher} implies that $H_d(M) \cong H^d(M)$ in every degree $d \ge 0$. Both the cohomology and homology groups of $M$ are therefore completely determined by its Poincaré polynomial. Combining the $i = 0$ and $i > 0$ results yields
\begin{equation}\label{eq:pp_triple}
 P_M(t) = 1 + t\Bigl[1 + P_{F(l,1,m)}(t) - P_{F(l+1,m)}(t) - P_{F(l,m+1)}(t)\Bigr],
\end{equation}
where the $+1$ inside the brackets cancels the degree-$0$ constant terms from the three flag polynomials so that $\beta_1(M) = 0$.

Let us check how Eq.~\eqref{eq:pp_triple} works in the simplest case of $n = 3$ bands ($l = m = 1$). From Eq.~\eqref{eq:pp_flags}, the flag-manifold Poincaré polynomials are
\begin{align*}
 P_{F(1,1,1)}(t) &= \frac{[3]!_{t^2}}{[1]!_{t^2}[1]!_{t^2}[1]!_{t^2}} = (1 + t^2)(1 + t^2 + t^4) = 1 + 2t^2 + 2t^4 + t^6, \\
 P_{F(2,1)}(t) = P_{F(1,2)}(t) &= \frac{[3]!_{t^2}}{[2]!_{t^2}[1]!_{t^2}} = \frac{(1 + t^2)(1 + t^2 + t^4)}{1 + t^2} = 1 + t^2 + t^4.
\end{align*}
Substituting these into Eq.~\eqref{eq:pp_triple} gives
\begin{equation*}
 P_{M(1,1)}(t) = 1 + t\Bigl[2 + 2t^2 + 2t^4 + t^6 - 2(1 + t^2 + t^4)\Bigr] = 1 + t^7,
\end{equation*}
which is the Poincaré polynomial of the sphere $S^7$, as expected since removing the single triple degeneracy $H = 0$ from $\mathcal{M}_3 \cong \mathbb{R}^8$ leaves $\mathcal{M}_3 \setminus \{0\} \simeq S^7$~\cite{Iliasov:2026}.

Now let us turn to the general case and show that the lowest nontrivial (co)homology group is always $H^7(M) \cong H_7(M) \cong \mathbb{Z}$, independently of $l$ and $m$. Note first that reversing the sign of the Hamiltonian ($H \mapsto -H$) exchanges the upper and lower band blocks, so $P_{M(l,m)}(t) = P_{M(m,l)}(t)$. To compare $P_{M(l,m)}(t)$ with $P_{M(l-1,m)}(t)$ for $l \ge 2$ and $m \ge 1$, we use the identity
\begin{equation*}
 \frac{[n]!_q}{[a]!_q\,[b]!_q} - \frac{[n-1]!_q}{[a-1]!_q\,[b]!_q}
 = \frac{[n-1]!_q}{[a]!_q\,[b]!_q}\bigl([n]_q - [a]_q\bigr)
 = q^a\,[n-a]_q\,\frac{[n-1]!_q}{[a]!_q\,[b]!_q},
 \qquad 1 \le a \le n - 1.
\end{equation*}
Applying this identity to each of the three flag-manifold terms in Eq.~\eqref{eq:pp_triple} with $q = t^2$ and $n = l + m + 1$, we obtain
\begin{align*}
 P_{M(l,m)}(t) - P_{M(l-1,m)}(t)
 &= t\,\frac{[n-1]!_{t^2}}{[l]!_{t^2}\,[m]!_{t^2}}\Bigl(t^{2l} [m+1]_{t^2} - t^{2l}\Bigr)
    - t^{2(l+1)+1}\,\frac{[n-1]!_{t^2}}{[l+1]!_{t^2}\,[m-1]!_{t^2}} \\
 &= t^{2(l+1)+1}\,\frac{[n-1]!_{t^2}}{[l]!_{t^2}\,[m-1]!_{t^2}}
    -t^{2(l+1)+1}\,\frac{[n-1]!_{t^2}}{[l+1]!_{t^2}\,[m-1]!_{t^2}} \\
 &= t^{2(l+2)+1}\,[l]_{t^2}\,\frac{[n-1]!_{t^2}}{[l+1]!_{t^2}\,[m-1]!_{t^2}}.
\end{align*}
In the second and third equalities we used $[r + 1]_q - 1 = q[r]_q$ for $r = m$ and $r = l$, respectively. The preceding equation gives us the exact recurrence
\begin{equation}\label{eq:A_poincare_recurrence}
 P_{M(l,m)}(t)
 = P_{M(l-1,m)}(t)
 + t^{2l+5}\,[l]_{t^2}\,\frac{[n-1]!_{t^2}}{[l+1]!_{t^2}\,[m-1]!_{t^2}},
 \qquad l \ge 2,\; m \ge 1.
\end{equation}
Here the $t^2$-binomial factor is the Grassmannian Poincaré polynomial $P_{F(l+1,m-1)}(t)$. The outmost right term is therefore a polynomial in $t^2$ with constant term $1$, so
\begin{equation*}
 P_{M(l,m)}(t) = P_{M(l-1,m)}(t) + \mathcal{O}(t^{2l+5}),
\end{equation*}
where $\mathcal{O}(t^r)$ denotes a polynomial whose lowest nonzero degree is at least $r$.

For every $l \ge 2$, we have $2l + 5 > 7$, so the terms through $t^7$ are identical for $M(l, m)$ and $M(l - 1, m)$. By the symmetry $P_{M(l,m)}(t) = P_{M(m,l)}(t)$, the same holds when decreasing $m$. Iterating down to the minimal three-band result $P_{M(1,1)}(t) = 1 + t^7$, we conclude that the Poincaré polynomial of the classifying space of triple degeneracies always takes the form
\begin{equation}\label{eq:P_M3}
 P_{M(l,m)}(t) = 1 + t^7 + \mathcal{O}(t^9)
\end{equation}
for all $l, m \ge 1$.

Since the cohomology groups of $M$ are torsion-free with $H_d(M) \cong H^d(M)$, Eq.~\eqref{eq:P_M3} yields $H_d(M) = 0$ for $0 < d < 7$ and $H_7(M) \cong \mathbb{Z}$. Combining this with $\pi_1(M) = 0$ from Sec.~\ref{sec:class_A_pi1}, the Hurewicz theorem gives
\begin{equation*}
 \pi_7(M) \cong \mathbb{Z},
\end{equation*}
which is a stable topological invariant independent of the position of the excluded triple degeneracy.

\subsection{Stable limit of infinite number of bands}\label{sec:A_stable_limit}

We now ask if it is possible to directly study the stable limit of an infinite number of bands above and below the triple degeneracy. As before, we write $M(l,m)$ for the classifying space with excluded the triple degeneracy $\lambda_l=\lambda_{l+1}=\lambda_{l+2}$.

We first take the formal limit of the generating function in Eq.~\eqref{eq:pp_triple}. For convenience, using Eq.~\eqref{eq:r_factorials}, we can rewrite the Poincaré polynomial for the flag manifolds as 
\begin{equation*}
    P_{F(l+1,m)}(t)=\frac{\varphi_{l+m+1}(t)}{\varphi_m(t)\varphi_{l+1}(t)},\,    P_{F(l,m+1)}(t)=\frac{\varphi_{l+m+1}(t)}{\varphi_{m+1}(t)\varphi_l(t)},\,  P_{F(l,1,m)}(t)= \frac{\varphi_{l+m+1}(t)}{\varphi_m(t)\varphi_1(t)\varphi_{l}(t)}
\end{equation*}
where we introduce the partial Euler product $\varphi_k(t)=\prod^k_{j=1}(1-t^{2j})$. If both $l$ and $m$ tend to infinity, the middle flag has limiting series $1/[(1-t^2)\varphi_\infty(t)]$, while each endpoint has series $1/\varphi_\infty(t)$. Consequently, using Eq.~\eqref{eq:pp_triple}, we obtain the Poincaré series in the stable limit
\begin{align} \label{eq:A_stable_series}
 P_\infty(t)
 &=1+t\left[1+\frac{2t^2-1}{(1-t^2)\varphi_\infty(t)}\right]
=1+t^7+2t^9+5t^{11}+8t^{13}+\mathcal{O}(t^{15}).
\end{align}

To give this limit of the generating function a topological meaning by constructing an actual classifying space of a triple degeneracy with the infinite number of bands, we determine the limiting spaces by first increasing $m$ at fixed $l$, and then increasing $l$. For the flag manifolds, we use their definition as sequence of vector subspaces of a larger vector space. We can write the spaces at the end of the double mapping cylinder as Grassmannians
\begin{equation}\label{eq:A_endpoint_grassmannians}
 F(l+1,m)=\Gr_{l+1}(\C^{l+m+1}),\qquad
 F(l,m+1)=\Gr_l(\C^{l+m+1}).
\end{equation}
Increasing $m$ enlarges the ambient vector space while leaving the rank of the selected eigenspace fixed. The resulting infinite Grassmannian is the standard model of the classifying space for rank-$r$ complex bundles \cite{May:1999}
\begin{equation}\label{eq:A_BU_grassmannian}
B\mathrm{U}(r)=\varinjlim_{N\to\infty}\Gr_r(\C^N),
\end{equation}
where $\varinjlim$ denotes the direct limit.\footnote{For a nested sequence of spaces $X_1 \subset X_2 \subset \cdots$ (here the inclusions $\Gr_r(\C^N) \hookrightarrow \Gr_r(\C^{N+1})$), the direct (or inductive) limit $X=\varinjlim_{N\to\infty} X_N$ is their union $\bigcup_N X_N$ endowed with the topology in which a subset is closed if and only if its intersection with each $X_N$ is closed. For the inclusions of manifolds and CW complexes considered here, it implies that any continuous map from a compact space to $X$ factors through some $X_N$.} 
Thus the two endpoint flag manifolds become $B\mathrm{U}(l+1)$ and $B\mathrm{U}(l)$, respectively.

The middle flag manifold $F(l,1,m)$ retains the splitting between the upper block and the middle line. To see how this changes the limit, we first denote the tautological quotient bundles of the flag manifold as $(E_l,L,E_m)$, and then choose an orthonormal basis $u_1,\ldots,u_l$ of $E_l$ with a unit vector $u_{l+1}$ spanning $L$. Together they form an $(l+1)$-frame in $\C^n$, with $n=l+m+1$. The space of these frames is the complex Stiefel manifold and we write
\begin{equation}\label{eq:A_Stiefel_frames}
 \mathrm{V}_{l+1}(\C^n)=\frac{\mathrm{U}(n)}{\mathrm{U}(m)},\qquad
 F(l,1,m)=\frac{\mathrm{V}_{l+1}(\C^n)}{\mathrm{U}(l)\times \mathrm{U}(1)}.
\end{equation}
Here $\mathrm{U}(m)$ rotates the complementary subspace without changing the frame.

For fixed $l$, the infinite frame space $\mathrm{V}_{l+1}(\C^\infty)$ is contractible~\cite{Husemoller:1994,May:1999}. Intuitively, it consists of orthonormal $(l+1)$-frames whose vectors have only finitely many nonzero coordinates. To see why it is contractible, one can first show that all of its homotopy groups are trivial. Because $S^d$ is compact, the image of any continuous map $S^d \to \mathrm{V}_{l+1}(\C^\infty)$ lies in $\mathrm{V}_{l+1}(\C^N)$ for some finite $N$. Choosing a fixed orthonormal $(l+1)$-frame in coordinates orthogonal to $\C^N$, we can continuously rotate each frame vector into the corresponding fixed vector while preserving orthonormality, so the map contracts to a constant frame. Since $\mathrm{V}_{l+1}(\C^\infty)$ admits a cell decomposition (i.e., it is a CW complex), the Whitehead theorem then implies that it is contractible~\cite{Hatcher}.\footnote{Essentially the same argument underlies Eq.~\eqref{eq:A_BU_grassmannian}; see Refs.~\cite{May:1999,MilnorStasheff:1974}.}

The quotient map is a principal $\mathrm{U}(l)\times \mathrm{U}(1)$-bundle with contractible total space. Its base therefore models the classifying space of that product group \cite{May:1999,Husemoller:1994}
\begin{equation}\label{eq:A_middle_flag_limit}
 \varinjlim_{m\to\infty}F(l,1,m)
 \simeq B\bigl(\mathrm{U}(l)\times \mathrm{U}(1)\bigr)
 \simeq B\mathrm{U}(l)\times B\mathrm{U}(1).
\end{equation}
The two factors independently classify the rank-$l$ band bundle and the middle line bundle.

At this intermediate stage, the double mapping cylinder is therefore described by
\begin{equation}\label{eq:A_one_sided_cylinder}
 B\mathrm{U}(l+1)\leftarrow B\mathrm{U}(l)\times B\mathrm{U}(1)
 \rightarrow B\mathrm{U}(l).
\end{equation}
The left map merges a pair of bundles $(E_l,L)$ into one bundle $E_l\oplus L$, whereas the right map forgets $L$.

We now increase $l$ by adding a fixed trivial band to the upper block. This induces the usual inclusions $B\mathrm{U}(l)\to B\mathrm{U}(l+1)$ and defines the stable classifying space of complex vector bundles
\begin{equation}\label{eq:A_BU_stabilization}
 B\mathrm{U}=\varinjlim_{l\to\infty}B\mathrm{U}(l).
\end{equation}
Both endpoints in Eq.~\eqref{eq:A_one_sided_cylinder} thus approach $B\mathrm{U}$. In the middle, only the first factor is stabilized, and the middle space becomes $B\mathrm{U}\times B\mathrm{U}(1)\simeq B\mathrm{U}\times \C P^\infty$.

The limiting double mapping cylinder is consequently
\begin{equation}\label{eq:A_stable_cylinder}
 M_\infty\simeq\bigl( B\mathrm{U}\leftarrow B\mathrm{U}\times B\mathrm{U}(1)
 \rightarrow B\mathrm{U}\Bigr).
\end{equation}
By noticing that the Poincaré polynomial of $B\mathrm{U}$ is $P_{B\mathrm{U}}(t)=1/\varphi_{\infty}(t)$ (see \cite{MilnorStasheff:1974}) and the Poincaré polynomial of the middle space is $P_{B\mathrm{U}\times B\mathrm{U}(1)}(t)=1/[(1-t^2)\varphi_{\infty}(t)]$ via the Künneth formula, we see that the topological limit reproduces the formal limit of Eq.~\eqref{eq:A_stable_series}.

\subsection{Generalization for higher-order band degeneracies}
\label{sec:class_A_higher}

The construction for triple degeneracies generalizes to an arbitrary $k$-fold band degeneracy. Instead of an interval, the base space becomes a $(k - 2)$-dimensional simplex carrying complex partial flag manifolds. Below, we present this construction, which we call a \textit{mapping simplex}, and use Poincaré polynomials to derive its (co)homology groups and lowest nontrivial homotopy group.

\subsubsection{Classifying space as a mapping simplex}

Let us forbid the $k$-fold degeneracy of $k$ consecutive eigenvalues $\mathcal{L}_k = \{\lambda_l, \ldots, \lambda_{l+k-1}\}$, where $1 \le l \le n - k + 1$. There are then $l - 1$ bands above $\mathcal{L}_k$ and $m - 1$ bands below it. Removing all matrices with $\lambda_l = \lambda_{l+1} = \cdots = \lambda_{l+k-1}$ from the total traceless Hermitian matrix space $\mathcal{M}_n$ yields the classifying space $M = M_n^{(k)}$ of this degeneracy.

To study this space, it is convenient to introduce the adjacent energy gaps $$\delta_i = \lambda_i - \lambda_{i+1} \ge 0,$$
where $i = 1, \ldots, n - 1$. Inside $\mathcal{L}_k$, there are $k - 1$ internal gaps $\delta_l, \ldots, \delta_{l+k-2}$. The $k$-fold degeneracy $\lambda_l = \cdots = \lambda_{l+k-1}$ occurs precisely when their sum vanishes, $\sum_{i=l}^{l+k-2} \delta_i = 0$. Removing the $k$-fold degeneracy therefore means that $\sum_{i=l}^{l+k-2} \delta_i > 0$. We can thus deform the spectrum continuously, with the eigenvectors held fixed, by shrinking all gaps outside $\mathcal{L}_k$ to zero and rescaling the internal gaps so that $\sum_{i=l}^{l+k-2} \delta_i = 1$. Since no closed gap is opened during this deformation, the path stays inside $M$ and gives the eigenvalue space defined by
\begin{equation}
\begin{cases}
 \delta_i \ge 0, & i = l, \ldots, l + k - 2, \\
 \sum_{i=l}^{l+k-2} \delta_i = 1,
\end{cases}
\label{eq:higher_simplex}
\end{equation}
which is the standard $(k - 2)$-dimensional simplex $\Delta^{k-2}$~\cite{Hatcher}.

\begin{figure}[t]
\centering
\includegraphics[width=0.95\textwidth]{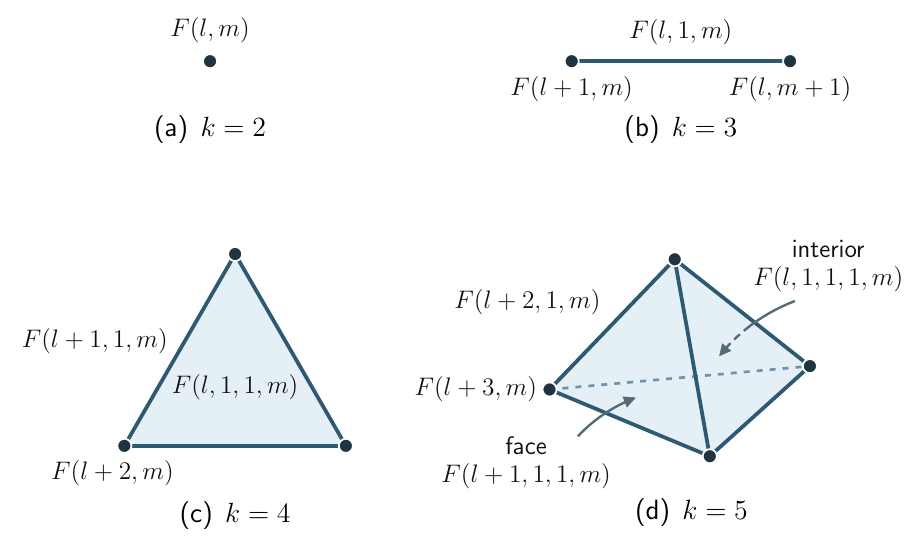}
\caption{Mapping simplices $\Delta^{k-2}$ for a $k$-fold degeneracy in class A ($n = l + m + k - 2$), shown for (a)~$k = 2$, (b)~$k = 3$, (c)~$k = 4$, and (d)~$k = 5$. Each $d$-dimensional face carries a complex flag manifold with $d + 2$ band blocks (labeled on all faces for $k = 2, 3$ and along one sequence of faces for $k = 4, 5$); maps to boundary faces are the forgetful projections merging blocks of degenerate eigenvalues.}
\label{fig:higher_simplices}
\end{figure}

Each face of this simplex corresponds to a partition of the eigenvalues into degeneracy blocks, depending on which internal gaps $\delta_i$ are closed. We denote such a partition by an ordered tuple of positive integers $(n_1, n_2, \ldots, n_r)$ with $\sum_{j=1}^{r} n_j = n$, where $n_j$ is the number of eigenvalues in the $j$-th block; a $d$-dimensional face of the simplex in Eq.~\eqref{eq:higher_simplex} has $d + 1$ open internal gaps and hence $r = d + 2$ blocks. Because all gaps outside $\mathcal{L}_k$ were closed by the deformation, the first block also includes the $l - 1$ higher-energy bands, and the last block includes the $m - 1$ lower-energy bands. To each face we attach the complex partial flag manifold describing the eigenvector degrees of freedom,
\begin{equation}
 F(n_1, n_2, \ldots, n_r)
 = \frac{\mathrm{U}(n)}{\mathrm{U}(n_1) \times \mathrm{U}(n_2) \times \cdots \times \mathrm{U}(n_r)}.
 \label{eq:higher_face_flag}
\end{equation}
To complete the construction, we should specify the maps between faces. The map from a higher-dimensional cell to a lower-dimensional boundary face is the forgetful projection from the finer flag manifold to the coarser one that merges adjacent degeneracy blocks across the closing gaps, just as in the double mapping cylinder. Gluing the flag manifolds over $\Delta^{k-2}$ by these projections gives the retracted classifying space (mapping simplex) shown in Fig.~\ref{fig:higher_simplices}. In particular, $k = 2$ reduces to the single Grassmannian $F(l, m) = \Gr_l(\mathbb{C}^n)$ over a point [Fig.~\ref{fig:higher_simplices}(a)], and $k = 3$ reproduces the double mapping cylinder $F(l+1, m) \leftarrow F(l, 1, m) \to F(l, m+1)$ of Eq.~\eqref{eq:doblemapcyl} [Fig.~\ref{fig:higher_simplices}(b)].

\subsubsection{(Co)homology groups}

Generally, for spaces with an elaborate cell structure, one needs spectral sequences to compute the (co)homology groups. In our case, however, we can apply the Mayer--Vietoris exact sequence iteratively, because the mapping simplex of a $k$-fold degeneracy can be viewed as a double mapping cylinder connecting a $(k - 3)$-dimensional face of $\Delta^{k-2}$ to its opposite vertex.

\begin{figure}[t]
\centering
\includegraphics[width=0.8\textwidth]{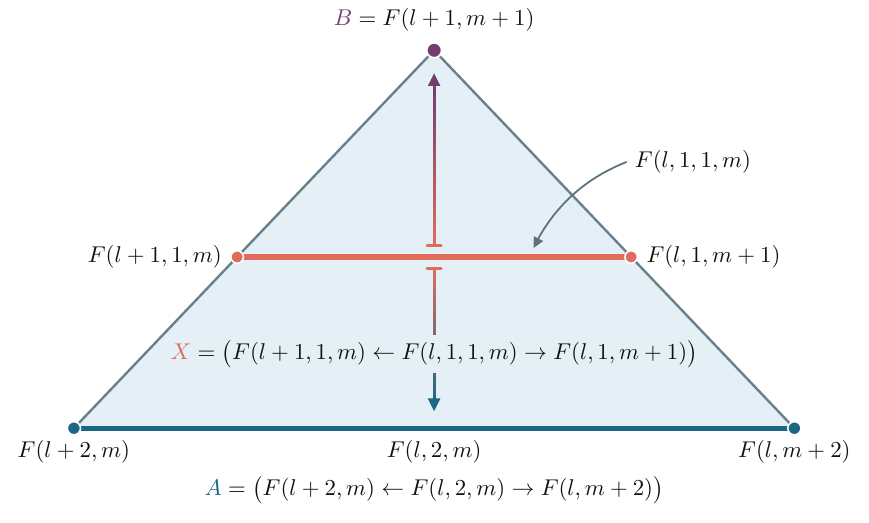}
\caption{Representation of the mapping simplex $\Delta^2$ (classifying space of $4$-fold degeneracy) as the double mapping cylinder $M \simeq \bigl(A \leftarrow X \rightarrow B\bigr)$. The space $X$ is assigned to each point of the interval connecting the bottom edge $A$ and the top vertex $B$. The downward arrow projects $X$ onto $A$ by closing the middle gap, and the upward arrow projects $X$ onto $B$ by closing outward gaps.}
\label{fig:higher_slicing}
\end{figure}

To do that we choose a vertex of $\Delta^{k-2}$, where only a single gap $\delta_j$ is open, together with the opposite $(k - 3)$-dimensional face (where $\delta_j = 0$). The vertex carries a Grassmannian $B$, which is the classifying space of a twofold degeneracy. The opposite face carries a $(k - 3)$-dimensional mapping simplex $A$; in particular, when $\delta_j$ is one of the two outermost internal gaps, $A$ is directly the classifying space of a $(k - 1)$-fold degeneracy. Taking slices across $\Delta^{k-2}$ along $\delta_j \in (0, 1)$ gives an intermediate $(k - 3)$-dimensional mapping simplex $X$ with the same face structure as $A$, except that $\delta_j$ remains open on every face. Sending $\delta_j \to 0$ projects $X$ onto $A$ by closing $\delta_j$, while sending $\delta_j \to 1$ projects $X$ onto $B$ by closing the remaining internal gaps. Thus the classifying space $M$ can be written as the double mapping cylinder
\begin{equation}
 M \simeq \Bigl(A \leftarrow X \rightarrow B\Bigr),
 \label{eq:higher_dmc}
\end{equation}
as illustrated for $k = 4$ in Fig.~\ref{fig:higher_slicing}. Because every Grassmannian $B$ is simply connected, applying the van Kampen theorem inductively also gives $\pi_1(M) = 0$ for all $k \ge 2$.

Let us illustrate this procedure for the fourfold degeneracy ($k = 4$), whose base space is the triangle in Fig.~\ref{fig:higher_simplices}(c) with $n = l + m + 2$. We can choose a vertex and its opposite edge in three ways, all of which give the same result. We choose the top vertex $B = F(l+1, m+1)$ and the opposite bottom edge $A$, as shown in Fig.~\ref{fig:higher_slicing}. In Eq.~\eqref{eq:higher_dmc}, $A$ and $X$ are then double mapping cylinders themselves
\begin{align}
 A &= \Bigl(F(l+2, m) \leftarrow F(l, 2, m) \rightarrow F(l, m+2)\Bigr), \label{eq:higher_A4} \\
 X &= \Bigl(F(l+1, 1, m) \leftarrow F(l, 1, 1, m) \rightarrow F(l, 1, m+1)\Bigr). \label{eq:higher_X4}
\end{align}

As discussed in Sec.~\ref{sec:class_A_cohomology}, the integral cohomology of every complex partial flag manifold is torsion-free and generated in even degrees by Chern classes~\cite{Borel:1953,Fulton:1997}, and every forgetful projection from a finer flag manifold to a coarser one induces an injective map on cohomology. The same property persists at each stage of the Mayer--Vietoris iteration, so no torsion arises and we can work directly with Poincaré polynomials.

For the bottom edge $A$ in Eq.~\eqref{eq:higher_A4}, the two endpoint Grassmannians $F(l+2, m)$ and $F(l, m+2)$ share no open internal gap, so their cohomology images in $F(l, 2, m)$ intersect only in degree $0$. Just as in Eq.~\eqref{eq:pp_triple}, the Mayer--Vietoris sequence gives
\begin{equation}
 P_A(t) = 1 + t\Bigl[1 + P_{F(l,2,m)}(t) - P_{F(l+2,m)}(t) - P_{F(l,m+2)}(t)\Bigr].
 \label{eq:higher_PA4}
\end{equation}
For the space $X$ in Eq.~\eqref{eq:higher_X4}, every flag manifold keeps the middle gap $\delta_{l+1}$ open. The cohomology images of $F(l+1, 1, m)$ and $F(l, 1, m+1)$ therefore share the Chern classes of the coarser Grassmannian $B = F(l+1, m+1)$, which describes the upper $(l + 1)$-band block. In the Mayer--Vietoris sequence for $X$, this shared part sits in the kernel in every even degree instead of only in degree $0$, replacing the constant term $1$ in Eq.~\eqref{eq:higher_PA4} by $P_B(t)$\footnote{Here we use the fact that the generators of cohomology groups coming from separated groups of bands are disjoint, see App.~\ref{app:schubert_basis}.}
\begin{equation}
 P_X(t) = P_B(t) + t\Bigl[P_B(t) + P_{F(l,1,1,m)}(t) - P_{F(l+1,1,m)}(t) - P_{F(l,1,m+1)}(t)\Bigr].
 \label{eq:higher_PX4}
\end{equation}
Finally, in the Mayer--Vietoris sequence for $ M \simeq \bigl(A \leftarrow X \rightarrow B\bigr)$, the even-degree cohomology of $B$ maps isomorphically onto the even-degree part $P_B(t)$ of $X$, while the odd-degree cohomology of $A$ embeds injectively into the odd-degree part of $X$. The combined map $H^d(A; \mathbb{Z}) \oplus H^d(B; \mathbb{Z}) \to H^d(X; \mathbb{Z})$ is therefore injective in every degree $d > 0$, giving the same double-mapping-cylinder relation for the Poincaré polynomial
\begin{equation}
 P_M(t) = 1 + t\Bigl[1 + P_X(t) - P_A(t) - P_B(t)\Bigr].
 \label{eq:higher_PM_dmc}
\end{equation}
Substituting Eqs.~\eqref{eq:higher_PA4} and~\eqref{eq:higher_PX4} into Eq.~\eqref{eq:higher_PM_dmc} cancels the $1$ and $P_B(t)$ terms outside the brackets and leaves an alternating sum over all faces of the triangle $\Delta^2$
\begin{align}
 P_M(t) = 1 + t^2\Bigl[
  &P_{F(l,1,1,m)}(t)
  - P_{F(l+1,1,m)}(t) - P_{F(l,2,m)}(t) - P_{F(l,1,m+1)}(t) \nonumber\\
  &+ P_{F(l+2,m)}(t) + P_{F(l+1,m+1)}(t) + P_{F(l,m+2)}(t) - 1
 \Bigr].
 \label{eq:higher_Poincare_4}
\end{align}
As a check, in the minimal four-band case ($n = 4$, $l = m = 1$), Eq.~\eqref{eq:pp_flags} gives the Poincare polynomials of the relevant flag manifolds
\begin{align*}
 P_{F(1,1,1,1)}(t) &= 1 + 3t^2 + 5t^4 + 6t^6 + 5t^8 + 3t^{10} + t^{12}, \\
 P_{F(2,1,1)}(t) &= P_{F(1,2,1)}(t) = P_{F(1,1,2)}(t) = 1 + 2t^2 + 3t^4 + 3t^6 + 2t^8 + t^{10}, \\
 P_{F(3,1)}(t) &= P_{F(1,3)}(t) = 1 + t^2 + t^4 + t^6, \qquad
 P_{F(2,2)}(t) = 1 + t^2 + 2t^4 + t^6 + t^8.
\end{align*}
Plugging these polynomials into Eq.~\eqref{eq:higher_Poincare_4} leaves $P_M(t) = 1 + t^{14}$, matching $\mathcal{M}_4 \setminus \{0\} \simeq S^{14}$.

Repeating the same step inductively for any $k \ge 3$ works in the same way: at each stage, the shared open gap $\delta_j$ contributes the cohomology of $B$ to the middle space $X$, which cancels against $B$ in Eq.~\eqref{eq:higher_PM_dmc}, while the reduced cohomology of $A$ embeds into the complementary part of $X$ \footnote{Here we again use that every basis element represented by a Schubert polynomial on the bottom edge also occurs in the interior of the double mapping cylinder. Its contributions from the edge and the interior thus cancel (see App. A.4).}. Unfolding Eq.~\eqref{eq:higher_PM_dmc} down to $k = 2$ accumulates a factor of $t^{k-2}$ and yields an alternating sum over all faces $\sigma$ of $\Delta^{k-2}$
\begin{equation}
 P_M(t)
 = 1 + t^{k-2} \left[
  (-1)^{k-1}
  + \sum_{d=0}^{k-2} (-1)^{k-2-d} \sum_{\dim\sigma = d} P_{F_\sigma}(t)
 \right],
 \label{eq:higher_Poincare}
\end{equation}
where $F_\sigma$ is the complex partial flag manifold attached to the $d$-dimensional face $\sigma$. Equation~\eqref{eq:higher_Poincare} reduces to $P_{F(l,m)}(t)$ at $k = 2$, to Eq.~\eqref{eq:pp_triple} at $k = 3$, and to Eq.~\eqref{eq:higher_Poincare_4} at $k = 4$.

Finally, we note that in the topological stable limit $l, m \to \infty$, each flag manifold $F(n_1, n_2, \ldots, n_{r})$ approaches $B\mathrm{U} \times B\mathrm{U}(n_2) \times \cdots \times B\mathrm{U}(n_{r-1})$, which is the classifying space of principal bundles with the group $\mathrm{U} \times \mathrm{U}(n_2) \times \cdots \times \mathrm{U}(n_{r-1})$, directly generalizing the discussion in Sec.~\ref{sec:A_stable_limit}. The corresponding Poincaré series is $1/\bigl[\varphi_\infty(t)\prod_{j=2}^{r-1}\varphi_{n_j}(t)\bigr]$, and substituting these limiting series into Eq.~\eqref{eq:higher_Poincare} can be used to directly extract the stable Poincare series $P_\infty^{(k)}(t)$.

\subsubsection{Lowest homotopy group}

To find the lowest nontrivial degree of Eq.~\eqref{eq:higher_Poincare} for arbitrary $l, m \ge 1$, let us write $M^{(k)}(l, m)$ for the classifying space of a $k$-fold degeneracy with $l - 1$ bands above and $m - 1$ bands below (so $n = l + m + k - 2$). We use an inductive strategy similar in spirit to $k = 3$ in Sec.~\ref{sec:class_A_cohomology}, reducing $l + m$ to the minimal case $l = m = 1$. First, we notice that the minimal $k$-band case ($l = m = 1$, $n = k$) is easy to calculate. Removing the single $k$-fold degeneracy (corresponding to the zero matrix $H = 0$) from the $(k^2 - 1)$-dimensional traceless Hermitian matrix space $\mathcal{M}_k$ leaves $M^{(k)}(1, 1) = \mathcal{M}_k \setminus \{0\} \simeq S^{k^2 - 2}$, so
\begin{equation*}
 P_{M^{(k)}(1,1)}(t) = 1 + t^{k^2 - 2}
\end{equation*}
for every $k \ge 2$. Second, reversing the sign of the Hamiltonian ($H \mapsto -H$) exchanges the upper and lower band blocks, so $P_{M^{(k)}(l,m)}(t) = P_{M^{(k)}(m,l)}(t)$.

For $l \ge 2$ and $m \ge 1$, we relate $M^{(k)}(l, m)$ to the $(k + 1)$-fold classifying space $M^{(k+1)}(l - 1, m)$, which has the same total number of bands $n$ and one additional outermost internal gap $\delta_{l-1}$ above the $k$-fold block. In Eq.~\eqref{eq:higher_Poincare} for $M^{(k+1)}(l - 1, m)$, the base simplex is $\Delta^{k-1}$ instead of $\Delta^{k-2}$. Let $v_0$ be the vertex of $\Delta^{k-1}$ where only $\delta_{l-1}$ is open, carrying the Grassmannian $B = F(l - 1, m + k - 1)$. For our calculation, we split the faces of $\Delta^{k-1}$ into two disjoint classes.

First, consider the faces not containing $v_0$ (i.e. those with $\delta_{l-1} = 0$), together with the constant term $(-1)^k$ inside the brackets of Eq.~\eqref{eq:higher_Poincare} for $M^{(k+1)}(l - 1, m)$. These faces are precisely those of the opposite facet, which can be identified with $M^{(k)}(l, m)$, with every sign reversed and an extra prefactor of $t$ from $t^{k-1} = t \cdot t^{k-2}$. Including the overall prefactor $t^{k-1}$, their contribution to Eq.~\eqref{eq:higher_Poincare} for $M^{(k+1)}(l - 1, m)$ is therefore $-t\bigl[P_{M^{(k)}(l,m)}(t) - 1\bigr]$.

Second, consider the faces containing $v_0$ (i.e. those with $\delta_{l-1} > 0$). Inside the brackets of Eq.~\eqref{eq:higher_Poincare}, the vertex $v_0$ itself contributes $(-1)^{k-1} P_B(t)$, while every $d$-dimensional face ($1 \le d \le k - 1$) containing $v_0$ corresponds to a $(d - 1)$-dimensional face $\sigma'$ of $M^{(k)}(1, m)$ on the remaining $m + k - 1$ bands and carries a flag manifold $F(l - 1, n_1', \ldots, n_{d+1}')$. By Eq.~\eqref{eq:pp_flags}, the Poincaré polynomial of every such face factors as
\begin{equation*}
 P_{F(l-1,\, n_1', \ldots, n_{d+1}')}(t)
 = \frac{[n]!_{t^2}}{[l - 1]!_{t^2}\,[m + k - 1]!_{t^2}}
   \cdot \frac{[m + k - 1]!_{t^2}}{[n_1']!_{t^2}\cdots[n_{d+1}']!_{t^2}}
 = P_B(t)\, P_{F_{\sigma'}}(t).
\end{equation*}
Factoring out $P_B(t)$ leaves the bracketed alternating sum of Eq.~\eqref{eq:higher_Poincare} for $M^{(k)}(1, m)$ with the vertex term $(-1)^{k-1} P_B(t)$ supplying the constant term $(-1)^{k-1}$. Including the prefactor $t^{k-1} = t \cdot t^{k-2}$, these faces therefore contribute $+t\, P_B(t)\bigl[P_{M^{(k)}(1,m)}(t) - 1\bigr]$.

Combining both contributions in Eq.~\eqref{eq:higher_Poincare} gives
\begin{equation*}
 P_{M^{(k+1)}(l-1,m)}(t)
 = 1 + t\,P_B(t)\bigl[P_{M^{(k)}(1,m)}(t) - 1\bigr]
 - t\bigl[P_{M^{(k)}(l,m)}(t) - 1\bigr],
\end{equation*}
and solving for $P_{M^{(k)}(l,m)}(t)$ yields the identity
\begin{equation}
 P_{M^{(k)}(l,m)}(t)
 = 1 + P_{F(l-1,\, m+k-1)}(t)\,\bigl[P_{M^{(k)}(1,m)}(t) - 1\bigr]
 - t^{-1}\bigl[P_{M^{(k+1)}(l-1,m)}(t) - 1\bigr]
 \label{eq:higher_Poincare_slicing}
\end{equation}
for $l \ge 2$. One can think of this identity as the double-mapping-cylinder relation~\eqref{eq:higher_PM_dmc} applied to $M^{(k+1)}(l - 1, m) \simeq \bigl(A \leftarrow X \rightarrow B\bigr)$ at the outermost vertex $B = F(l - 1, m + k - 1)$. Here $A = M^{(k)}(l, m)$ is the opposite facet, and the intermediate space $X$ can be viewed as a fibration over $B$ with fiber $M^{(k)}(1, m)$. By the face-by-face factorization above, its Poincaré polynomial factors as $P_X(t) = P_B(t)\, P_{M^{(k)}(1,m)}(t)$.

The lowest nontrivial term of $P_{M^{(k)}(l,m)}(t)$ now follows directly by induction on $l + m$ simultaneously for all $k \ge 2$. In the base case $l = m = 1$, we already have
$$P_{M^{(k)}(1,1)}(t) = 1 + t^{k^2 - 2}.$$
For $l + m \ge 3$, we may assume $l \ge 2$ using the symmetry $P_{M^{(k)}(l,m)}(t) = P_{M^{(k)}(m,l)}(t)$. On the right-hand side of Eq.~\eqref{eq:higher_Poincare_slicing}, both pairs $(1, m)$ and $(l - 1, m)$ have strictly smaller sum than $l + m$. Applying the induction hypothesis to $P_{M^{(k)}(1,m)}(t)$ and $P_{M^{(k+1)}(l-1,m)}(t)$ and using $P_{F(l-1,\, m+k-1)}(t) = 1 + \mathcal{O}(t^2)$, the product term takes the form $t^{k^2 - 2} + \mathcal{O}(t^{k^2})$, while the last term starts at degree $(k + 1)^2 - 3$. Since $k \ge 2$, we have $(k + 1)^2 - 3> k^2$, so the last term cannot alter the leading nontrivial degree. Thus, for all $l, m \ge 1$ and $k \ge 2$,
\begin{equation}
 P_M(t) = 1 + t^{k^2 - 2} + \mathcal{O}(t^{k^2}).
 \label{eq:higher_Poincare_leading}
\end{equation}
Since the integral cohomology of $M$ is torsion-free and $\pi_1(M) = 0$, the universal coefficient and Hurewicz theorems yield the lowest nontrivial homotopy group
\begin{equation}
 \pi_{k^2 - 2}(M) \cong \mathbb{Z}.
 \label{eq:higher_homotopy}
\end{equation}
Thus a $k$-fold degeneracy in class A carries a stable integer topological charge independent of the numbers of bands above and below it, matching the codimension $k^2 - 1$ of a generic $k$-fold degeneracy~\cite{Iliasov:2026}.

\section{Class $\mathrm{AII}$}\label{sec:class_AII}

\subsection{Similarity to class $\mathrm{A}$}

In class $\mathrm{AII}$, the local antiunitary symmetry $\mathcal{T}^2 = -1$ enforces Kramers degeneracy on every eigenvalue of a $2n \times 2n$ traceless Hermitian Hamiltonian. In a suitable basis, such a Hamiltonian takes the form of an $n \times n$ traceless quaternionic Hermitian matrix, diagonalized by the compact symplectic group $\mathrm{Sp}(n)$ rather than $\mathrm{U}(n)$. Because each distinct eigenvalue corresponds to a Kramers pair, what appears as a $k$-fold degeneracy in the eigenvalue stratification is physically a $2k$-fold degeneracy of $k$ consecutive Kramers pairs.

With this correspondence, the spectral stratification and generalized spectral flattening carry over directly from class A (Sec.~\ref{sec:class_A}). The only change is that each stratum labeled by an ordered partition $(n_1, \ldots, n_r)$ of $n$ carries a quaternionic flag manifold,
\begin{equation}\label{eq:AII_quater_flag}
 F_{\mathbb{H}}(n_1, \ldots, n_r)
 = \frac{\mathrm{Sp}(n)}{\mathrm{Sp}(n_1) \times \cdots \times \mathrm{Sp}(n_r)},
 \qquad \sum_{j=1}^{r} n_j = n,
\end{equation}
where we will omit the subscript $\mathbb{H}$, when the context allows.

From the homological perspective, quaternionic partial flag manifolds behave very similarly to complex ones. Instead of even-dimensional cells of dimension $2i$, they admit cell decompositions with cells only in dimensions $4i$~\cite{Borel:1953,Hatcher}. Their integral cohomology is therefore torsion-free and has the same ring structure as in class $\mathrm{A}$ with all degrees doubled: band Chern classes in degrees $2j$ are replaced by symplectic Pontryagin classes in degrees $4j$~\cite{Borel:1953}. All calculations from Sec.~\ref{sec:class_A} thus carry over directly once we replace $t^2$ by $t^4$ in the attached flag manifolds while keeping the spectral space $\Lambda_n$ unchanged.

\subsection{(Co)homology groups of classifying space of sixfold degeneracies}

We now compute the (co)homology groups and the lowest nontrivial homotopy group of the double mapping cylinder $M = M(l, m)$, using integer coefficients throughout. Since quaternionic partial flag manifolds have cells only in dimensions $4i$, their Poincaré polynomials are $q$-multinomial coefficients with $q = t^4$ (Refs.~\cite{Borel:1953} and~\cite[Sec.~4.D]{Hatcher})
\begin{equation}\label{eq:quater_flags}
 P_{F(n_1,\ldots,n_r)}(t) = \frac{[n]!_{t^4}}{\prod_{j=1}^{r} [n_j]!_{t^4}},
\end{equation}
which is Eq.~\eqref{eq:pp_flags} with $t^2$ replaced by $t^4$.

We apply the Mayer--Vietoris sequence~\eqref{eq:A_MV_cohom} to $M = A \cup B$ in the same way as in Sec.~\ref{sec:class_A_cohomology}. Because $A \simeq F(l+1, m)$, $B \simeq F(l, m+1)$, and $A \cap B \simeq F(l, 1, m)$ have nonzero cohomology only in degrees $4i$, the sequence splits into independent four-term sequences for each $i \ge 0$, with $H^{4i+2}(M) = H^{4i+3}(M) = 0$. Since the cohomology rings and Schubert bases of quaternionic flag manifolds match the complex case with degrees doubled (App.~\ref{app:schubert_basis}; Ref.~\cite{Borel:1953}), the map $u^* - v^*$ is again injective onto a direct summand in every degree $4i > 0$. All integral cohomology groups of $M$ are therefore torsion-free and vanish outside degrees $0$ and $4i + 1$. By the universal coefficient theorem, $H_d(M) \cong H^d(M)$ in every degree, and the Poincaré polynomial retains the same form as Eq.~\eqref{eq:pp_triple}
\begin{equation}\label{eq:M3_Poincare_AIII}
 P_{M}(t) = 1 + t\Bigl[1 + P_{F(l,1,m)}(t) - P_{F(l+1,m)}(t) - P_{F(l,m+1)}(t)\Bigr].
\end{equation}

In the minimal case of three Kramers pairs ($n = 3$, $l = m = 1$), substituting $P_{F(1,1,1)}(t) = (1 + t^4)(1 + t^4 + t^8)$ and $P_{F(2,1)}(t) = P_{F(1,2)}(t) = 1 + t^4 + t^8$ into Eq.~\eqref{eq:M3_Poincare_AIII} yields $P_{M(1,1)}(t) = 1 + t^{13}$. This reproduces the result of a minimal model: traceless $n \times n$ quaternionic Hermitian matrices form a real vector space of dimension $2n^2 - n - 1$, so for $n = 3$ removing the single sixfold degeneracy (i.e. zero matrix) leaves $\mathbb{R}^{14} \setminus \{0\} \simeq S^{13}$.

For general $l, m \ge 1$, the expression in brackets in Eq.~\eqref{eq:M3_Poincare_AIII} follows from Eq.~\eqref{eq:pp_triple} by substituting $t^2 \mapsto t^4$, while the multiplier $t$ from the connecting homomorphism remains unchanged. In Eq.~\eqref{eq:P_M3}, the terms $t^7 = t \cdot t^6$ and $\mathcal{O}(t^9) = \mathcal{O}(t \cdot t^8)$ therefore shift to $t \cdot t^{12}$ and $\mathcal{O}(t \cdot t^{16})$, so the Poincaré polynomial always takes the form
\begin{equation}\label{eq:P_M3_AII}
 P_{M}(t) = 1 + t^{13} + \mathcal{O}(t^{17}).
\end{equation}
Hence $H_d(M) = 0$ for $0 < d < 13$ and $H_{13}(M) \cong \mathbb{Z}$ for all $l, m \ge 1$.

Finally, to extract the lowest homotopy group, note that $\mathrm{Sp}(n)$ is simply connected and every stabilizer $\mathrm{Sp}(r) \times \mathrm{Sp}(n - r)$ is path-connected, so both endpoint Grassmannians $A \simeq F(l+1, m)$ and $B \simeq F(l, m+1)$ are simply connected. By the van Kampen theorem, the classifying space therefore has $\pi_1(M) = 0$. Combining this with Eq.~\eqref{eq:P_M3_AII}, the Hurewicz theorem yields
\begin{equation}\label{eq:AII_pi13}
 \pi_{13}(M) \cong \mathbb{Z},
\end{equation}
which is a stable integer invariant of sixfold degeneracies independent of the numbers of Kramers pairs above and below the degeneracy.

\subsection{Stable limit}

Applying the stabilization scheme of class $\mathrm{A}$ to class $\mathrm{AII}$, one replaces $B\mathrm{U}(r)$ and $B\mathrm{U}$ by the quaternionic classifying spaces $B\mathrm{Sp}(r)$ and $B\mathrm{Sp}$~\cite{Husemoller:1994,May:1999}. Sending $m \to \infty$ and then $l \to \infty$ therefore yields the stable double mapping cylinder
\begin{equation}\label{eq:AII_stable_cylinder}
 M_\infty \simeq \Bigl(B\mathrm{Sp} \longleftarrow B\mathrm{Sp} \times B\mathrm{Sp}(1) \longrightarrow B\mathrm{Sp}\Bigr),
\end{equation}
where $B\mathrm{Sp}(1) \simeq \mathbb{H}P^\infty$ classifies the middle Kramers-pair bundle $L$, the left map adds $L$ to the upper eigenvalue block, and the right map forgets $L$. Because $H^*(B\mathrm{Sp}; \mathbb{Z})$ is freely generated by symplectic Pontryagin classes in degrees $4j$~\cite{Borel:1953,Hatcher}, we have $P_{B\mathrm{Sp}}(t) = 1/\varphi_\infty(t^2)$ with $\varphi_\infty(t^2) = \prod_{j=1}^{\infty}(1 - t^{4j})$ and $P_{B\mathrm{Sp}(1)}(t) = 1/(1 - t^4)$. Substituting these series into Eq.~\eqref{eq:M3_Poincare_AIII} gives the stable Poincaré series
\begin{equation}\label{eq:AII_stable_series}
 P_\infty(t)
 = 1 + t\left[1 + \frac{2t^4 - 1}{(1 - t^4)\varphi_\infty(t^2)}\right]
 = 1 + t^{13} + 2t^{17} + 5t^{21} + 8t^{25} + \mathcal{O}(t^{29}),
\end{equation}
matching the $l, m \to \infty$ limit of Eq.~\eqref{eq:quater_flags} and preserving $\pi_{13}(M_\infty) \cong \mathbb{Z}$.

\subsection{Higher-order degeneracies}

For a $2k$-fold degeneracy formed by $k$ consecutive Kramers pairs, the mapping simplex of class $\mathrm{A}$ in Sec.~\ref{sec:class_A_higher} carries over. The difference is that in class $\mathrm{AII}$, each face labeled by partition $(n_1, \ldots, n_{r})$ carries the quaternionic flag manifolds 
\begin{equation}
F(n_1, \ldots, n_{r}) = \mathrm{Sp}(n)/[\mathrm{Sp}(n_1) \times \cdots \times \mathrm{Sp}(n_{r})].
\end{equation}

As with the double mapping cylinder, the results for class $\mathrm{A}$ translate to class $\mathrm{AII}$ by replacing $t^2$ with $t^4$ in the Poincaré polynomials of flag manifolds. Making such a replacement on every face while keeping the simplex prefactor $t^{k-2}$ relates the reduced Poincaré polynomials $\widetilde{P}_X(t) := P_X(t) - 1$ directly to class A
\begin{equation}\label{eq:AII_A_poincare_relation}
 \widetilde{P}_{M^{(k)}(l,m)}^{\mathrm{AII}}(t)
 = t^{-(k-2)}\,\widetilde{P}_{M^{(k)}(l,m)}^{\mathrm{A}}(t^2).
\end{equation}
From Eq.~\eqref{eq:higher_Poincare_leading} and the Hurewicz theorem, this immediately gives
\begin{equation}\label{eq:AII_higher_Poincare_leading}
 P_{M^{(k)}(l,m)}(t)
 = 1 + t^{2k^2 - k - 2} + \mathcal{O}(t^{2k^2 - k + 2}),
 \qquad
 \pi_{2k^2 - k - 2}\bigl(M^{(k)}(l, m)\bigr) \cong \mathbb{Z},
\end{equation}
for all $l, m \ge 1$ and $k \ge 2$, matching the minimal $2k$-band sphere $S^{2k^2 - k - 2}$~\cite{Iliasov:2026}.

In the stable limit $l, m \to \infty$ at fixed $k$, the classifying space $M_\infty^{(k)}$ remains a mapping simplex over $\Delta^{k-2}$ whose faces stabilize as in Sec.~\ref{sec:class_A_higher} with $B\mathrm{U}$ changed to $B\mathrm{Sp}$
\begin{equation}\label{eq:AII_higher_stable_face}
 \varinjlim_{l, m \to \infty} F(n_1, n_2, \ldots, n_{r})
 \simeq B\mathrm{Sp} \times \prod_{j=2}^{r-1} B\mathrm{Sp}(n_j).
\end{equation}
Substituting the face Poincaré series $[1/\varphi_\infty(t^2)] \prod_{j=2}^{r-1} [1/\varphi_{n_j}(t^2)]$ into Eq.~\eqref{eq:higher_Poincare} reproduces the limiting series of $\mathrm{AII}$ class $P_\infty^{(k)}(t)$ and leaves $\pi_{2k^2 - k - 2}\bigl(M_\infty^{(k)}\bigr) \cong \mathbb{Z}$.

\section{Class $\mathrm{AI}$}\label{sec:class_AI}
We now turn to class AI, where a local antiunitary symmetry $\mathcal{T}^2 = +1$ restricts $n$-band Hamiltonians to real symmetric $n \times n$ matrices in a suitable basis. Below, we first clarify the topological difficulties that separate class $\mathrm{AI}$ from classes $\mathrm{A}$ and $\mathrm{AII}$, illustrate the stratification on minimal two- and three-band models, and then present the lowest (co)homology and homotopy groups for general triple degeneracies, their stable limit, and higher-order $k$-fold degeneracies (leaving the detailed Mayer--Vietoris calculations to App.~\ref{app:AI_class}).

\subsection{Differences from classes A and AII}

The stratification of the space of real symmetric matrices has the same combinatorial structure as in class $\mathrm{A}$. The only change is that complex flag manifolds are replaced by real flag manifolds
\begin{equation}\label{eq:AI_real_flag}
 F_{\mathbb{R}}(n_1, \ldots, n_r)
 = \frac{\mathrm{O}(n)}{\mathrm{O}(n_1) \times \cdots \times \mathrm{O}(n_r)},
 \qquad \sum_{j=1}^{r} n_j = n.
\end{equation}
When the symmetry class is clear from context, we occasionally omit the subscript and write $F(n_1, \ldots, n_r)$ (as in Fig.~\ref{fig:AI_two_band_geometry}).

Despite this parallel geometric construction, the Mayer--Vietoris machinery used in classes $\mathrm{A}$ and $\mathrm{AII}$ does not translate directly over $\mathbb{Z}$ coefficients. Three obstructions appear for real flag manifolds:
\begin{itemize}
\item First, real partial flag manifolds contain cells in every dimension, both even and odd. Consequently, the integral Mayer--Vietoris sequence no longer decouples into independent four-term exact sequences.

\item Second, the integral (co)homology of real partial flag manifolds has $\mathbb{Z}_2$-torsion in addition to its free part~\cite{Lambert:2024}. Betti numbers and Poincaré polynomials therefore do not determine the full integral homology.

\item Third, even after passing to real (or rational) coefficients to remove torsion, the pullback of projection map fails to be injective due to additional relations between Pontryagin classes. Therefore one has to be more careful when doing calculations with Mayer--Vietoris sequence.
\end{itemize}

\subsection{The simplest example}\label{sec:AI_two_band}

\begin{figure}[h]
 \centering
 \includegraphics[width=0.95\textwidth]{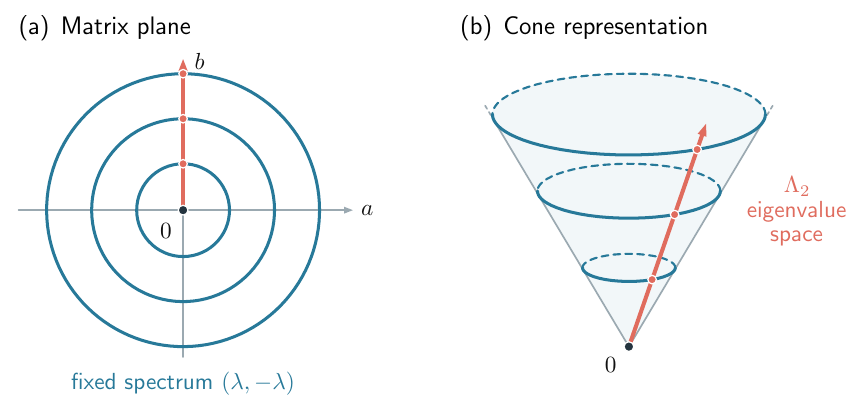}
 \caption{Traceless real symmetric two-band Hamiltonians in (a) the matrix plane and (b) a schematic cone representation. Blue circles correspond to Hamiltonians with fixed spectra $(\lambda,-\lambda)$; each circle is $F(1,1)\cong S^1$. Orange rays select $H=\lambda\sigma_z$, representing the spectral ray.}
 \label{fig:AI_two_band_geometry}
\end{figure}

We start by illustrating the stratification structure with the simplest example of a two-band traceless Hamiltonian. In a basis where $\mathcal{T}$ acts locally by complex conjugation, the Hamiltonian $H$ is a real symmetric matrix
\begin{equation}
 H(a,b)=a\sigma_x+b\sigma_z
 =\begin{pmatrix}b&a\\a&-b\end{pmatrix},
 \qquad a,b\in\R.
 \label{eq:AI_two_band_matrix}
\end{equation}
The full traceless matrix space is therefore the plane shown in Fig.~\ref{fig:AI_two_band_geometry}(a). Its only twofold degeneracy occurs at the origin, where the matrix is zero.

The ordered eigenvalues are $(\lambda_1,\lambda_2)=(\lambda,-\lambda)$, where $\lambda=\sqrt{a^2+b^2}$. Thus the traceless eigenvalue space $\Lambda_2=\{(\lambda,-\lambda):\lambda\geq0\}$ is a closed ray. Its open stratum $\lambda>0$ has degeneracy partition $(1,1)$, while its endpoint $\lambda=0$ has partition $(2)$. Each point with $\lambda>0$ specifies a circle in the matrix plane arising from eigenvector degrees of freedom. Indeed, these degrees of freedom are described by the Grassmannian
\begin{equation}
 F(1,1)=\frac{\mathrm{O}(2)}{\mathrm{O}(1)\times \mathrm{O}(1)}
 \cong\mathbb{R}P^1\cong S^1.
 \label{eq:AI_two_band_flag}
\end{equation}

As $\lambda$ tends to zero, all eigenvector choices give the same matrix $H=0$. Attaching the circles along the ray $\Lambda_2$ therefore gives the cone, where the zero-radius fiber is identified with a single point, as illustrated by Fig.~\ref{fig:AI_two_band_geometry}(b). To obtain the well-known classifying space of the twofold degeneracy, we remove the origin, or equivalently the cone apex
\begin{equation}
 M=\R^2\setminus\{0\}
 \cong(0,\infty)\times F(1,1)\simeq S^1.
 \label{eq:AI_two_band_complement}
\end{equation}
Radial normalization to any fixed $\lambda=\lambda_0>0$ gives a deformation retraction onto one of the circles in the figure. Consequently, $\pi_1(M)\cong\Z$, which means that a closed loop of nondegenerate two-band Hamiltonians carries an integer winding around the origin.

\subsection{Triple degeneracy in \texorpdfstring{$3 \times 3$}{3x3} matrices}\label{sec:AI_class_3x3}

We next consider the minimal model of a triple degeneracy, given by traceless $3 \times 3$ real symmetric matrices. This matrix space $\mathcal{M}_3^{\mathbb{R}}$ is a five-dimensional real vector space $\mathbb{R}^5$ (with a basis given by real Gell-Mann matrices), and the only matrix with a triple degeneracy is the zero matrix $H = 0$. Removing this point leaves the complement homotopy equivalent to the $4$-dimensional sphere $S^4$.

From the stratification perspective, the same classifying space can be viewed as the double mapping cylinder
\begin{equation*}
 F(2,1) \longleftarrow F(1,1,1) \longrightarrow F(1,2).
\end{equation*}
We can give this double mapping cylinder a more concrete form. The endpoint Grassmannians are real projective planes, $F(2,1) \cong F(1,2) \cong \mathbb{R}P^2$. For the middle flag manifold $F(1,1,1) = \mathrm{O}(3)/\mathrm{O}(1)^3$, choosing an oriented eigenframe reduces the quotient to $\mathrm{SO}(3)/D_2$, where $D_2 \cong \mathbb{Z}_2 \times \mathbb{Z}_2$ consists of $\pi$-rotations about the three eigenaxes. Lifting through the double cover $\mathrm{SU}(2) \cong S^3 \to \mathrm{SO}(3)$ identifies the middle flag manifold as $F(1,1,1) \cong S^3/\mathsf{Q}_8$~\cite{Wu:2019,Bouhon:2020b}, where $\mathsf{Q}_8$ is the eight-element quaternion group (App.~\ref{app:real_flag_cohomology}). The double mapping cylinder therefore decomposes $S^4$ as~\cite{AlexandrinoBettiol:2015}
\begin{equation*}
 S^4\simeq\Bigl(\mathbb{R}P^2 \longleftarrow S^3/\mathsf{Q}_8 \longrightarrow \mathbb{R}P^2\Bigr).
\end{equation*}

\subsection{Triple degeneracies: \texorpdfstring{$\mathbb{Z}_2$}{Z2} similarity and lowest homotopy group}\label{sec:AI_triple_charge}

For a general $n$-band class-AI Hamiltonian ($n = l + m + 1$, $l, m \ge 1$) with the triple degeneracy $\lambda_l = \lambda_{l+1} = \lambda_{l+2}$ excluded, the classifying space $M$ retracts onto the real double mapping cylinder
\begin{equation}\label{eq:real_doblemapcyl}
 M\simeq \Bigl(F_{\mathbb{R}}(l+1, m) \longleftarrow F_{\mathbb{R}}(l, 1, m) \longrightarrow F_{\mathbb{R}}(l, m+1)\Bigr).
\end{equation}
We denote its three strata by $A = F_{\mathbb{R}}(l + 1, m)$, $B = F_{\mathbb{R}}(l, m + 1)$, and $X = F_{\mathbb{R}}(l, 1, m)$, with tautological bundles $E_l \oplus L \oplus E_m \simeq \mathbb{R}^n$ over $X$ (see Apps.~\ref{app:flag_cohomology} and \ref{app:real_flag_cohomology}) and forgetful projections $u \colon X \to A$ and $v \colon X \to B$. Because the higher-degree integral homology of $M$ involves complicated $\mathbb{Z}_2$-torsion, we focus on the fundamental group and the lowest nontrivial (co)homology and homotopy groups. Below, we state the main results referring to App.~\ref{app:AI_class} for the full derivations.

\subsubsection{Fundamental group}

In contrast with classes $\mathrm{A}$ and $\mathrm{AII}$, the Grassmannians $A = F_{\mathbb{R}}(l + 1, m)$ and $B = F_{\mathbb{R}}(l, m + 1)$ are not simply connected: for $n \ge 3$, they both satisfy $\pi_1(A) \cong \pi_1(B) \cong \mathbb{Z}_2$. We therefore cannot conclude immediately that $M(l, m)$ is simply connected, and must verify $\pi_1\bigl(M(l, m)\bigr) = 0$ before invoking the Hurewicz theorem.

First we need to determine the generator of $\pi_1\bigl(F_{\mathbb{R}}(r, n - r)\bigr) \cong \mathbb{Z}_2$. To do that, recall that a point in $F_{\mathbb{R}}(r, n - r)$ specifies an unoriented $r$-dimensional vector subspace $E_r \subset \mathbb{R}^n$ together with its orthogonal complement $E_{n-r}$. Equipping $E_r$ with an orientation gives the oriented Grassmannian $\mathrm{SO}(n)/[\mathrm{SO}(r) \times \mathrm{SO}(n - r)]$, a double cover of $F_{\mathbb{R}}(r, n - r)$ generalizing $S^2 \to \mathbb{R}P^2$ at $n = 3$. For $n \ge 3$, at least one block has dimension two or more, so the $2\pi$-rotation generating $\pi_1(\mathrm{SO}(n)) \cong \mathbb{Z}_2$ already lies inside the stabilizer $\mathrm{SO}(r) \times \mathrm{SO}(n - r)$, making this double cover simply connected. A closed loop in $F_{\mathbb{R}}(r, n - r)$ is therefore trivial if transporting a frame of $E_r$ around the loop preserves its orientation, and represents the unique generator of $\mathbb{Z}_2$ if it reverses the orientation. Concretely, this generator is given by a $\pi$-rotation in the plane spanned by one basis vector of $E_r$ and one of $E_{n-r}$, keeping all other basis vectors fixed. This rotation flips the sign of both vectors, so the two unoriented subspaces return to themselves while the orientation of each block reverses \cite{Wu:2019,Tiwari:2020}.

Now we are ready to apply the van Kampen theorem. The amalgamated product $\pi_1\bigl(M(l, m)\bigr) = \pi_1(A) *_{\pi_1(X)} \pi_1(B)$ is generated by $\pi_1(A)$ and $\pi_1(B)$, with the projections $u \colon X \to A$ and $v \colon X \to B$ identifying $u_*([\gamma]) = v_*([\gamma])$ in $\pi_1\bigl(M(l, m)\bigr)$ for every closed loop $\gamma$ in $X$. In $X$, we consider two loops obtained by rotating basis vectors of the tautological bundles, such that each projects nontrivially onto one Grassmannian and trivially onto the other.

Inside $X = F_{\mathbb{R}}(l, 1, m)$, consider a $\pi$-rotation in the plane spanned by one basis vector of $E_l$ and the middle line $L$, while fixing all other basis vectors. At angle $\pi$, the rotated vectors in $E_l$ and $L$ both flip sign, so all three unoriented blocks return to themselves, reversing the orientation of $E_l$ and $L$ and preserving the orientation of $E_m$. Under $u \colon X \to A$, where $E_l$ and $L$ merge into $E_l \oplus L$, both sign flips occur inside the same merged block and cancel, preserving the orientations of both $E_l \oplus L$ and $E_m$. By the orientation criterion above, $u$ maps this loop to the trivial element of $\pi_1(A)$. Under $v \colon X \to B$, by contrast, $E_l$ stays separate from the merged block $L \oplus E_m$, placing one sign flip in $E_l$ and the other in $L \oplus E_m$. The projected loop therefore reverses the orientation of both blocks and maps onto the generator of $\pi_1(B)$. Identifying the two images forces this generator to be trivial in $\pi_1(M(l,m))$.

Symmetrically, a $\pi$-rotation in $X$ in the plane spanned by $L$ and one basis vector of $E_m$ reverses the orientations of $L$ and $E_m$ while preserving the orientation of $E_l$. Under $v$, both sign flips cancel inside $L \oplus E_m$, preserving the orientations of both blocks and giving the trivial element of $\pi_1(B)$; under $u$, one sign flip sits in $E_l \oplus L$ and the other in $E_m$, reversing the orientation of both blocks and mapping onto the generator of $\pi_1(A)$. Identifying the two images thus trivializes $\pi_1(A)$ as well. Since $\pi_1\bigl(M(l, m)\bigr)$ is generated by $\pi_1(A)$ and $\pi_1(B)$, both $\mathbb{Z}_2$ factors vanish and we obtain
\begin{equation}\label{eq:AI_pi1}
 \pi_1\bigl(M(l, m)\bigr) = 0,
\end{equation}
confirming that the classifying space is simply connected.

\subsubsection{Similarity to class A over \texorpdfstring{$\mathbb{Z}_2$}{Z2}}

Over $\mathbb{Z}_2$ coefficients, the obstructions of real flag manifolds temporarily disappear, and the calculations of class $\mathrm{A}$ carry over, just with every degree halved. The mod-$2$ cohomology ring of $F_{\mathbb{R}}(n_1, \ldots, n_r)$ is generated by the Stiefel--Whitney classes of its band blocks, with the same relations as Chern classes in complex flag manifolds ~\cite{Borel:1953,MilnorStasheff:1974}. The $\mathbb{Z}_2$-Poincaré polynomial\footnote{In other words, the generating function of the ranks of (co)homology groups with $\mathbb{Z}_2$ coefficients.} of any real partial flag manifold is therefore the $q$-multinomial coefficient with $q = t$~\cite{Hatcher},
\begin{equation}\label{eq:AI_Z2_flag_poincare}
 P^{\mathbb{Z}_2}_{F_{\mathbb{R}}(n_1,\ldots,n_r)}(t)
 = \frac{[n]!_t}{\prod_{j=1}^{r} [n_j]!_t},
\end{equation}
replacing $t^2$ by $t$ in Poincaré polynomial for complex flag manifolds in Eq.~\eqref{eq:pp_flags}.

The Mayer--Vietoris sequence over $\mathbb{Z}_2$ then yields the same double-mapping-cylinder formula as Eq.~\eqref{eq:pp_triple},
\begin{equation}\label{eq:AI_Z2_triple_poincare}
 P^{\mathbb{Z}_2}_{M}(t)
 = 1 + t\Bigl[1 + P^{\mathbb{Z}_2}_{F(l,1,m)}(t)
   - P^{\mathbb{Z}_2}_{F(l+1,m)}(t)
   - P^{\mathbb{Z}_2}_{F(l,m+1)}(t)\Bigr],
\end{equation}
with the lowest nontrivial term being independent of $l$ and $m$
\begin{equation}\label{eq:AI_Z2_leading}
 P^{\mathbb{Z}_2}_{M}(t) = 1 + t^4 + \mathcal{O}(t^5).
\end{equation}
Hence $H_i(M; \mathbb{Z}_2) = 0$ for $0 < i < 4$ and $H_4(M; \mathbb{Z}_2) \cong \mathbb{Z}_2$.

By itself, however, Eq.~\eqref{eq:AI_Z2_leading} does not settle the integral classification. Both $\mathbb{Z}$ and a finite $2$-primary torsion group (such as $\mathbb{Z}_2$) reduce to $\mathbb{Z}_2$ modulo $2$, so $\mathbb{Z}_2$-homology alone cannot distinguish a stable integer charge from a torsion invariant.

\subsubsection{Integral homology and lowest homotopy group}\label{sec:AI_homotopy_results}

Resolving this ambiguity over $\mathbb{Z}$ yields the same lowest homotopy group as in the minimal three-band sphere $S^4$
\begin{equation}\label{eq:AI_triple_result}
 H_i(M; \mathbb{Z}) = 0 \quad (0 < i < 4),
 \qquad
 \pi_4(M) \cong H_4(M; \mathbb{Z}) \cong \mathbb{Z},
\end{equation}
for all band partitions $l, m \ge 1$. A triple degeneracy in class $\mathrm{AI}$ therefore carries a stable integer topological charge regardless of how many bands lie above or below it. This stable $\mathbb{Z}$ charge contrasts with twofold degeneracies, where both the primary invariant [$\pi_1(B\mathrm{O}) \cong \mathbb{Z}_2$] and the monopole charge of nodal rings [$\pi_2(B\mathrm{O}) \cong \mathbb{Z}_2$] stabilize to $\mathbb{Z}_2$~\cite{Fang:2015,Zhao:2016,Bzdusek:2017}.

Although the lowest homotopy group $\pi_4\bigl(M(l,m)\bigr) \cong \mathbb{Z}$ is the same for all partitions, its cohomological meaning depends on $(l, m)$. In the minimal three-band case $(l, m) = (1, 1)$, both spaces $A \cong B \cong \mathbb{R}P^2$ have vanishing degree-$4$ real cohomology, so the generator of $H^4\bigl(M(1,1); \mathbb{R}\bigr) \cong \mathbb{R}$ comes through the connecting homomorphism $\delta$ from the degree-$3$ winding class on the middle flag manifold $X \cong S^3/\mathsf{Q}_8$ (see App.~\ref{app:real_flag_cohomology}). This mirrors classes $\mathrm{A}$ and $\mathrm{AII}$, where the relevant (co)homology group comes from the middle space of the double mapping cylinder.

For four or more bands ($l + m \ge 3$), the image of the connecting homomorphism $\delta$ in $H^4\bigl(M(l,m); \mathbb{R}\bigr)$ vanishes. Instead, the degree-$4$ generator is built from first Pontryagin classes on the Grassmannians $A$ and $B$. When $l \ge 2$ and $m \ge 2$, the first Pontryagin classes of both Grassmannians pull back to the same class $p_1(E_l)$ on $X$, so the degree-$4$ invariant becomes a combination of $p_1(E_{l+1})$ on $A$ and $p_1(E_l)$ on $B$. When $l = 1$ and $m \ge 2$, the space $B \cong \mathbb{R}P^{m+1}$ has $H^4(B; \mathbb{R}) = 0$, leaving only $p_1(E_2)$ on $A = F_{\mathbb{R}}(2, m)$. Symmetrically, when $l \ge 2$ and $m = 1$, we have $H^4(A; \mathbb{R}) = 0$ on $A \cong \mathbb{R}P^{l+1}$, leaving only $p_1(E_l)$ on $B = F_{\mathbb{R}}(l, 2)$. In Sec.~\ref{sec:AI_general_band_invariant}, we translate this Pontryagin structure into an explicit band invariant.

\subsection{Stable limit}

Having established the lowest homotopy group of a triple degeneracy for arbitrary finite band numbers, we now examine the stable limit $l, m \to \infty$. 
We construct the stable classifying space of a triple degeneracy by adding trivial real bands below and above the degenerate cluster, following the same steps as in class $\mathrm{A}$ (Sec.~\ref{sec:A_stable_limit}). First, fix $l$ and send $m \to \infty$. The endpoint Grassmannians $F_{\mathbb{R}}(l + 1, m) = \Gr_{l+1}(\mathbb{R}^{l+m+1})$ and $F_{\mathbb{R}}(l, m + 1) = \Gr_l(\mathbb{R}^{l+m+1})$ approach the classifying spaces $B\mathrm{O}(l + 1)$ and $B\mathrm{O}(l)$ of real vector bundles~\cite{MilnorStasheff:1974,May:1999}. Writing the middle flag manifold as the quotient
\begin{equation}F_{\mathbb{R}}(l, 1, m) = V_{l+1}(\mathbb{R}^{l+m+1})/[\mathrm{O}(l) \times \mathrm{O}(1)],
\end{equation}
the infinite real Stiefel manifold $V_{l+1}(\mathbb{R}^\infty)$ is contractible by the same rotation argument as in Sec.~\ref{sec:A_stable_limit}~\cite{Husemoller:1994,May:1999}. Hence the limit $m\to\infty$ is
\begin{equation}
\varinjlim_{m \to \infty} F_{\mathbb{R}}(l, 1, m) \simeq B\mathrm{O}(l) \times B\mathrm{O}(1), 
\end{equation}
where $B\mathrm{O}(1) \simeq \mathbb{R}P^\infty$. At this stage the double mapping cylinder reads 
\begin{equation}
B\mathrm{O}(l + 1) \leftarrow B\mathrm{O}(l) \times B\mathrm{O}(1) \to B\mathrm{O}(l),
\end{equation}
where the left map assigns $E_l \oplus L$ to $(E_l, L)$ and the right map forgets $L$.

Next, we send $l \to \infty$ by adding trivial real bands to the upper block, which stabilizes $B\mathrm{O}(l)$ to $B\mathrm{O}$. The limiting double mapping cylinder is therefore
\begin{equation}\label{eq:AI_stable_cylinder}
 M_\infty \simeq \Bigl(B\mathrm{O} \longleftarrow B\mathrm{O} \times B\mathrm{O}(1) \longrightarrow B\mathrm{O}\Bigr).
\end{equation}
Over $\mathbb{Z}_2$, the cohomology ring $H^*(B\mathrm{O}; \mathbb{Z}_2) \cong \mathbb{Z}_2[w_1, w_2, \ldots]$~\cite{MilnorStasheff:1974} has Poincaré series $P^{\mathbb{Z}_2}_{B\mathrm{O}}(t) = 1/\psi_\infty(t)$, where $\psi_\infty(t) := \prod_{j=1}^{\infty} (1 - t^j)$, while $P^{\mathbb{Z}_2}_{B\mathrm{O}(1)}(t) = 1/(1 - t)$. By the Künneth formula over $\mathbb{Z}_2$, substituting these series into Eq.~\eqref{eq:AI_Z2_triple_poincare} yields the stable $\mathbb{Z}_2$-Poincaré series
\begin{equation}\label{eq:AI_stable_Z2_series}
 P^{\mathbb{Z}_2}_{M_\infty}(t)
 = 1 + t\left[1 + \frac{2t - 1}{(1 - t)\psi_\infty(t)}\right]
 = 1 + t^4 + 2t^5 + 5t^6 + 8t^7 + \mathcal{O}(t^8),
\end{equation}
which is the $q = t$ counterpart of Eq.~\eqref{eq:A_stable_series} and matches the formal $l, m \to \infty$ limit of Eq.~\eqref{eq:AI_Z2_triple_poincare}.

Over $\mathbb{R}$, Eq.~\eqref{eq:AI_stable_cylinder} simplifies even further. Because $H^*(B\mathrm{O}; \mathbb{R}) \cong \mathbb{R}[p_1, p_2, \ldots]$ is generated by the Pontryagin classes in degrees $4j$~\cite{MilnorStasheff:1974} whereas $H^*(B\mathrm{O}(1); \mathbb{R}) \cong \mathbb{R}$ vanishes in all positive degrees, the identity $p(E \oplus L) = p(E)$ implies that both maps in Eq.~\eqref{eq:AI_stable_cylinder} induce the identity on $H^*(B\mathrm{O}; \mathbb{R})$. The real Mayer--Vietoris sequence therefore collapses in every degree and gives
\begin{equation}\label{eq:AI_stable_real_cohom}
 H^*(M_\infty; \mathbb{R}) \cong \mathbb{R}[p_1, p_2, \ldots].
\end{equation}
Thus every free cohomology class of $M_\infty$ lies in a degree divisible by $4$ (coming from compatible Pontryagin classes on the two endpoints), while all classes in degrees $5, 6, 7$ and other non-multiples of $4$ appearing in Eq.~\eqref{eq:AI_stable_Z2_series} arise entirely from $2$-primary torsion in integral cohomology. Combining Eqs.~\eqref{eq:AI_stable_Z2_series} and~\eqref{eq:AI_stable_real_cohom} by the same reasoning as in Sec.~\ref{sec:AI_triple_charge} (and App.~\ref{app:AI_class}) confirms that the lowest nontrivial homotopy group stabilizes to $\pi_4(M_\infty)\cong \mathbb{Z}$.

\subsection{Higher-order degeneracies}\label{sec:AI_higher}

We conclude the discussion of class $\mathrm{AI}$ by describing the classifying space $M^{(k)}(l, m)$ of a general $k$-fold degeneracy. It follows the exact same mapping simplex construction as in class $\mathrm{A}$ (Sec.~\ref{sec:class_A_higher}). Shrinking all gaps outside the $k$-fold eigenvalue block to zero and normalizing the $k - 1$ internal gaps retracts the eigenvalue space onto the $(k - 2)$-dimensional simplex $\Delta^{k-2}$. To each face labeled by an ordered partition $(n_1, \ldots, n_r)$, we attach the real partial flag manifold $F_{\mathbb{R}}(n_1, \ldots, n_r)$, glued to boundary faces by the projections merging adjacent eigenvalue blocks. In the stable limit $l, m \to \infty$ at fixed $k$, each flag manifold associated with a simplex face approaches $B\mathrm{O} \times \prod_{j=2}^{r-1} B\mathrm{O}(n_j)$, directly paralleling Sec.~\ref{sec:class_A_higher}.

To study the (co)homology of $M^{(k)}(l, m)$ for arbitrary band partitions $l, m \ge 1$, we first work over $\mathbb{Z}_2$, where the calculation scheme of class $\mathrm{A}$ carries over with $q = t$. Because the mod-$2$ Schubert basis preserves the disjoint-subset property at every stage, the recurrence for class $\mathrm{A}$ holds directly for $P^{\mathbb{Z}_2}_{M^{(k)}(l,m)}(t)$ using $\mathbb{Z}_2$-Poincare polynomials for real flag manifolds in Eq.~\eqref{eq:AI_Z2_flag_poincare}. To evaluate its lowest nontrivial term by induction on $l + m$, we start from the minimal case ($l = m = 1$, $n = k$). Traceless $k \times k$ real symmetric matrices form a vector space of dimension
\begin{equation}\label{eq:AI_codim}
 \delta^{\mathrm{AI}}(k) = \frac{k(k + 1)}{2} - 1,
\end{equation}
which equals the codimension of a generic $k$-fold degeneracy in class $\mathrm{AI}$~\cite{Iliasov:2026}. Removing the zero matrix $H = 0$ identifies the classifying space as a sphere
\begin{equation*}
 M^{(k)}(1, 1) \simeq S^{d(k)},
 \qquad
 d(k) := \delta^{\mathrm{AI}}(k) - 1 = \frac{k(k + 1)}{2} - 2,
\end{equation*}
recovering $S^1$ at $k = 2$ and $S^4$ at $k = 3$, with $P^{\mathbb{Z}_2}_{M^{(k)}(1,1)}(t) = 1 + t^{d(k)}$. Because $d(k + 1) - 1 = d(k) + k \ge d(k) + 2$, the induction on $l + m$ via Eq.~\eqref{eq:higher_Poincare_slicing} yields
\begin{equation}\label{eq:AI_higher_Z2_poincare}
 P^{\mathbb{Z}_2}_{M^{(k)}(l,m)}(t)
 = 1 + t^{d(k)} + \mathcal{O}\bigl(t^{d(k) + 1}\bigr)
\end{equation}
for every $k \ge 2$ and $l, m \ge 1$. In particular, $H_i\bigl(M^{(k)}(l, m); \mathbb{Z}_2\bigr) = 0$ for $0 < i < d(k)$ and $H_{d(k)}\bigl(M^{(k)}(l, m); \mathbb{Z}_2\bigr) \cong \mathbb{Z}_2$.

Over $\mathbb{Z}$, however, the lowest homology and homotopy groups can change once additional bands are present. In the minimal case, the sphere $M^{(k)}(1, 1) \simeq S^{d(k)}$ always gives an integer lowest homotopy group, $\pi_{d(k)}\bigl(M^{(k)}(1, 1)\bigr) \cong \mathbb{Z}$, for every $k \ge 2$. Once extra bands are added, Eq.~\eqref{eq:AI_higher_Z2_poincare} alone does not determine whether this integer group survives or acquires torsion, and unlike classes $\mathrm{A}$ and $\mathrm{AII}$, we expect nontrivial dependence on the number of bands in class $\mathrm{AI}$. Already at $k = 2$, adding a third band reduces the two-band invariant $\pi_1(S^1) \cong \mathbb{Z}$ (Sec.~\ref{sec:AI_two_band}) to $\pi_1\bigl(F_{\mathbb{R}}(l, m)\bigr) \cong \mathbb{Z}_2$. A direct indication for general $k$ comes from Alexander duality with a single additional band [see App.~\ref{app:alexander_AI}], which gives
\begin{equation*}
 H_{d(k)}\bigl(M^{(k)}(2,1); \mathbb{Z}\bigr)
 \cong H^k(\mathbb{R}P^k; \mathbb{Z})
 \cong \begin{cases}
  \mathbb{Z}, & k \text{ odd}, \\
  \mathbb{Z}_2, & k \text{ even}.
 \end{cases}
\end{equation*}
For odd $k$ (such as $k = 3$ in four bands), $\mathbb{R}P^k$ is orientable and the integer group survives, whereas for even $k$ (such as $k = 4$ in five bands), non-orientability collapses the lowest homology group to $\mathbb{Z}_2$. Since $\pi_1\bigl(M^{(k)}(l, m)\bigr) = 0$ for $k \ge 3$ by inductive application of the van Kampen theorem, and $H_i\bigl(M^{(k)}(2, 1); \mathbb{Z}\bigr) = 0$ for $0 < i < d(k)$ (App.~\ref{app:alexander_AI}), the Hurewicz theorem directly establishes this odd/even parity dependence for $\pi_{d(k)}\bigl(M^{(k)}(2, 1)\bigr)$. We expect this result to persist for arbitrary $l, m$ once additional bands are present; however, a rigorous proof lies beyond the scope of the present work.

\section{Class $\mathrm{AIII}$}\label{sec:class_AIII}

\subsection{Stratification structure}\label{sec:AIII_strat}

The stratification structure of the space of $2n\times 2n$ matrices in the $\mathrm{AIII}$ class is similar to that of other classes. However, there are several important differences:
\begin{itemize}
\item First, the space $\Lambda_n$ of eigenvalues becomes a space of ordered non-negative eigenvalues, due to the chiral symmetry. Alternatively, we can think about them as singular values of a matrix. 

\item The second difference is that, even if all eigenvalues are non-zero, the spaces attached to the cells in $\Lambda_n$ are no longer flag manifolds, but more general homogeneous spaces. We denote them as $G(0;n_1,\ldots n_r)$ where $(n_1,\ldots n_r)$ is an ordered partition corresponding to the degeneracies of eigenvalues in a cell of $\Lambda_n$.

\item The last difference is that, compared with other classes, there is a special eigenvalue $\lambda=0$, which induces a different structure of the attached space when present. We denote such spaces $G(n_0; n_1,\ldots n_r)$, where $n_0$ is the multiplicity of the zero eigenvalue in the space of $\Lambda_n$.
\end{itemize}

We construct the stratification as follows. For a fixed multiplicity $n_0$ of the zero eigenvalue, the remaining positive eigenvalues have the same stratification structure as $(n - n_0) \times (n - n_0)$ matrices in class $\mathrm{A}$. Each stratum is therefore labeled by a modified ordered partition $(n_0; n_1, \ldots, n_r)$ of $n$: the first entry $n_0$ corresponds to the zero eigenvalue and can take the value $0$, while any remaining entries are positive integers. For example, $n = 2$ gives the diagram shown in Fig.~\ref{fig:AIII_2bands}, where arrows connect neighboring strata and indicate the projections between the corresponding attached spaces. Observe that this diagram has the same structure as the stratification diagram for $3 \times 3$ matrices in class $\mathrm{A}$, shown in Fig.~\ref{fig:A_3bands}.

In fact, this structural correspondence holds for every $n$: the stratification diagram of the $2n \times 2n$ matrix space in class $\mathrm{AIII}$ matches that of the $(n + 1) \times (n + 1)$ matrix space in class $\mathrm{A}$. Explicitly, it adds $1$ to $n_0$ in each class-$\mathrm{AIII}$ partition, while the inverse subtracts $1$ from the first entry of each class-$\mathrm{A}$ partition. We make this correspondence between the diagrams of classes $\mathrm{A}$ and $\mathrm{AIII}$ precise in Sec.~\ref{sec:AIII_higher}, where we construct the mapping simplices for higher-order degeneracies. Consequently, classifying $4$-fold zero-energy degeneracies in class $\mathrm{AIII}$ reduces to double mapping cylinders, just as for $3$-fold degeneracies in class $\mathrm{A}$.

\begin{figure}[t]
\centering

\begin{minipage}[t]{0.46\textwidth}
\centering
\begin{tikzcd}[column sep=small]
& (0;1,1) \arrow[dl] \arrow[dr] &\\
(0;2)\arrow[dr] && (1;1) \arrow[dl] \\
& (2)
\end{tikzcd}

\captionsetup{width=\linewidth}
\caption{Diagram for $4\times 4$ matrix space in class $\mathrm{AIII}$.}
\label{fig:AIII_2bands}
\end{minipage}
\hspace{0.05\textwidth}
\begin{minipage}[t]{0.46\textwidth}
\centering
\begin{tikzcd}[column sep=small]
& (1,1,1) \arrow[dl] \arrow[dr] &\\
(1,2)\arrow[dr] && (2,1) \arrow[dl] \\
& (3)
\end{tikzcd}

\captionsetup{width=\linewidth}
\caption{Diagram for $3\times 3$ matrix space in class $\mathrm{A}$. Compared with Fig.~\ref{fig:Lambda_3_strata}, the left and right branches are swapped to make the correspondence with class $\mathrm{AIII}$ clearer.}
\label{fig:A_3bands}
\end{minipage}

\end{figure}

\subsection{Attached homogeneous spaces}\label{sec:AIII_attached}

To complete the stratification, we now determine the homogeneous spaces $G(n_0; n_1, \ldots, n_r)$ attached to the cells of $\Lambda_n$, i.e., the spaces describing eigenvector degrees of freedom. Below, we present a concise derivation using the singular-value-decomposition (SVD) approach of Ref.~\cite{Iliasov:2026}.\footnote{Such homogeneous spaces of matrices with prescribed singular values have been studied previously in many contexts, including optimal control~\cite{Smith:1991,Helmke:1994}, entanglement of quantum states~\cite{Sinolecka:2002,Bengtsson:2017}, and orbits of symmetric spaces~\cite{Dadok:1985,PalaisTerng:1988}.}

By definition, chiral symmetry means that there exists a unitary Hermitian matrix $\mathcal{S}$ satisfying
\begin{equation*}
 \mathcal{S}^2 = I_{2n}, \qquad \{H, \mathcal{S}\} = 0,
\end{equation*}
where $I_m$ denotes the $m \times m$ identity matrix. For $2n \times 2n$ Hamiltonians, it is standard to choose the chiral basis $\mathcal{S} = \sigma_z \otimes I_n$. Anticommutation with $\mathcal{S}$ then forces $H$ to have the block-off-diagonal form
\begin{equation}\label{eq:block_h}
 H = \begin{pmatrix} 0 & q \\ q^{\dagger} & 0 \end{pmatrix},
\end{equation}
where $q \in \mathbb{C}^{n \times n}$ is an arbitrary complex matrix.

Because $q$ is unconstrained, we can write it in terms of its singular value decomposition,
\begin{equation*}
 q = U \Sigma V^{\dagger} = \sum_{j=1}^{n} \lambda_j \, |u_j\rangle\langle v_j|,
\end{equation*}
where $U, V \in \mathrm{U}(n)$ have orthonormal columns $|u_j\rangle$ and $|v_j\rangle$, and the diagonal matrix $\Sigma = \mathrm{diag}(\lambda_1, \ldots, \lambda_n)$ collects the ordered singular values $0 \le \lambda_1 \le \cdots \le \lambda_n$. Since $q |v_j\rangle = \lambda_j |u_j\rangle$ and $q^{\dagger} |u_j\rangle = \lambda_j |v_j\rangle$, direct multiplication gives
\begin{equation*}
 H \begin{pmatrix} |u_j\rangle \\ \pm |v_j\rangle \end{pmatrix}
 = \pm \lambda_j \begin{pmatrix} |u_j\rangle \\ \pm |v_j\rangle \end{pmatrix},
 \qquad j = 1, \ldots, n.
\end{equation*}
The nonnegative eigenvalues of $H$ therefore coincide with the singular values of $q$. Each positive singular value $\lambda_j > 0$ yields a pair of eigenvalues $\pm \lambda_j$ related by chiral symmetry, while each zero singular value $\lambda_j = 0$ yields two zero-energy eigenstates, which may be taken as $(|u_j\rangle, 0)^{T}$ and $(0, |v_j\rangle)^{T}$. The choice of a cell in $\Lambda_n$ labeled by $(n_0; n_1, \ldots, n_r)$ fixes the diagonal matrix
\begin{equation*}
 \Sigma = \mathrm{diag}\bigl(0_{n_0}, \lambda'_1 I_{n_1}, \ldots, \lambda'_r I_{n_r}\bigr),
 \qquad 0 < \lambda'_1 < \lambda'_2 < \cdots < \lambda'_r,
\end{equation*}
where $0_{n_0}$ denotes the $n_0 \times n_0$ zero block, absent when $n_0 = 0$, and $\lambda'_j$ is the eigenvalue corresponding to a degeneracy block. The attached space $G(n_0; n_1, \ldots, n_r)$ is then the orbit $\{ U \Sigma V^{\dagger} \mid U, V \in \mathrm{U}(n) \}$, obtained by quotienting $\mathrm{U}(n) \times \mathrm{U}(n)$ by the stabilizer consisting of pairs $(W_L, W_R) \in \mathrm{U}(n) \times \mathrm{U}(n)$ that leave $q = U \Sigma V^{\dagger}$ unchanged
\begin{equation}\label{eq:AIII_stabilizer_cond}
 W_L \Sigma W_R^{\dagger} = \Sigma \,\iff\, W_L \Sigma = \Sigma W_R
\end{equation}
From these relations we have $W_L \Sigma^2 W_L^{\dagger} = \Sigma^2$ and $W_R \Sigma^2 W_R^{\dagger} = \Sigma^2$, so both $W_L$ and $W_R$ must be block-diagonal with blocks of sizes $(n_0; n_1, \ldots, n_r)$.

Let us first assume that $n_0 = 0$, so that all singular values are strictly positive. Within each degenerate block of size $n_j$, dividing $W_L \Sigma = \Sigma W_R$ by $\lambda'_j > 0$ forces the corresponding blocks of $W_L$ and $W_R$ to coincide. The stabilizer therefore consists of simultaneous right multiplications $(U, V) \mapsto (U W, V W)$ by block-diagonal unitary matrices $W \in \mathrm{U}(n_1) \times \cdots \times \mathrm{U}(n_r)$, which gives
\begin{equation}\label{eq:G_space_nnot0}
 G(0; n_1, n_2, \ldots, n_r)
 = \frac{\mathrm{U}(n) \times \mathrm{U}(n)}{\mathrm{U}(n_1) \times \mathrm{U}(n_2) \times \cdots \times \mathrm{U}(n_r)}
 \cong F(n_1, n_2, \ldots, n_r) \times \mathrm{U}(n).
\end{equation}

The diffeomorphism on the right-hand side of Eq.~\eqref{eq:G_space_nnot0} is easiest to see by changing variables from $(U, V)$ to $(U, z)$, where $z := U V^{\dagger} \in \mathrm{U}(n)$. The matrix $z$ is a unitary matrix in the polar decomposition $q = (U \Sigma U^{\dagger}) z$, obtained by flattening all positive singular values to $1$. Under the  stabilizer action $(U, V) \sim (U W, V W)$, the matrix $z$ is invariant,
\begin{equation*}
 (U W)(V W)^{\dagger} = U W W^{\dagger} V^{\dagger} = U V^{\dagger} = z.
\end{equation*}
In the coordinates $(U, z)$, the equivalence relation therefore acts only on the first factor, $(U, z) \sim (U W, z)$, while leaving $z \in \mathrm{U}(n)$ untouched. Taking the quotient yields $G(0; n_1, n_2, \ldots, n_r)  \cong F(n_1, \ldots, n_r) \times \mathrm{U}(n)$, establishing Eq.~\eqref{eq:G_space_nnot0}. As a consistency check, when all positive eigenvalues are degenerate ($n_1=n$), the flag manifold $F(n)$ reduces to a point and we recover $G(0; n) \cong \mathrm{U}(n)$, the standard classifying space of the $\mathrm{AIII}$ class.

We now turn to the case $n_0 > 0$, where zero eigenvalues are present. On each positive block of size $n_j$ ($j \ge 1$), the condition \eqref{eq:AIII_stabilizer_cond} still enforces equal rotations in $W_L$ and $W_R$, contributing the diagonal subgroup $\mathrm{U}(n_1) \times \cdots \times \mathrm{U}(n_r)$ to the stabilizer. On the zero block $0_{n_0}$, however, the first $n_0$ columns of $U$ and $V$ do not enter $q = U \Sigma V^{\dagger}$ at all, so the condition \eqref{eq:AIII_stabilizer_cond}  imposes no relation between the upper-left $n_0 \times n_0$ blocks. In other words, the zero-energy eigenspaces of positive and negative chirality can be rotated independently without changing $H$.

To illustrate this structure before writing the general formula, consider the case $n_0{=}n{-}1$, where only the largest singular value $\lambda_n=\lambda'_1 > 0$ is nonzero. The SVD then reduces to a single outer product,
\begin{equation*}
 q = \lambda_n |u_n\rangle\langle v_n|,
\end{equation*}
where $|u_n\rangle$ and $|v_n\rangle$ are unit vectors in $\mathbb{C}^n$. The remaining $n - 1$ columns spanning their orthogonal complements drop out of $q$, corresponding to independent $\mathrm{U}(n - 1)$ rotations on the left and right. Eigenvector degrees of freedom for both parts of the stabilizer therefore parametrize the sphere $S^{2n-1} \cong \mathrm{U}(n)/\mathrm{U}(n - 1)$. Since multiplying both $|u_n\rangle$ and $|v_n\rangle$ by a common phase in $\mathrm{U}(1)$ leaves $|u_n\rangle\langle v_n|$ unchanged, we still quotient by this diagonal $\mathrm{U}(1)$ action and obtain
\begin{equation*}
 G(n - 1; 1)
 = \frac{\bigl[\mathrm{U}(n)/\mathrm{U}(n - 1)\bigr] \times \bigl[\mathrm{U}(n)/\mathrm{U}(n - 1)\bigr]}{\mathrm{U}(1)}
 \cong \frac{S^{2n-1} \times S^{2n-1}}{\mathrm{U}(1)}.
\end{equation*}

For an arbitrary partition $(n_0, n_1, \ldots, n_r)$, we first quotient $\mathrm{U}(n) \times \mathrm{U}(n)$ by the independent zero-sector stabilizer $\mathrm{U}(n_0) \times \mathrm{U}(n_0)$. Quotienting further by the diagonal stabilizer of the positive blocks yields the general attached homogeneous space
\begin{equation}\label{eq:G_space_general}
\begin{aligned}
 G(n_0; n_1, \ldots, n_r)
 &= \frac{\mathrm{U}(n) \times \mathrm{U}(n)}{\bigl[\mathrm{U}(n_0) \times \mathrm{U}(n_0)\bigr] \times \mathrm{U}(n_1) \times \cdots \times \mathrm{U}(n_r)} \\
 &= \frac{\bigl[\mathrm{U}(n)/\mathrm{U}(n_0)\bigr] \times \bigl[\mathrm{U}(n)/\mathrm{U}(n_0)\bigr]}{\mathrm{U}(n_1) \times \cdots \times \mathrm{U}(n_r)},
\end{aligned}
\end{equation}
which reduces to Eq.~\eqref{eq:G_space_nnot0} when $n_0 = 0$.

Finally, for $n_0 = 1$, which appears on the boundary of the $4$-fold degeneracy cylinder in Secs.~\ref{sec:AIII_simplest} and~\ref{sec:AIII_4fold}, Eq.~\eqref{eq:G_space_general} also simplifies to a direct product. In this case, any stabilizer $(W_L, W_R)$ decomposes into a diagonal part $W \in \mathrm{U}(1) \times \mathrm{U}(n_1) \times \cdots \times \mathrm{U}(n_r)$, acting as $(U, V) \mapsto (U W, V W)$, and a relative phase $e^{i\phi} \in \mathrm{U}(1)$ between the $1 \times 1$ zero-energy blocks, acting as $(U, V) \mapsto \bigl(U\,\mathrm{diag}(e^{i\phi}, I_{n-1}),\, V\bigr)$. Because $\mathrm{diag}(e^{i\phi}, I_{n-1})$ commutes with $W$, we can take the quotient in two steps in the coordinates $(U, z)$ with $z = U V^{\dagger}$. First, quotienting by the diagonal action leaves $z$ invariant and reduces $U$ to the flag manifold $F(1, n_1, \ldots, n_r)$, yielding $F(1, n_1, \ldots, n_r) \times \mathrm{U}(n)$. Second, the remaining relative $\mathrm{U}(1)$ phase leaves this flag unchanged and acts only on $z$ as $z \mapsto U\,\mathrm{diag}(e^{i\phi}, I_{n-1}) V^{\dagger}$, multiplying $\det z$ by $e^{i\phi}$. Factoring out this additional $\mathrm{U}(1)$ phase from $z \in \mathrm{U}(n)$ therefore gives $\mathrm{U}(n)/\mathrm{U}(1) \cong \mathrm{SU}(n)$ by fixing $\det z = 1$, independently of the flag. Consequently,
\begin{equation*}
 G(1; n_1, \ldots, n_r)
 \cong F(1, n_1, \ldots, n_r) \times \frac{\mathrm{U}(n)}{\mathrm{U}(1)}
 \cong F(1, n_1, \ldots, n_r) \times \mathrm{SU}(n),
\end{equation*}
whereas for $n_0 \ge 2$ the independent $\mathrm{U}(n_0)$ rotations do not decouple into a direct product.

\subsection{The simplest non-trivial case}\label{sec:AIII_simplest}

\begin{figure}
\centering
\begin{tikzcd}[column sep=small]
& (0;1,1) \arrow[dl] \arrow[dr] &\\
(0;2) &&  (1;1)
\end{tikzcd}
\caption{Double mapping cylinder of $4$-fold degeneracy in class $\mathrm{AIII}$.}
\label{fig:AIII_4fold}
\end{figure}
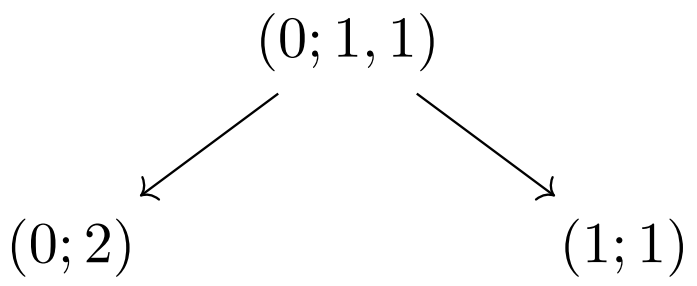

In this section we consider the simplest nontrivial case: a $4$-fold zero-energy degeneracy in $4 \times 4$ Hamiltonians ($n = 2$). Its classifying space $M$ retracts onto the double mapping cylinder in Fig.~\ref{fig:AIII_4fold}. Substituting the attached spaces from Sec.~\ref{sec:AIII_attached} and using $F(1,1) \cong \mathbb{C}P^1$, we obtain
\begin{equation}\label{eq:AIII_simplecase}
 \mathrm{U}(2)
 \xlongleftarrow{u} \mathbb{C}P^1 \times \mathrm{U}(2)
 \xlongrightarrow{v} \mathbb{C}P^1 \times \mathrm{SU}(2).
\end{equation}
The left map $u$ sends $\mathbb{C}P^1$ to a point and acts as the identity on $\mathrm{U}(2)$, while the right map $v$ is more involved because it removes the relative phase $\mathrm{U}(1)$ depending on $\mathbb{C}P^1$ (App.~\ref{app:poincare_property_AIII}). Its explicit form is not needed below, and we proceed as in class $\mathrm{A}$.

First, the fundamental group vanishes by the van Kampen theorem. Letting $A$, $B$, and $A \cap B$ denote the two mapping cylinders and their intersection [homotopically equivalent to the left, right, and middle spaces of Eq.~\eqref{eq:AIII_simplecase}], we have $\pi_1(A) \cong \pi_1(A \cap B) \cong \mathbb{Z}$ from the $\mathrm{U}(2)$ factors, whereas $\pi_1(B) = 0$. Because $u$ acts as the identity on $\mathrm{U}(2)$, amalgamating over $\pi_1(A \cap B)$ trivializes the $\mathbb{Z}$ generator and gives $\pi_1(M) = 0$.

Now let us turn to the cohomology groups via the Mayer--Vietoris sequence~\eqref{eq:A_MV_cohom}, taking integer coefficients throughout. For convenience, we repeat the sequence here
\begin{align}
 0 &\longrightarrow H^0(M)
    \xrightarrow{\;(j_A^*,\, j_B^*)\;} H^0(A) \oplus H^0(B)
    \xrightarrow{\;u^* - v^*\;} H^0(A \cap B)
    \xrightarrow{\;\delta\;} H^1(M)
    \longrightarrow \cdots \nonumber\\
 \cdots &\longrightarrow H^i(M)
    \xrightarrow{\;(j_A^*,\, j_B^*)\;} H^i(A) \oplus H^i(B)
    \xrightarrow{\;u^* - v^*\;} H^i(A \cap B)
    \xrightarrow{\;\delta\;} H^{i+1}(M)
    \longrightarrow \cdots
    \label{eq:AIII_MV_cohom}
\end{align}

As in class $\mathrm{A}$, the map $u^* - v^*$ from $H^i(A) \oplus H^i(B)$ to $H^i(A \cap B)$ is injective onto a direct summand\footnote{A subgroup $K \subseteq G$ is a \emph{direct summand} if $G = K \oplus C$ for some subgroup $C$. Over $\mathbb{Z}$, injectivity alone still allows torsion in the quotient $G/K$ (as for $\mathbb{Z} \xrightarrow{\times 2} \mathbb{Z}$, with quotient $\mathbb{Z}_2$). When $G$ is free abelian, for $K$ being a direct summand ensures that $G/K \cong C$ is torsion-free.} for every $i > 0$ (proved for all $n \ge 2$ in App.~\ref{app:poincare_property_AIII}). Even though cells of both even and odd dimensions appear here, this still splits the sequence into short exact pieces for every $i > 0$. Specifically, exactness at $H^i(A) \oplus H^i(B)$ forces $(j_A^*,\, j_B^*) = 0$ for every $i > 0$, and applying this property in degree $i + 1$ makes $\delta$ surjective. Equation~\eqref{eq:AIII_MV_cohom} therefore splits directly into the short exact sequences
\begin{equation}\label{eq:AIII_MV_ses}
 0 \longrightarrow H^i(A) \oplus H^i(B)
   \xrightarrow{\;u^* - v^*\;} H^i(A \cap B)
   \xrightarrow{\;\delta\;} H^{i+1}(M)
   \longrightarrow 0,
 \qquad i \ge 1,
\end{equation}
while degree $i = 0$ yields $H^0(M) \cong \mathbb{Z}$ and $H^1(M) = 0$ by path-connectedness and $(j_A^*,\, j_B^*) = 0$ at $i = 1$, just as in Sec.~\ref{sec:class_A_cohomology}.

All groups $H^d(M)$ are therefore torsion-free and obey the same Poincar\'e polynomial formula for double mapping cylinder as in class $\mathrm{A}$
\begin{equation}
P_M(t) = 1 + t\bigl[1 + P_{A \cap B}(t) - P_A(t) - P_B(t)\bigr].\label{eq:poincareAIII_doublemapcyl}
\end{equation}

From the Poincar\'e polynomials of $\mathbb{C}P^1\cong S^2$, $\mathrm{SU}(2)\cong S^3$, and $\mathrm{U}(2)\cong S^1\times S^3$, we obtain
\begin{align*}
 P_{A \cap B}(t) &= (1 + t^2)(1 + t)(1 + t^3) = 1 + t + t^2 + 2t^3 + t^4 + t^5 + t^6, \\
 P_A(t) &= (1 + t)(1 + t^3) = 1 + t + t^3 + t^4, \\
 P_B(t) &= (1 + t^2)(1 + t^3) = 1 + t^2 + t^3 + t^5,
\end{align*}
and hence
\begin{equation*}
 P_M(t) = 1 + t\bigl[1 + P_{A \cap B}(t) - P_A(t) - P_B(t)\bigr] = 1 + t^7.
\end{equation*}

Since $H^*(M)$ is torsion-free, the universal coefficient theorem gives $H_d(M) \cong H^d(M)$, so $M$ has the integral homology of $S^7$. Together with $\pi_1(M) = 0$, this confirms that the double mapping cylinder~\eqref{eq:AIII_simplecase} is homotopically equivalent to $S^7$.

\subsection{General $4$-fold degeneracy}\label{sec:AIII_4fold}

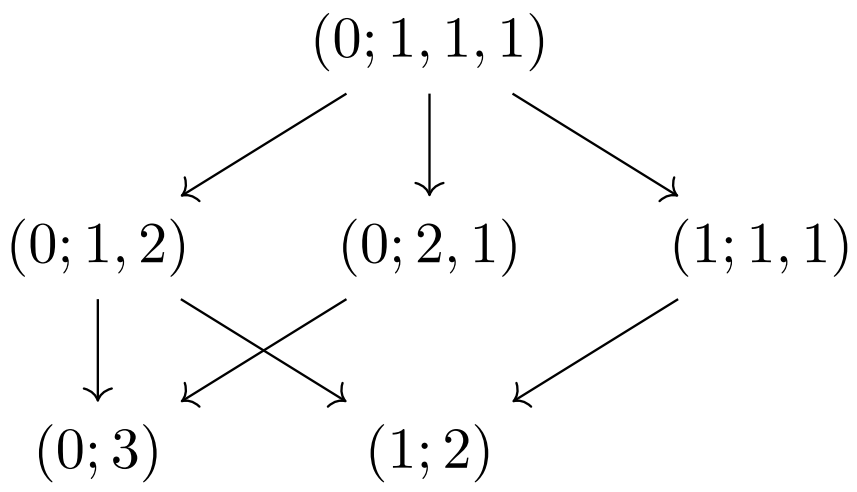
\begin{figure}
\centering
\begin{tikzcd}[column sep=small]
& (0;1,1,1) \arrow[dl] \arrow[d] \arrow[dr] & \\
(0;1,2)\arrow[dr] \arrow[d]&  (0;2,1) \arrow[dl]&  (1;1,1) \arrow[dl] \\
(0;3) &  (1;2)
\end{tikzcd}
\caption{The stratification without $4$-fold degeneracy with six bands.}
\label{fig:Lambda_4_strata_6bands}
\end{figure}

We now turn to $4$-fold degeneracies in Hamiltonians with an arbitrary number of bands. As an illustration, Fig.~\ref{fig:Lambda_4_strata_6bands} shows the stratification for $6 \times 6$ matrices after removing the $4$-fold zero-energy degeneracy. Under generalized spectral flattening (collapsing the upper $n - 1$ positive eigenvalues into a single block), the classifying space $M$ retracts onto the double mapping cylinder $(0; n) \leftarrow (0; 1, n - 1) \rightarrow (1; n - 1)$. Substitution of the attached homogeneous spaces from Sec.~\ref{sec:AIII_attached} gives
\begin{equation}\label{eq:AIII_4fold_dmc}
 \mathrm{U}(n)
 \longleftarrow \frac{\mathrm{U}(n)}{\mathrm{U}(1) \times \mathrm{U}(n - 1)} \times \mathrm{U}(n)
 \longrightarrow \frac{\mathrm{U}(n)}{\mathrm{U}(1) \times \mathrm{U}(n - 1)} \times \frac{\mathrm{U}(n)}{\mathrm{U}(1)}.
\end{equation}

Using $F(1, n - 1) \cong \mathbb{C}P^{n-1}$ and $\mathrm{U}(n)/\mathrm{U}(1) \cong \mathrm{SU}(n)$, the three components of Eq.~\eqref{eq:AIII_4fold_dmc} are $A \simeq \mathrm{U}(n)$, $A \cap B \simeq \mathbb{C}P^{n-1} \times \mathrm{U}(n)$, and $B \simeq \mathbb{C}P^{n-1} \times \mathrm{SU}(n)$. As in the $n = 2$ case, $\pi_1(B) = 0$ while the left map identifies $\pi_1(A \cap B) \cong \pi_1(A) \cong \mathbb{Z}$, so the van Kampen theorem gives $\pi_1(M) = 0$. Next, App.~\ref{app:poincare_property_AIII} proves that $u^* - v^*$ from $H^i(A) \oplus H^i(B)$ to $H^i(A \cap B)$ is injective onto a direct summand for every $i > 0$ and all $n \ge 2$. All integral cohomology groups of $M$ are therefore torsion-free, so $H_d(M) \cong H^d(M)$ by the universal coefficient theorem, and using the arguments considered in the previous example, the Poincare polynomial $P_M(t)$ obeys the same formula as in Eq.~\eqref{eq:poincareAIII_doublemapcyl}.

To evaluate $P_M(t)$, recall the relevant Poincare polynomials~\cite{Hatcher}
\begin{gather}
P_{\mathbb{C}P^{n-1}}(t) = 1 + t^2 + \cdots + t^{2n-2},\nonumber\\ P_{\mathrm{SU}(n)}(t) = \prod_{j=2}^{n}(1 + t^{2j-1}),\nonumber\\ 
P_{\mathrm{U}(n)}(t) = (1 + t)\,P_{\mathrm{SU}(n)}(t).\nonumber
\end{gather}
Substituting the expressions
\begin{gather}
P_A(t) = P_{\mathrm{U}(n)}(t),
\nonumber\\
P_B(t) = P_{\mathbb{C}P^{n-1}}(t)\,P_{\mathrm{SU}(n)}(t),\nonumber\\ 
P_{A \cap B}(t) = P_{\mathbb{C}P^{n-1}}(t)\,P_{\mathrm{U}(n)}(t)\nonumber
\end{gather}
into the formula for $P_M(t)$ and factoring out $P_{\mathrm{SU}(n)}(t)$ yields
\begin{equation}\label{eq:poincare_M_Aiii}
\begin{aligned}
 P_M(t)
 &= 1 + t\Bigl[1 + P_{A \cap B}(t) - P_A(t) - P_B(t)\Bigr] \\
 &= 1 + t\Bigl[1 + \bigl(t\,P_{\mathbb{C}P^{n-1}}(t) - t - 1\bigr) P_{\mathrm{SU}(n)}(t)\Bigr].
\end{aligned}
\end{equation}
In the product expansion of $P_{\mathrm{SU}(n)}(t)$, the constant and single-factor terms sum to
\begin{equation}
1 + \sum_{j=2}^{n} t^{2j-1} = 1 + t\,P_{\mathbb{C}P^{n-1}}(t) - t,
\end{equation}
while every product of two or more factors has degree at least $3 + 5 = 8$. Hence $t\,P_{\mathbb{C}P^{n-1}}(t) - t - 1 = P_{\mathrm{SU}(n)}(t) - 2 + \mathcal{O}(t^8)$. Substituting this relation into Eq.~\eqref{eq:poincare_M_Aiii} gives
\begin{align*}
 P_M(t)
 &= 1 + t\Bigl[1 + \bigl(P_{\mathrm{SU}(n)}(t) - 2 + \mathcal{O}(t^8)\bigr)\,P_{\mathrm{SU}(n)}(t)\Bigr] \\
 &= 1 + t\Bigl[\bigl(P_{\mathrm{SU}(n)}(t) - 1\bigr)^2 + \mathcal{O}(t^8)\Bigr]
  = 1 + t^7 + \mathcal{O}(t^9),
\end{align*}
since $\bigl(P_{\mathrm{SU}(n)}(t) - 1\bigr)^2 = t^6 + \mathcal{O}(t^8)$.

Consequently, $H_d(M) \cong H^d(M) = 0$ for $0 < d < 7$ and $H_7(M) \cong H^7(M) \cong \mathbb{Z}$ for all $n \ge 2$. Together with $\pi_1(M) = 0$, the Hurewicz theorem gives the lowest nontrivial homotopy group of the classifying space of $4$-fold zero-energy degeneracies in class $\mathrm{AIII}$
\begin{equation}\label{eq:AIII_pi7}
 \pi_7(M) \cong \mathbb{Z},
\end{equation}
which shows that the integer charge of a $4$-fold zero-energy degeneracy remains stable as bands are added.

\subsection{Stable limit}

Having determined the classifying space of a fourfold zero-energy degeneracy for an arbitrary even number of bands $2n$, we now briefly discuss the stable limit $n \to \infty$. To take the limit of an infinite number of bands, we add trivial bands both at positive and negative energies, extending the off-diagonal block in Eq.~\eqref{eq:block_h} as $q \mapsto q \oplus 1$. For the fourfold degeneracy of Sec.~\ref{sec:AIII_4fold}, we identify $F(1, n - 1) = \mathbb{C}P^{n-1}$ and $\mathrm{U}(n)/\mathrm{U}(1) \cong \mathrm{SU}(n)$, rewriting the double mapping cylinder~\eqref{eq:AIII_4fold_dmc} as
\begin{equation*}
 \mathrm{U}(n)
 \longleftarrow \mathbb{C}P^{n-1} \times \mathrm{U}(n)
 \longrightarrow \mathbb{C}P^{n-1} \times \mathrm{SU}(n).
\end{equation*}
As $n \to \infty$, the unitary groups stabilize to the infinite unitary and special unitary groups $\mathrm{U} = \varinjlim_{n \to \infty} \mathrm{U}(n)$ and $\mathrm{SU} = \varinjlim_{n \to \infty} \mathrm{SU}(n)$, while $\mathbb{C}P^{n-1}$ approaches the classifying space of complex line bundles $B\mathrm{U}(1) \simeq \mathbb{C}P^\infty$ (Sec.~\ref{sec:A_stable_limit}). Both maps in the double mapping cylinder commute with this stabilization: the left map forgets the line $L \in B\mathrm{U}(1)$ and retains $z \in \mathrm{U}$, while the right map keeps $L$ and removes the determinant phase of $z\in \mathrm{U}(n)$. The limiting double mapping cylinder is therefore
\begin{equation}\label{eq:AIII_stable_cylinder}
 M_\infty \simeq \Bigl(\mathrm{U} \longleftarrow B\mathrm{U}(1) \times \mathrm{U} \longrightarrow B\mathrm{U}(1) \times \mathrm{SU}\Bigr).
\end{equation}
Since the low-degree Betti numbers of the three spaces stabilize with $n$, the lowest nontrivial homotopy group remains $\pi_7(M_\infty) \cong \mathbb{Z}$.

For a general attached space $G(n_0; n_1, \ldots, n_r)$ in Eq.~\eqref{eq:G_space_general}, adding trivial bands enlarges only the outermost positive-energy block $n_r$, while keeping $n_0, n_1, \ldots, n_{r-1}$  fixed. When $n_0 = 0$, Eq.~\eqref{eq:G_space_nnot0} splits the space into the product $F(n_1, \ldots, n_r) \times \mathrm{U}(n)$. By the Stiefel-manifold argument of Sec.~\ref{sec:A_stable_limit}, the flag factor $V_{n-n_r}(\mathbb{C}^n)/\prod_{j=1}^{r-1}\mathrm{U}(n_j)$ approaches $\prod_{j=1}^{r-1} B\mathrm{U}(n_j)$, while $\mathrm{U}(n) \to \mathrm{U}$. When $n_0 = 1$, removing the determinant phase similarly splits $G(1; n_1, \ldots, n_r)$ into $F(1, n_1, \ldots, n_r) \times \mathrm{SU}(n)$, which approaches $$B\mathrm{U}(1) \times \prod_{j=1}^{r-1} B\mathrm{U}(n_j) \times \mathrm{SU}.$$
For arbitrary $n_0$, the finite positive blocks still decouple in the same way, yielding
\begin{equation}\label{eq:AIII_stable_attached}
 \varinjlim_{n \to \infty} G(n_0; n_1, \ldots, n_r)
 \simeq G_\infty(n_0) \times B\mathrm{U}(n_1) \times \cdots \times B\mathrm{U}(n_{r-1}),
\end{equation}
where $G_\infty(n_0) := \varinjlim_{n \to \infty} G(n_0; n - n_0)$ captures the zero-energy sector, with $G_\infty(0) = \mathrm{U}$ and $G_\infty(1) \simeq B\mathrm{U}(1) \times \mathrm{SU}$. However, unlike the cases $n_0 = 0, 1$, for $n_0 \ge 2$ the limiting space $G_\infty(n_0)$ is not a direct product. Instead, it forms a nontrivial fiber bundle over $B\mathrm{U}(n_0)$ with fiber $\mathrm{U}/\mathrm{U}(n_0)$.

\subsection{Higher-order degeneracies}\label{sec:AIII_higher}

We conclude our discussion of class $\mathrm{AIII}$ by constructing the classifying space of a general $k$-fold degeneracy.
Away from zero energy, chiral symmetry relates positive energies $+E$ to negative ones $-E$ without constraining the local effective Hamiltonian, so degeneracies at $E \neq 0$ reduce locally to class $\mathrm{A}$. The multifold degeneracies specific to $2n \times 2n$ Hamiltonians in class $\mathrm{AIII}$ are therefore $2k$-fold degeneracies pinned at zero energy, where $k$ pairs of chiral-partner bands meet at $E = 0$.

Let $0 \le \lambda_1 \le \lambda_2 \le \cdots \le \lambda_n$ be the ordered nonnegative eigenvalues of $H$ (the singular values of $q$). A $2k$-fold zero-energy degeneracy occurs precisely when the $k$ lowest singular values vanish simultaneously, $\lambda_1 = \lambda_2 = \cdots = \lambda_k = 0$. Removing all such matrices from the total space $\mathbb{C}^{n \times n}$ of off-diagonal blocks defines the classifying space $M$ of the $2k$-fold degeneracy.

Following the class-$\mathrm{A}$ construction in Sec.~\ref{sec:class_A_higher}, we introduce the nonnegative spectral gaps
\begin{equation*}
 \delta_0 = \lambda_1 \ge 0,
 \qquad
 \delta_i = \lambda_{i+1} - \lambda_i \ge 0 \quad (i = 1, \ldots, n - 1),
\end{equation*}
where $\delta_0$ separates the lowest positive eigenvalue from zero energy. Because $\lambda_k = \sum_{i=0}^{k-1} \delta_i$, the $2k$-fold zero-energy degeneracy occurs if and only if the sum of the $k$ internal gaps $\delta_0, \ldots, \delta_{k-1}$ vanishes. Removing the degeneracy therefore enforces $\sum_{i=0}^{k-1} \delta_i > 0$. Holding the eigenvectors fixed, we deform the spectrum continuously by shrinking all higher gaps $\delta_k, \ldots, \delta_{n-1}$ to zero (collapsing $\lambda_k, \ldots, \lambda_n$ into a single block) and rescaling the internal gaps so that $\sum_{i=0}^{k-1} \delta_i = 1$. Since no zero singular value or closed gap is opened during this deformation, the path stays inside $M$ and retracts the eigenvalue space onto
\begin{equation}\label{eq:AIII_higher_simplex}
\begin{cases}
 \delta_i \ge 0, & i = 0, 1, \ldots, k - 1, \\
 \sum_{i=0}^{k-1} \delta_i = 1,
\end{cases}
\end{equation}
which is the standard $(k - 1)$-dimensional simplex $\Delta^{k-1}$~\cite{Hatcher}. Compared with Eq.~\eqref{eq:higher_simplex} in class A, where a $k$-fold degeneracy involves $k - 1$ internal gaps and yields $\Delta^{k-2}$, the extra gap $\delta_0$ to zero energy raises the simplex dimension by one. This reflects the combinatorial correspondence noted in Sec.~\ref{sec:AIII_strat}. The shift $n_0 \mapsto n_0 + 1$ identifies $\Delta^{k-1}$ for a $2k$-fold zero-energy degeneracy in $\mathrm{AIII}$ class with that of a $(k + 1)$-fold degeneracy in class $\mathrm{A}$.

Each $d$-dimensional face of $\Delta^{k-1}$ keeps $r=d + 1$ of the $k$ internal gaps open and closes the remaining internal gaps together with all outer gaps $\delta_k, \ldots, \delta_{n-1}$.  Each $d$-dimensional face is thus labeled by an ordered partition $(n_0; n_1, \ldots, n_r)$. To this face we attach the homogeneous space of Eq.~\eqref{eq:G_space_general}, written explicitly as
\begin{equation}\label{eq:AIII_higher_face_space}
 G(n_0, n_1, \ldots, n_r)
 = \frac{\mathrm{U}(n) \times \mathrm{U}(n)}
        {\bigl[\mathrm{U}(n_0) \times \mathrm{U}(n_0)\bigr]
         \times \mathrm{U}(n_1) \times \cdots \times \mathrm{U}(n_r)},
\end{equation}
where $\mathrm{U}(n_0) \times \mathrm{U}(n_0)$ acts independently on the left and right zero-energy chiral subspaces, while each $\mathrm{U}(n_j)$ acts diagonally on both factors within non-zero energy subspaces.

The gluing map from a simplex face to any lower-dimensional boundary face is the projection induced by closing the corresponding internal gaps. Two types of gap closings arise: first, closing a non-zero energy gap between blocks $n_j$ and $n_{j+1}$ merges them into a single block of size $n_j + n_{j+1}$, enlarging the diagonal stabilizer $\mathrm{U}(n_j) \times \mathrm{U}(n_{j+1})$ to $\mathrm{U}(n_j + n_{j+1})$, and second, closing the gap $\delta_{n_0}$ separating the zero-energy block from the closest non-zero energy block merges $n_0$ and $n_1$ into a zero-energy block of size $n_0 + n_1$, enlarging $[\mathrm{U}(n_0) \times \mathrm{U}(n_0)] \times \mathrm{U}(n_1)$ to $\mathrm{U}(n_0 + n_1) \times \mathrm{U}(n_0 + n_1)$. In both cases the stabilizer of the finer face is a subgroup of that of the boundary face, so these projections are continuous and glue the spaces~\eqref{eq:AIII_higher_face_space} over $\Delta^{k-1}$ into the retracted classifying space, which is a mapping simplex.

For small $k$, this construction reproduces the known cases. At $k = 1$, describing a twofold zero-energy degeneracy, $\Delta^0$ is a single point carrying $G(0; n) \cong \mathrm{U}(n)$, the standard classifying space of a class-AIII Hamiltonian gapped at zero energy. At $k = 2$, describing a fourfold zero-energy degeneracy, $\Delta^1$ is an interval with vertices $(0; n)$ and $(1; n - 1)$ and interior $(0; 1, n - 1)$, recovering the double mapping cylinder~\eqref{eq:AIII_4fold_dmc}.When $n \to \infty$ at fixed $k$, the outermost block $n_r$ grows on every face of $\Delta^{k-1}$, and each attached space approaches the corresponding limit in Eq.~\eqref{eq:AIII_stable_attached}.

In the minimal $2k$-band case ($n = k$), removing the $2k$-fold zero-energy degeneracy removes only the zero matrix $q = 0$ from $\mathbb{C}^{k \times k} \cong \mathbb{R}^{2k^2}$, identifying the classifying space with a sphere $M \simeq S^{2k^2 - 1}$ with lowest nontrivial homotopy group $\pi_{2k^2 - 1}(M) \cong \mathbb{Z}$. This matches the codimension $2k^2$ of a $2k$-fold zero-energy degeneracy in class AIII~\cite{Iliasov:2026} and reproduces $S^1$ for $k = 1$ and $S^7$ for $k = 2$ (Sec.~\ref{sec:AIII_simplest}). For general $n \ge k$ and $k \ge 3$, one can still slice $\Delta^{k-1}$ iteratively into double mapping cylinders as in Sec.~\ref{sec:class_A_higher}. However, computing the cohomology groups of the resulting classifying space is considerably more involved than in class A. First, the face spaces $G(n_0; n_1, \ldots, n_r)$ carry both even-degree flag classes and odd-degree unitary winding classes whose pullbacks mix under the boundary maps (as seen already for $k = 2$ in App.~\ref{app:poincare_property_AIII}); second, for $k \ge 3$ the simplex contains strata with $n_0 \ge 2$, where $G(n_0; n_1, \ldots, n_r)$ is generally a nontrivial $\mathrm{U}(n)/\mathrm{U}(n_0)$-bundle over $F(n_0, n_1, \ldots, n_r)$ rather than a direct product. We therefore leave the explicit cohomology calculation for $k \ge 3$ to future work. From the minimal cases and the $k = 1, 2$ results, we anticipate that the lowest nontrivial homotopy group remains $\pi_{2k^2 - 1}(M) \cong \mathbb{Z}$ for all $n \ge k$.

\section{Classifying spaces of the remaining symmetry classes}\label{sec:remaining_classes}
For completeness, we now outline the classifying spaces of the remaining six local AZ symmetry classes: $\mathrm{BDI}$, $\mathrm{CII}$, $\mathrm{D}$, $\mathrm{C}$, $\mathrm{CI}$, and $\mathrm{DIII}$ classes. All six classes possess chiral or particle-hole symmetry, which pairs nonzero eigenvalues as $\pm \lambda_i$ and singles out zero energy. Restricting to Hamiltonians without symmetry-enforced flat bands at $E = 0$, the spectrum is again governed by $n$ ordered nonnegative eigenvalues  $0 \le \lambda_1 \le \lambda_2 \le \cdots \le \lambda_n$ (counting Kramers pairs in classes $\mathrm{CII}$ and $\mathrm{DIII}$).

Consequently, the mapping-simplex construction of class $\mathrm{AIII}$ carries over verbatim. Forbidding a $k$-th order zero-energy degeneracy ($\lambda_1 = \cdots = \lambda_k = 0$, corresponding to physical multiplicity $2k$ in classes $\mathrm{BDI}$, $\mathrm{D}$, $\mathrm{C}$, and $\mathrm{CI}$, and $4k$ in classes $\mathrm{CII}$ and $\mathrm{DIII}$) retracts the eigenvalue space onto the $(k - 1)$-dimensional simplex $\Delta^{k-1}$ in Eq.~\eqref{eq:AIII_higher_simplex}. Each $d$-dimensional face is labeled by an ordered partition $(n_0; n_1, \ldots, n_r)$ with $r = d + 1$. To specify the classifying space in each class, one only replaces the attached space on each face by the appropriate symmetry-adapted homogeneous space $\mathfrak{X}(n_0; n_1, \ldots, n_r)$ derived in Ref.~\cite{Iliasov:2026}, glued along boundary faces by the projections merging adjacent eigenvalue blocks. In particular, the minimal multifold degeneracy ($k = 2$) is always modeled by the double mapping cylinder
\begin{equation}\label{eq:rem_general_dmc}
 \mathfrak{X}(0; n)
 \longleftarrow \mathfrak{X}(0; 1, n - 1)
 \longrightarrow \mathfrak{X}(1; n - 1).
\end{equation}

As for other classes, minimal cases ($n = k$) are easy to analyze. In this case, the removal of the $k$-th order zero-energy degeneracy deletes only the zero matrix $H = 0$ from the linear matrix space of real dimension $\delta(k)$ (which is the codimension of the degeneracy), leaving the sphere $M_{\min} \simeq S^{\delta(k) - 1}$. Its lowest nontrivial homotopy group is therefore $\pi_{\delta(k) - 1}(M_{\min}) \cong \mathbb{Z}$ for all $k \ge 2$.

Computing the (co)homology and homotopy groups of these classifying spaces for general $n > k$ goes beyond the scope of this paper. Nevertheless, symmetry considerations still enable several predictions. For the complex and quaternionic classes (classes $\mathrm{CII}$, $\mathrm{C}$, and $\mathrm{DIII}$), the attached spaces are built only from unitary and symplectic groups. As in classes $\mathrm{A}$, $\mathrm{AII}$, and $\mathrm{AIII}$, we therefore expect a stable classification in which $\pi_{\delta(k) - 1}(M) \cong \mathbb{Z}$ persists for all $n \ge k$. For the real classes involving orthogonal groups (classes $\mathrm{BDI}$, $\mathrm{D}$, and $\mathrm{CI}$), by contrast, $\mathbb{Z}_2$-torsion and non-orientability can alter the integral homology and homotopy groups when additional bands are present, similarly to class $\mathrm{AI}$. In this case, unstable band invariants may arise. Below, we list the attached spaces, double mapping cylinders describing $k=2$ classifying spaces and minimal-model homotopy groups for each class.

\subsection{Class \texorpdfstring{$\mathrm{BDI}$}{BDI}}

We begin with the two chiral classes, $\mathrm{BDI}$ and $\mathrm{CII}$, which directly parallel class $\mathrm{AIII}$. The $2n \times 2n$ Hamiltonians in class $\mathrm{BDI}$ ($\mathcal{T}^2 = +1$, $\mathcal{C}^2 = +1$) have an unconstrained real off-diagonal block $q \in \mathbb{R}^{n \times n}$, which gives codimension $\delta^{\mathrm{BDI}}(k) = k^2$ for a $2k$-fold zero-energy degeneracy (see Ref.~\cite{Iliasov:2026} for detailed derivation). From the real singular value decomposition, the attached spaces take the form
\begin{equation}\label{eq:X_BDI}
 \mathfrak{X}^{\mathrm{BDI}}(n_0; n_1, \ldots, n_r)
 = \frac{\mathrm{O}(n) \times \mathrm{O}(n)}
        {\bigl[\mathrm{O}(n_0) \times \mathrm{O}(n_0)\bigr]
         \times \prod_{j=1}^{r} \mathrm{O}(n_j)}.
\end{equation}

The $k = 2$ (fourfold) double mapping cylinder factorizes in the exact same way as in class $\mathrm{AIII}$. At $n_0 = 0$, without zero energies present,  the polar decomposition with variable $z = U V^T \in \mathrm{O}(n)$ decouples the stabilizer action and splits $\mathfrak{X}^{\mathrm{BDI}}(0; 1, n - 1)$ into the product $\mathbb{R}P^{n-1} \times \mathrm{O}(n)$, which also gives the standard classifying space $\mathfrak{X}^{\mathrm{BDI}}(0; n) \cong \mathrm{O}(n)$, when $n_1=n$. In the case of $n_0 = 1$, one can similarly fix the real ``phase''(sign) as $\det z = +1$ and obtain the factorization $\mathfrak{X}^{\mathrm{BDI}}(1; n - 1) \cong \mathbb{R}P^{n-1} \times \mathrm{SO}(n)$. Substituting these spaces into Eq.~\eqref{eq:rem_general_dmc} gives the double mapping cylinder
\begin{equation*}
 \mathrm{O}(n)
 \longleftarrow \mathbb{R}P^{n-1} \times \mathrm{O}(n)
 \longrightarrow \mathbb{R}P^{n-1} \times \mathrm{SO}(n).
\end{equation*}
In the minimal model, the classifying space is $M_{\min} \simeq S^{k^2 - 1}$, yielding $\pi_0 \cong \mathbb{Z}_2$ at $k = 1$ (this case corresponds to two-fold degeneracies of codimension $1$, which in 3D correspond to nodal surfaces~\cite{Bzdusek:2017}), $\pi_3 \cong \mathbb{Z}$ at $k = 2$ (corresponds to the fourfold degeneracies recently studied in Ref.~\cite{Iliasov:2026}), and $\pi_{k^2 - 1}(M_{\min}) \cong \mathbb{Z}$ for all $k \ge 2$, while orthogonal subgroups may introduce torsion effects when $n > k$.

\subsection{Class \texorpdfstring{$\mathrm{CII}$}{CII}}

Replacing real matrices by quaternionic ones gives the second chiral class, class $\mathrm{CII}$ ($\mathcal{T}^2 = -1$, $\mathcal{C}^2 = -1$). The $4n \times 4n$ Hamiltonians of class $\mathrm{CII}$ can be written as $2n \times 2n$ Hamiltonians over quaternionic numbers carrying a quaternionic off-diagonal block $q \in \mathbb{H}^{n \times n}$, where each partition entry $n_j$ counts Kramers pairs (physical multiplicity $2n_j$ at $\pm \lambda_j$, and $4n_0$ at $E = 0$). A $4k$-fold zero-energy degeneracy therefore has codimension $\delta^{\mathrm{CII}}(k) = 4k^2$~\cite{Iliasov:2026}, and the attached spaces are
\begin{equation}\label{eq:X_CII}
 \mathfrak{X}^{\mathrm{CII}}(n_0; n_1, \ldots, n_r)
 = \frac{\mathrm{Sp}(n) \times \mathrm{Sp}(n)}
        {\bigl[\mathrm{Sp}(n_0) \times \mathrm{Sp}(n_0)\bigr]
         \times \prod_{j=1}^{r} \mathrm{Sp}(n_j)}.
\end{equation}

For $n_0 = 0$, the same polar decomposition using variable $z = U V^{\dagger} \in \mathrm{Sp}(n)$ splits the middle space into the product $\mathbb{H}P^{n-1} \times \mathrm{Sp}(n)$ and gives $\mathfrak{X}^{\mathrm{CII}}(0; n) \cong \mathrm{Sp}(n)$. Already at $n_0 = 1$, however, the non-Abelian group $\mathrm{Sp}(1)$ cannot be removed by fixing a determinant phase, leaving $\mathfrak{X}^{\mathrm{CII}}(1; n - 1)$ as a nontrivial $\mathrm{Sp}(n)/\mathrm{Sp}(1)$-bundle over $\mathbb{H}P^{n-1}$. The $k = 2$ (eightfold) double mapping cylinder thus reads
\begin{equation*}
 \mathrm{Sp}(n)
 \longleftarrow \mathbb{H}P^{n-1} \times \mathrm{Sp}(n)
 \longrightarrow \mathfrak{X}^{\mathrm{CII}}(1; n - 1).
\end{equation*}
In the minimal model, $M_{\min} \simeq S^{4k^2 - 1}$ gives $\pi_3 \cong \mathbb{Z}$ at $k = 1$, $\pi_{15} \cong \mathbb{Z}$ at $k = 2$, and $\pi_{4k^2 - 1}(M_{\min}) \cong \mathbb{Z}$ in general, which is expected to persist for all $n \ge k$.

\subsection{Class \texorpdfstring{$\mathrm{D}$}{D}}

We now turn to the four Bogoliubov--de Gennes (BdG) classes, beginning with class $\mathrm{D}$ ($\mathcal{C}^2 = +1$). The $2n \times 2n$ Hamiltonians take the form $H = \mathrm{i} A$ with real skew-symmetric $A \in \mathfrak{so}(2n)$, giving codimension $\delta^{\mathrm{D}}(k) = k(2k - 1)$ for a $2k$-fold zero-energy degeneracy~\cite{Iliasov:2026}. The attached homogeneous spaces are
\begin{equation}\label{eq:X_D}
 \mathfrak{X}^{\mathrm{D}}(n_0; n_1, \ldots, n_r)
 = \frac{\mathrm{O}(2n)}
        {\mathrm{O}(2n_0) \times \prod_{j=1}^{r} \mathrm{U}(n_j)}.
\end{equation}

In contrast with the chiral classes, the attached spaces of BdG classes (including class $\mathrm{D}$) do not directly split into a product of spaces when the zero energies are absent ($n_0=0$). Nevertheless, the attached spaces in class $\mathrm{D}$ simplify at $n_0=1$. In this case, the orientation-reversing element of $\mathrm{O}(2)$ identifies the two connected components of $\mathrm{O}(2n)$ while the stabilizer $\mathrm{U}(n - 1)$ preserves orientation, which gives
\begin{equation*}\mathfrak{X}^{\mathrm{D}}(1; n - 1) \cong \frac{\mathrm{SO}(2n)}{\mathrm{SO}(2)\times\mathrm{U}(n - 1)}\cong\frac{\mathrm{SO}(2n)}{\mathrm{U}(1)\times\mathrm{U}(n - 1)}.
\end{equation*}
The $k = 2$ (fourfold) double mapping cylinder therefore takes the form
\begin{equation*}
 \frac{\mathrm{O}(2n)}{\mathrm{U}(n)}
 \longleftarrow \frac{\mathrm{O}(2n)}{\mathrm{U}(1) \times \mathrm{U}(n - 1)}
 \longrightarrow \frac{\mathrm{SO}(2n)}{\mathrm{U}(1) \times \mathrm{U}(n - 1)}.
\end{equation*}
In the minimal model, $M_{\min} \simeq S^{2k^2 - k - 1}$ gives $\pi_0 \cong \mathbb{Z}_2$ at $k = 1$ (the corresponding nodal surfaces were studied in Ref.~\cite{Agterberg:2017}), $\pi_5 \cong \mathbb{Z}$ at $k = 2$, and $\pi_{2k^2 - k - 1}(M_{\min}) \cong \mathbb{Z}$ for all $k \ge 2$, with potential torsion effects from orthogonal subgroups when $n > k$.

\subsection{Class \texorpdfstring{$\mathrm{C}$}{C}}

Class $\mathrm{C}$ ($\mathcal{C}^2 = -1$) is the symplectic counterpart of class $\mathrm{D}$. Here $2n \times 2n$ Hamiltonians are parametrized by the Lie algebra $\mathfrak{sp}(n)$, giving codimension $\delta^{\mathrm{C}}(k) = k(2k + 1)$ for a $2k$-fold zero-energy degeneracy~\cite{Iliasov:2026}. The attached spaces are
\begin{equation}\label{eq:X_C}
 \mathfrak{X}^{\mathrm{C}}(n_0; n_1, \ldots, n_r)
 = \frac{\mathrm{Sp}(n)}
        {\mathrm{Sp}(n_0) \times \prod_{j=1}^{r} \mathrm{U}(n_j)}.
\end{equation}

Substituting these spaces into Eq.~\eqref{eq:rem_general_dmc} gives the $k = 2$ (fourfold) double mapping cylinder
\begin{equation*}
 \frac{\mathrm{Sp}(n)}{\mathrm{U}(n)}
 \longleftarrow \frac{\mathrm{Sp}(n)}{\mathrm{U}(1) \times \mathrm{U}(n - 1)}
 \longrightarrow \frac{\mathrm{Sp}(n)}{\mathrm{Sp}(1) \times \mathrm{U}(n - 1)}.
\end{equation*}
In the minimal model, $M_{\min} \simeq S^{2k^2 + k - 1}$ yields $\pi_2 \cong \mathbb{Z}$ at $k = 1$, $\pi_9 \cong \mathbb{Z}$ at $k = 2$, and $\pi_{2k^2 + k - 1}(M_{\min}) \cong \mathbb{Z}$ in general, which is again expected to persist for all $n \ge k$.

\subsection{Class \texorpdfstring{$\mathrm{CI}$}{CI}}

The remaining two classes, $\mathrm{CI}$ and $\mathrm{DIII}$, combine time-reversal and particle-hole symmetry, so balanced Hamiltonians are block-off-diagonal with a symmetric or skew-symmetric complex block. In class $\mathrm{CI}$ ($\mathcal{T}^2 = +1$, $\mathcal{C}^2 = -1$), $2n \times 2n$ Hamiltonians carry a complex symmetric off-diagonal block $q = q^T \in \mathbb{C}^{n \times n}$, giving codimension $\delta^{\mathrm{CI}}(k) = k(k + 1)$ for a $2k$-fold zero-energy degeneracy~\cite{Iliasov:2026}. The attached spaces are
\begin{equation}\label{eq:X_CI}
 \mathfrak{X}^{\mathrm{CI}}(n_0; n_1, \ldots, n_r)
 = \frac{\mathrm{U}(n)}
        {\mathrm{U}(n_0) \times \prod_{j=1}^{r} \mathrm{O}(n_j)}.
\end{equation}
From Eq.~\eqref{eq:rem_general_dmc}, the $k = 2$ (fourfold) double mapping cylinder therefore takes the form
\begin{equation*}
 \frac{\mathrm{U}(n)}{\mathrm{O}(n)}
 \longleftarrow \frac{\mathrm{U}(n)}{\mathrm{O}(1) \times \mathrm{O}(n - 1)}
 \longrightarrow \frac{\mathrm{U}(n)}{\mathrm{U}(1)\times\mathrm{O}(n - 1)}.
\end{equation*}
In the minimal model, $M_{\min} \simeq S^{k^2 + k - 1}$ yields $\pi_1 \cong \mathbb{Z}$ at $k = 1$, $\pi_5 \cong \mathbb{Z}$ at $k = 2$, and $\pi_{k^2 + k - 1}(M_{\min}) \cong \mathbb{Z}$ in general, while orthogonal stabilizers may introduce torsion or non-orientability effects at $n > k$.

\subsection{Class \texorpdfstring{$\mathrm{DIII}$}{DIII}}

Finally, the $4n \times 4n$ Hamiltonians in class $\mathrm{DIII}$ ($\mathcal{T}^2 = -1$, $\mathcal{C}^2 = +1$) have a complex skew-symmetric off-diagonal block $q = -q^T \in \mathbb{C}^{2n \times 2n}$. As in class $\mathrm{CII}$, each partition entry $n_j$ counts Kramers pairs (physical multiplicity $2n_j$ at $\pm \lambda_j$, and $4n_0$ at $E = 0$), which gives $4k$-fold zero-energy degeneracy with codimension $\delta^{\mathrm{DIII}}(k) = 2k(2k - 1)$~\cite{Iliasov:2026}. The attached spaces are
\begin{equation}\label{eq:X_DIII}
 \mathfrak{X}^{\mathrm{DIII}}(n_0; n_1, \ldots, n_r)
 = \frac{\mathrm{U}(2n)}
        {\mathrm{U}(2n_0) \times \prod_{j=1}^{r} \mathrm{Sp}(n_j)}.
\end{equation}

In parallel with class $\mathrm{D}$, at $n_0 = 1$ the overall phase in $\mathrm{U}(2)$ fixes the determinant of $\mathrm{U}(2n)$ while $\mathrm{Sp}(n - 1)$ has the unit determinant, giving the simplification of the attached space $\mathfrak{X}^{\mathrm{DIII}}(1; n - 1) \cong \mathrm{SU}(2n)/[\mathrm{Sp}(1) \times \mathrm{Sp}(n - 1)]$ via $\mathrm{SU}(2) = \mathrm{Sp}(1)$. The $k = 2$ double mapping cylinder, corresponding to the classifying space of eightfold degeneracy, thus reads
\begin{equation*}
 \frac{\mathrm{U}(2n)}{\mathrm{Sp}(n)}
 \longleftarrow \frac{\mathrm{U}(2n)}{\mathrm{Sp}(1) \times \mathrm{Sp}(n - 1)}
 \longrightarrow \frac{\mathrm{SU}(2n)}{\mathrm{Sp}(1) \times \mathrm{Sp}(n - 1)}.
\end{equation*}
In the minimal model, $M_{\min} \simeq S^{4k^2 - 2k - 1}$ yields $\pi_1 \cong \mathbb{Z}$ at $k = 1$, $\pi_{11} \cong \mathbb{Z}$ at $k = 2$, and $\pi_{4k^2 - 2k - 1}(M_{\min}) \cong \mathbb{Z}$ in general, which is expected to persist for all $n \ge k$ since only unitary and symplectic groups appear.

\section{Topological invariants of multifold band degeneracies}\label{sec:invariants}

\subsection{Description of band invariants}

Having studied the classifying spaces and their topological properties in the previous section, we now describe the element of the lowest homotopy group as a \textit{band invariant}. In this section, we focus on classifying spaces of $k=3$ degeneracies in classes $\mathrm{A}$, $\mathrm{AII}$, $\mathrm{AI}$, and  classifying spaces of $k=2$ degeneracies in class $\mathrm{AIII}$. Since the relevant lowest cohomology group in all considered classifying spaces has no torsion, we can describe its generator as a differential form, i.e., via de Rham cohomology. As shown in the previous sections, the Mayer--Vietoris sequence of the double mapping cylinder gives a precise description of what such a generator should look like. Namely, it should be a generator of the cohomology group of a middle space that is not present in the cohomology groups of the spaces glued to the middle space (except the generic case of $\mathrm{AI}$ class, which we describe in Sec.~\ref{sec:AI_general_band_invariant}). 

We start with a general argument that applies to a smooth map from a sphere to the classifying space $f:S^\ell\rightarrow M$ describing a multifold degeneracy from a local perspective. For such map $f$, the topological charge can be represented as an element of the homotopy group $\pi_\ell(M)$, enumerating classes of maps homotopically equivalent to $f$. Since, in each of the considered cases, the relevant homotopy group is isomorphic to the group of integers, $\pi_\ell(M)\cong\Z$, the topological charge can be calculated as the winding number of $f$. Consequently, we need to understand how to compute the winding number and how it relates to the band invariants.

First, we show that the winding number $W(f)$ of the map $f$ can be calculated by evaluating the pullback of the generator of $H^{\ell}(M;\mathbb{Z})$. To do this, we use the Hurewicz theorem, which states that for the lowest non-trivial homology group, the map $\mathfrak{h}:\pi_\ell(M){\to} H_\ell(M;\mathbb{Z})$ is an isomorphism. The Hurewicz map is defined via the formula $\mathfrak{h}([f])=f_*(\nu_{S^\ell})$, where $f_*$ is the pushforward of $f$ and $\nu_{S^\ell}$ is the generator of $H_\ell(S^{\ell})$, i.e., the fundamental class of the sphere $S^\ell$.  Then the map $\mathfrak{h}$ applied to the homotopy class $[f]$ gives the generator of $H_\ell(M;\mathbb{Z})\cong\Z$ multiplied by the winding number
\begin{equation}
\mathfrak{h}([f])=W(f)\nu_{M},
\end{equation}
where $\nu_{M}$ is the generator of $H_\ell(M;\mathbb{Z})$. Since $\mathfrak{h}$ is an isomorphism, different values of $W(f)$ exactly correspond to different elements of $\pi_\ell(M)$. Introducing the form $\omega_M$ dual to $\nu_M$\footnote{More precisely, $\omega_M$ is a closed $\ell$-form representing the cohomology class in $H^\ell(M;\mathbb{R})$ dual to the homology generator $\nu_M \in H_\ell(M;\mathbb{Z})$, meaning that its pairing with $\nu_M$ (integration over a manifold representing $\nu_M$) satisfies $\langle \omega_M, \nu_M \rangle= 1$.}, we can write the winding number as $W(f)=\langle \omega_M,f_*(\nu_{S^\ell}) \rangle$. Then, using the de Rham isomorphism and the property that pullback is adjoint to the pushforward, we can write the winding number in the integral form
\begin{equation}
    W(f)=\langle f^*\omega_M, \nu_{S^\ell} \rangle=\int_{S^{\ell}}f^*\omega_M.
\end{equation}
This is the standard representation of the winding number, which, for example, is used for computing the topological charge of Weyl points as Chern numbers.
Therefore, if one knows the form $\omega_M$, one can find the topological charge of the multifold nodal manifold.

Let us turn to the construction of this class. In most of the considered cases, except the non-minimal case of $\mathrm{AI}$ class discussed in Sec.~\ref{sec:AI_general_band_invariant}, the generator of the lowest nontrivial homology group is isomorphic to the cohomological class of the middle space of the double mapping cylinder that does not correspond to any of the cohomology classes of the endpoint spaces. We denote the form representing such a cohomological class as $\omega_X$, with the normalization
\begin{equation}
\langle \omega_X,\nu_X \rangle=1,
\end{equation}
so the form $\omega_X$ is the lowest non-trivial element of the cohomology group of the middle space $X$ with cohomology groups of the endspaces $A$ and $B$ factored out, and $\nu_X$ is the corresponding element of the homology group. Then we can construct the explicit form representing the generator of the cohomology group $H^\ell(M;\R)$ as
\begin{equation}\label{eq:connecting_map}
\omega_M=\omega_X\wedge\phi(\rho)d\rho,
\end{equation}
where $\rho$ is the normal coordinate in the double mapping cylinder and $\phi(\rho)$ is a function with compact support, such that its integral is $1$ over an interval $I$ that extends over the double mapping cylinder
\begin{equation}
\int_I \phi(\rho)d\rho=1.
\end{equation}
By construction, the form $\omega_M$ is non-zero, with the pairing being $\langle \omega_M, \nu_{M} \rangle=\pm 1$, where the sign depends on the orientation of the interval. This means that the form $\omega_M$ indeed represents the generator of $H^\ell(M,\R)$, and Eq.~\eqref{eq:connecting_map} gives an explicit construction of the connecting homomorphism in the Mayer--Vietoris sequence. However, the difficulty of this approach is that it requires choosing an orthogonal direction, which is not encoded directly in the Berry connection.

Nevertheless, the pullback of this form can be constructed explicitly, assuming a natural transversality condition. Namely, we can pick a particular point in the interval in the double mapping cylinder and a particular instance of the middle space associated with it. The transversality condition requires that the radial direction $\rho$ of the double mapping cylinder can be identified with the normal direction to the preimage of the middle spaces. This gives us a particular way to evaluate the winding number. On the sphere $S^\ell$, we choose the subspace of the fixed distinct eigenvalues corresponding to the preimage $\mathcal{L}_X=f^{-1}(X)$ of the middle space $X$. On $\mathcal{L}_X$ one can define the pullback of the form $\omega_X$ using a standard routine in topological band theory, since the form $\omega_X$ is constructed using only characteristic classes. The pullback of the form $\phi(\rho)d\rho$ is the compactly supported form integrated to $1$ localized around $\mathcal{L}_X$, depending only on normal coordinates to $\mathcal{L}_X$. Since the variables are separated, we can integrate the normal coordinate out and find that the winding number is
\begin{equation}\label{eq:winding_omega_X}
W(f)=\int_{\mathcal{L}_X}f^*\omega_X.
\end{equation}
The described picture also directly shows how the established isomorphism of cohomology groups of $M$ and $X$ translates into the calculation of the winding number.

Given that the lower-dimensional band invariants characterize the topology of multifold nodal points through the linking of the nodal manifolds~\cite{Iliasov:2026}, we anticipate that lower-dimensional invariants also encode the winding number $W(f)$. Due to the more complex nature of this problem, we leave a study of this relation to future work.

\subsection{Class $\mathrm{A}$}\label{sec:class_A_invariants}

The attached spaces here are Grassmannians, so the invariants they carry are the Chern classes of the bottom/top band. The interesting question is what the distinguished multigap invariant is. We can find it explicitly using the cohomology ring structure of the flag manifolds. It is known (see App.~\ref{app:flag_cohomology} for detailed discussion) that the cohomology ring of complex flag manifolds is fully described by Chern classes of their canonical bundles modulo relations given by symmetric polynomials.

As discussed in Sec.~\ref{sec:class_A_cohomology}, the (co)homology ring of the classifying space of triple degeneracies follows from the Mayer--Vietoris sequence, such that the homomorphism of cohomology groups $H^{2i}(F(l+1,m),\mathbb Z)
 \oplus H^{2i}(F(l,m+1),\mathbb Z)\to H^{2i}(F(l,1,m),\mathbb Z)$ in Eq.~\eqref{eq:A_MV_fourterm} is injective at each degree $2i$. 
Therefore, we are interested in finding the primitive generator in the quotient of cohomology groups
\begin{equation}\label{eq:AH6_quotient}
\frac{H^6(F(l,1,m),\mathbb Z)}
{H^6(F(l+1,m),\mathbb Z)
 \oplus H^6(F(l,m+1),\mathbb Z)}.
\end{equation}
One can interpret this group as the group of invariants describing a genuine multigap structure, as it quotients out the invariants coming from the single gap. We can find the required invariant from simple algebraic manipulations. Let us denote the Chern classes associated with the bundle $E_l$ as $a_i$, the Chern classes associated with the bundle $E_m$ as $b_i$, and $c_1$ denotes the first Chern class of the line bundle in the middle.

The cohomology rings of Grassmannians can be fully described by the classes generated by polynomials containing only $a_i$ or by the polynomials containing only $b_i$ due to the condition on triviality of the total bundle. Therefore, by quotienting, we discard all monomials containing only products of $a_i$ or products of $b_i$ from both the generators and relators for the cohomology ring of the flag manifold for each given degree. In other words, only mixed terms can contribute to the quotient of the cohomology group. Since this is the quotient of the abelian groups at each cohomological degree, but not the quotient of the full cohomological rings, we should be accurate and first establish how the relevant generators and relators look for the cohomology groups of the flag manifolds.

Having said that, before quotienting, there are 18 generators for the flag manifold $F(l,1,m)$ of degree six
\begin{equation}\nonumber
    \{a_3,b_3,a_2a_1, a_2b_1, a_2c_1, b_2b_1, b_2a_1, b_2c_1, a_1^2 b_1, a_1^2 c_1, b_1^2 a_1, b_1^2 c_1, c_1^2a_1, c_1^2b_1, a^3_1,b^3_1,c^3_1,a_1b_1c_1\}
\end{equation}
and the relations between generators coming from the triviality of the total bundle for the flag manifold read as

\begin{gather}
    a_1+b_1+c_1=0\\
    a_2+b_2+a_1b_1+a_1c_1+b_1c_1=0\\
    a_3+b_3+a_2b_1+a_2c_1+b_2a_1+b_2c_1+a_1b_1c_1=0.
\end{gather}
Using the first relation, we can eliminate $c_1=-a_1-b_1$ from the second and the third, as well as reduce the set of generators. This gives us 10 generators only depending on $a_i$ and $b_i$, and the relators become
\begin{gather}
    a_2+b_2-a^2_1-b_1^2-a_1b_1=0\\
    a_1^2b_1+b_1^2a_1=a_3+b_3-a_1a_2-b_1b_2.
\end{gather}

Multiplying the relation in degree four separately by $a_1$ and $b_1$ we obtain two linearly independent relations in degree six. Having done that, we can apply the quotient by the elements of Grassmannian cohomology classes, eliminating pure $a_i$ and $b_i$ monomials both in generators and relations. This leaves only 4 mixed generators
\begin{equation}\nonumber
    \{ a_2b_1, b_2a_1, a_1^2 b_1, b_1^2 a_1 \}
\end{equation}
with relations
\begin{gather}
    a_1b_2-a_1b_1^2-a_1^2b_1=0\\
    b_1a_2-b_1a^2_1-b_1^2a_1=0\\
    a_1^2b_1+b_1^2a_1=0.
\end{gather}
Substituting the third relation into the first two, we obtain that $a_1b_2=b_1a_2=0$, and the generators $a_1^2 b_1$ and $b_1^2 a_1$ differ only by a sign. Therefore, as a generator of the quotient \eqref{eq:AH6_quotient}, we can choose 
\begin{equation}
    \omega_X=a_1^2 b_1.
\end{equation} 
Using relations of the flag manifold and quotient by Grassmannian classes, we can write the form $\omega_X$ in several equivalent ways, for example, $\omega_X=b_1^2 c_1$.

\subsection{Class $\mathrm{AII}$}

For the $\mathrm{AII}$ class, we change the complex flag manifolds to quaternionic flag manifolds and Chern classes to symplectic Pontryagin classes, which are the second Chern classes of the complexified quaternionic bundles. Having said that, the machinery of the $\mathrm{A}$ class can be applied literally, and we obtained that the non-trivial invariant \begin{equation}
    \omega_X=a_1^2 b_1,
\end{equation}
where $a_1$ and $b_1$ are the first symplectic Pontryagin classes of the top and bottom bundles.

\subsection{Class $\mathrm{AI}$}

For class $\mathrm{AI}$, in comparison with the other classes, we should distinguish the minimal case of three bands, since the relevant cohomological class takes a different form from the generic multiband case. Furthermore, the generic case has a different cohomological origin than the other classes we considered; we discuss the consequences in the corresponding subsection.

\subsubsection{3-band case}

In the minimal three-band case, as discussed in Sec.~\ref{sec:AI_homotopy_results}, the differential form $\omega_X$ comes from the generator of the third cohomology group of the real flag manifold $H^3(F_{\mathbb R}(1,1,1),\R)$. This generator is the winding number of the group $\mathrm{SO}(3)$ and can be written using the Maurer-Cartan connection $\omega_g=g^{-1}dg$ as
\begin{equation}
\omega_X
= -\frac{1}{12\pi^2}
\tr\!\left(g^T dg\wedge g^T dg\wedge g^T dg\right).
\label{eq:omega_PT_plus_three}
\end{equation}
The element $g\in\mathrm{SO}(3)$ chooses a local oriented eigenframe in Hilbert space spanned by three eigenstates.

As was shown in the recent papers \cite{Jankowski:2026,Bzdusek:2026}, this invariant is related to the Dixmier--Douady invariant of the bundle gerbe for three-band models. It also has the presentation in terms of band projectors $P_i$ on $i$th band \cite{Laich:2026}
\begin{equation}
\omega_X
= \frac{1}{2\pi^2}
\tr\!\left(
P_1\,dP_2\wedge dP_2\wedge dP_1
\right).
\end{equation}

\subsubsection{Generic case}
\label{sec:AI_general_band_invariant}

In classes $\mathrm{A}$, $\mathrm{AII}$, and $\mathrm{AIII}$, as well as in the three-band class-$\mathrm{AI}$ case above, the relevant cohomology class $\omega_M$ originates from the middle space of the double mapping cylinder via the Mayer--Vietoris connecting homomorphism $\delta$. For class $\mathrm{AI}$ with four or more bands, the mechanism is different: the class $\omega_M$ instead arises from compatible degree-four classes on the two endpoint Grassmannians $A$ and $B$. With real coefficients, the relevant part of the Mayer--Vietoris sequence reads
\begin{equation}
 H^3(X)\xrightarrow{\;\delta\;}H^4\bigl(M(l,m)\bigr)
 \xrightarrow{\;(j_A^*,\,j_B^*)\;}H^4(A)\oplus H^4(B)
 \xrightarrow{\;u^*-v^*\;}H^4(X),
 \label{eq:AI_invariant_MV_sequence}
\end{equation}
where $j_A \colon A \hookrightarrow M(l,m)$ and $j_B \colon B \hookrightarrow M(l,m)$ are the inclusions, and $u \colon X \to A$ and $v \colon X \to B$ are the forgetful projections. Following Sec.~\ref{sec:class_AI}, we denote $A = F_{\mathbb{R}}(l + 1, m)$, $B = F_{\mathbb{R}}(l, m + 1)$, and $X = F_{\mathbb{R}}(l, 1, m)$, with tautological bundles $E_l \oplus L \oplus E_m \simeq \mathbb{R}^n$ over $X$. 

As shown in Sec.~\ref{sec:AI_triple_charge}, the image of $\delta$ vanishes whenever $n \ge 4$, so $(j_A^*,\,j_B^*)$ maps $H^4\bigl(M(l,m)\bigr)$ isomorphically onto $\ker(u^* - v^*)$. Since the bundles $E_{l+1} = E_l \oplus L$ on $X$ and the real line bundle $L$ has vanishing Pontryagin class, the normalized pair $\bigl(2p_1(E_{l+1}),\,2p_1(E_l)\bigr)$ (see App.~\ref{sec:AI_integral_normalization} for the origin of the multiplier $2$) in Eq.~\eqref{eq:AI_charge_restrictions} lies in $\ker(u^* - v^*)$ and therefore specifies the normalized cohomology generator $\omega_M \in H^4\bigl(M(l,m); \mathbb{R}\bigr)$. Below, we translate $\omega_M$ into an explicit band invariant.

Consider a smooth real symmetric Hamiltonian $H(\boldsymbol{k})$ defined on a four-dimensional sphere $S^4$, inducing a map $f \colon S^4 \to M(l,m)$ to the classifying space. We enumerate its eigenvalues in decreasing order as in Sec.~\ref{sec:class_AI} and forbid the triple degeneracy $\lambda_l = \lambda_{l+1} = \lambda_{l+2}$ everywhere on $S^4$. Because the two adjacent gaps around $\lambda_{l+1}$ can still separately close on the sphere, neither the $l$-band nor the $(l+1)$-band eigenspace needs to remain gapped over all of $S^4$. Instead, $S^4$ is covered by the two open regions
\begin{equation}
 V_A=\{\boldsymbol{k}\in S^4:\lambda_{l+1}>\lambda_{l+2}\},\qquad
 V_B=\{\boldsymbol{k}\in S^4:\lambda_l>\lambda_{l+1}\},
 \label{eq:AI_parameter_gap_cover}
\end{equation}
where the upper $l+1$ bands define a smooth real vector bundle $E_{l+1}$ on $V_A$ and the upper $l$ bands define $E_l$ on $V_B$. In a fixed real basis for the $\mathcal{T}^2=+1$ local symmetry, the spectral projectors $P_r$ determine the Berry connections, curvatures, and Pontryagin forms
\begin{equation}
 \nabla_r=P_r\mathrm{d},\qquad
 \mathcal F_r=P_r(\mathrm{d}P_r\wedge\mathrm{d}P_r)P_r,\qquad
 p_1(E_r)=-\frac{1}{8\pi^2}
 \tr(\mathcal F_r\wedge\mathcal F_r),\qquad r=l,l+1,
 \label{eq:AI_Pontryagin_form}
\end{equation}
where $\mathrm{d}$ differentiates with respect to the coordinates on $S^4$, the trace acts in the real band bundle, and the Pontryagin class $p_1(E_r)$ lies in de Rham cohomology.

On the overlap $V_A\cap V_B$, both adjacent gaps are open, and the rank-$(l+1)$ bundle splits as $E_{l+1} = E_l \oplus L$. Even though $p_1(E_{l+1})$ and $p_1(E_l)$ represent the same cohomology class on $V_A\cap V_B$, they need not coincide pointwise as differential forms because the Berry connection on $E_{l+1}$ couples $E_l$ and $L$. To explicitly capture their difference, we compare the Berry connection on $E_{l+1}$ with the direct-sum connection preserving the splitting $E_l\oplus L$. Locally on $V_A\cap V_B$, we choose a real orthonormal basis $(|\psi_1\rangle,\ldots,|\psi_l\rangle)$ of $E_l$ together with a real unit eigenvector $|\psi_{l+1}\rangle$ spanning the middle eigenline $L$. Combining them into the adapted local orthonormal basis $(|\psi_1\rangle,\ldots,|\psi_l\rangle,|\psi_{l+1}\rangle)$ of $E_{l+1}$, the connection matrices for merged and split bundles read
\begin{equation}
 \mathcal A_{\mathrm{merged}}=\begin{pmatrix}a&\beta\\-\beta^T&0\end{pmatrix},\qquad
 \mathcal A_{\mathrm{split}}=\begin{pmatrix}a&0\\0&0\end{pmatrix},\qquad
 a_{ij}=\langle\psi_i|\mathrm{d}\psi_j\rangle,\quad
 \beta_i=\langle\psi_i|\mathrm{d}\psi_{l+1}\rangle,
 \label{eq:AI_split_connections}
\end{equation}
for $i,j = 1,\ldots,l$. Here $a$ is the $l\times l$ Berry connection matrix on $E_l$, the column vector $\beta$ encodes the interband coupling between $E_l$ and $L$, and the bottom-right entry vanishes because $|\psi_{l+1}\rangle$ is a real unit vector as $\langle\psi_{l+1}|\mathrm{d}\psi_{l+1}\rangle = 0$.

Recall that the Chern--Simons three-form of a connection $\mathcal A$ is~\cite{ChernSimons:1974}
\begin{equation}
 \operatorname{CS}(\mathcal A)
 =-\frac{1}{8\pi^2}\tr\!\left(
 \mathcal A\wedge\mathrm{d}\mathcal A
 +\frac23\mathcal A\wedge\mathcal A\wedge\mathcal A\right).
 \label{eq:AI_CS_form}
\end{equation}
Taking the difference between the Chern-Simons forms associated with different connections defines the relative Chern--Simons, the differential of which gives the difference of the Pontryagin forms~\cite{Mora:2006}
\begin{gather}
 \operatorname{CS}_{\mathrm{rel.}}=\operatorname{CS}(\mathcal A_{\mathrm{merged}})
 -\operatorname{CS}(\mathcal A_{\mathrm{split}}),\nonumber\\
 \mathrm{d}\operatorname{CS}_{\mathrm{rel.}}=p_1(E_{l+1})-p_1(E_l).
 \label{eq:AI_transgression}
\end{gather}
While $\operatorname{CS}(\mathcal A_{\mathrm{merged}})$ and $\operatorname{CS}(\mathcal A_{\mathrm{split}})$ individually depend on the choice of local basis, their basis-dependent terms cancel identically under any change of adapted basis, so $\operatorname{CS}_{\mathrm{rel.}}$ is globally well-defined on $V_A\cap V_B$.

Equation~\eqref{eq:AI_transgression} is the differential-form counterpart of the kernel condition in Mayer--Vietoris sequence in Eq.~\eqref{eq:AI_invariant_MV_sequence}. On the overlap, the two local Pontryagin forms agree up to an exact form. Joined by the relative Chern-Simons form $\operatorname{CS}_{\mathrm{rel.}}$, the triple $2\bigl(p_1(E_{l+1}),\,p_1(E_l),\,\operatorname{CS}_{\mathrm{rel.}}\bigr)$ represents the pullback $f^*\omega_M$ on $S^4$.

To evaluate the corresponding winding number $W(f) = \int_{S^4} f^*\omega_M$, we partition $S^4$ into two regions $S_A\subset V_A$ and $S_B\subset V_B$ with disjoint interiors meeting along a smooth interface $\mathcal{L}_X = \partial S_A = -\partial S_B$ inside the overlap $V_A\cap V_B$. Integrating the Pontryagin forms together with the relative Chern-Simons form over this decomposition gives
\begin{equation}
 W(f)=2\left[
 \int_{S_A}p_1(E_{l+1})
 +\int_{S_B}p_1(E_l)
 -\int_{\mathcal{L}_X} \operatorname{CS}_{\mathrm{rel.}}\right].
 \label{eq:AI_general_charge}
\end{equation}
One can readily verify that $W(f)$ is independent of how the dividing surface $\mathcal{L}_X$ is chosen: deforming $\mathcal{L}_X$ shifts the two bulk integrals by the integral of $p_1(E_{l+1}) - p_1(E_l)$ over the swept four-dimensional region, which cancels against the change in the interface integral by Stokes' theorem and Eq.~\eqref{eq:AI_transgression}. Consequently, Eq.~\eqref{eq:AI_general_charge} evaluates the topological pairing $\langle f^*\omega_M,\nu_{S^4}\rangle$ introduced in Sec.~\ref{sec:invariants}. Note that in Eq.~\eqref{eq:AI_general_charge} only the combined sum of the integrals is quantized, and the prefactor of $2$ fixes the normalization, such that $W(f)$ gives the winding number exactly.

Let us check how Eq.~\eqref{eq:AI_general_charge} behaves in the four-band and minimal three-band limits. For the two four-band partitions, one of the bulk terms drops out identically. For example, in the case of $(l,m) = (1,2)$, $p_1(E_1) = 0$ because $E_1$ is a real line bundle. In turn, the charge is given by the remaining bulk Pontryagin integral together with the interface term $-\int_{\mathcal{L}_X} \operatorname{CS}_{\mathrm{rel.}}$.

In the case of the minimal three-band case $(l,m) = (1,1)$, both Pontryagin forms vanish, so Eq.~\eqref{eq:AI_transgression} reduces to $\mathrm{d}\operatorname{CS}_{\mathrm{rel.}} = 0$. In this limit, direct evaluation of Eq.~\eqref{eq:AI_transgression} yields $\operatorname{CS}_{\mathrm{rel.}} = -\omega_X/2$, and Eq.~\eqref{eq:AI_general_charge} recovers the formula $W(f) = \int_{\mathcal{L}_X} \omega_X$.

\subsection{Class $\mathrm{AIII}$}

For class $\mathrm{AIII}$, the general strategy follows the discussion of classes $\mathrm{A}$ and $\mathrm{AII}$. Namely, we need to consider the quotient of the cohomology groups in the lowest non-trivial degree, which in this case is equal to six. The nuance is that the spaces are no longer pure flag manifolds, and the inclusions of cohomology groups are trickier. As discussed in App.~\ref{app:poincare_property_AIII}, the cohomology group of the middle space in degree six is generated by the following classes in case of $n\ge 4$
\begin{equation}
    H^{6}(\C P^{n-1}\times \mathrm{U}(n),\Z)=H^{6}(\C P^{n-1}\times \mathrm{SU}(n)\times S^1,\Z)=\Z[y_5\sigma,\beta y_3\sigma, \beta^3]
\end{equation}
where $\beta$ is the first Chern class of the complex Grassmannian $\mathrm{U}(n)/\mathrm{U}(1)\times \mathrm{U}(n-1)\simeq \C P^{n-1}$, which is the generator of the cohomology ring $H^*(\C P^{n-1},\Z)$, $y_i$ are higher-dimensional winding numbers coming from the cohomology ring of $\mathrm{SU}(n)$ and $\sigma$ is the winding number coming from $S^1$. The notation $\Z[y_5\sigma,\beta y_3\sigma, \beta^3]$ means that the cohomology group is isomorphic to $\Z^3$ with generators $y_5\sigma$, $\beta y_3\sigma$ and $\beta^3$.

The homomorphism of the cohomology groups
\begin{equation}
H^6(\C P^{n-1}\times \mathrm{SU}(n))\xrightarrow{v^*} H^{6}(\C P^{n-1}\times \mathrm{SU}(n)\times S^1,\Z)
\end{equation}
is inclusion, and in degree six its image is $\Z[\beta^3]$. The nontrivial homomorphism is
\begin{equation}
H^6(\mathrm{U}(n))\xrightarrow{u^*} H^{6}(\C P^{n-1}\times \mathrm{SU}(n)\times S^1,\Z).
\end{equation}
On the level of cohomology rings, which capture all cohomology degrees in the Mayer--Vietoris sequence, the homomorphism $u^*$ is described by the formula (see App.~\ref{app:AIII_pullbacks})
\begin{gather}
    \begin{cases}
    u^*(x_1)=\sigma\\
    u^*(x_{2j-1})=y_{2j-1}+\beta^{j-1}\sigma, \quad j=2,\ldots,n,
    \end{cases}
\end{gather}
where $x_i$ are the generators of the cohomology ring of $\mathrm{U}(n)$. When specifying it to degree six, one finds that the image of the homomorphism is $\Z[y_5\sigma]$, which is the image of the unique generator $x_5x_1$ of $H^6(\mathrm{U}(n))$. Removing the generators coming from the images of $u^*$ and $v^*$ from $H^{6}(\C P^{n-1}\times \mathrm{U}(n),\Z)$ leaves us with the only choice for $\omega_X$ equal to 
\begin{equation}
    \omega_X=\beta y_3\sigma,
\end{equation} 
which is the mixed Chern-winding class. One can check by repeating the calculation that this result holds for any $n\ge 2$.

\section{Conclusion}\label{sec:conclusion}

In this work, we have constructed classifying spaces $M$ for multifold band degeneracies across AZ classes with local symmetries and analyzed their topological invariants in finite-band and stable limits. Unlike minimal twofold degeneracies, a multifold degeneracy admits no uniform spectral gap on an enclosing sphere, because lower-fold degeneracy loci intersect it. No single homogeneous space can therefore describe the corresponding classifying space. Instead, the symmetry-constrained matrix space is stratified into eigenvalue-multiplicity cells carrying flag manifolds or related homogeneous spaces, glued along cell boundaries by gap-closing projections. Removing the forbidden $k$-fold strata and applying generalized spectral flattening retract $M$ onto a diagram of homogeneous spaces: a double mapping cylinder for minimal multifold degeneracies, and a mapping simplex for higher-order degeneracies across all ten AZ classes.

Applying the van Kampen theorem and Mayer--Vietoris sequences to these classifying spaces yields their (co)homology and lowest nontrivial homotopy groups. In turn, representing the resulting cohomology classes by differential forms translates them into explicit band invariants. In the four classes analyzed in detail ($\mathrm{A}$, $\mathrm{AII}$, $\mathrm{AI}$, and $\mathrm{AIII}$), minimal multifold degeneracies retain stable integer charges independent of the number of bands. At the level of band invariants, however, class $\mathrm{AI}$ differs qualitatively from the other cases. In classes $\mathrm{A}$, $\mathrm{AII}$, and $\mathrm{AIII}$, as well as in the three-band case of class $\mathrm{AI}$, the band invariant representing the lowest homotopy group is a single multigap class built from Chern, symplectic Pontryagin, or winding classes. With four or more bands in class $\mathrm{AI}$, the charge is instead constructed from three differential forms (two Pontryagin forms and a relative Chern--Simons form) evaluated on different regions of the enclosing sphere.

Several parts of this classification remain open in the present work. We computed the full integral (co)homology groups for arbitrary degeneracy order $k$ and arbitrary band numbers only in classes $\mathrm{A}$ and $\mathrm{AII}$. In class $\mathrm{AIII}$, we computed the full cohomology only for minimal fourfold zero-energy degeneracies, while in class $\mathrm{AI}$ we determined the lowest integral homotopy group of triple degeneracies together with the $\mathbb{Z}_2$ cohomology (supplemented by Alexander duality for higher $k$). For higher-order degeneracies in classes $\mathrm{AI}$ and $\mathrm{AIII}$ and for the six remaining chiral and BdG classes, the mapping simplices are constructed, while their cohomology groups remain to be computed. Likewise, the differential-form representations of band invariants are restricted to minimal multifold degeneracies.

These results and open questions suggest several directions for future investigation. Some are direct extensions of the classifying-space calculations; others concern geometric reformulations, physical signatures, and broader matrix classes.

First, completing the (co)homology and homotopy calculations for the remaining mapping simplices would test whether unitary and symplectic classes always preserve stable integer charges while orthogonal classes develop torsion or unstable invariants. Beyond the lowest nontrivial homotopy group, higher-degree cohomology and higher homotopy groups $\pi_d(M)$ govern both global band classifications over parameter spaces and additional topological charges stabilizing extended multifold nodal manifolds.

Second, the differential-form invariants can be connected more closely to multiband quantum geometry, including spectral-projector calculus~\cite{Avdoshkin:2025,Mitscherling:2025} and bundle gerbes~\cite{Jankowski:2026,Bzdusek:2026}. Because no single band bundle stays globally defined on an enclosing sphere around a multifold nodal point, formulations that do not rely on a single global band bundle naturally fit this setting. In three-band class $\mathrm{AI}$, the corresponding invariant already reproduces the Dixmier--Douady gerbe invariant and admits a compact projector description. Extending such gauge-invariant projector and higher-gerbe formulas to other classes and to higher-order mapping simplices would allow direct evaluation of multifold topological invariants from Bloch Hamiltonians.

Third, it remains to connect the classifying-space invariants to geometric and physical signatures of multifold topology. On the geometric side, our companion work~\cite{Iliasov:2026} characterizes minimal multifold nodal points through the linking of lower-fold nodal manifolds and lower-dimensional band invariants evaluated on those submanifolds. Derivation of a general correspondence between those linking invariants and the cohomology generators of $M$ (including higher-order linking for $k \ge 4$) would make the geometric interpretation of these cohomology classes more explicit. On the physical side, the bulk--boundary correspondence of generic multifold degeneracies remains largely unexplored: we do not yet know how these bulk invariants manifest in boundary nodal structures or quantized adiabatic pumping~\cite{Lohse:2018,Zilberberg:2018,Ozawa:2019}.

Fourth, extending the stratification construction from local AZ symmetries to equivariant symmetry classes would encompass both crystalline symmetries and nonlocal AZ symmetries. Point-group and magnetic space-group symmetries reduce the codimension of multifold degeneracies so that they appear in three-dimensional crystals~\cite{Bradlyn:2016,Lenggenhager:2022,Yu:2022}. Equivariant mapping simplices could therefore provide a complementary classifying-space description of such symmetry-stabilized multifold degeneracies, both in three dimensions and in higher-dimensional parameter spaces.

Finally, the stratification strategy applies beyond static Hermitian Hamiltonians to more general matrix spaces. In periodically driven Floquet systems, unitary evolution operators replace Hermitian Hamiltonians, so real eigenvalues give way to quasienergies on a circle with cyclic band orderings and quasienergy degeneracies. In non-Hermitian systems, complex eigenvalues and coalescing Jordan blocks produce multifold exceptional points~\cite{Wojcik:2020,Delplace:2021,Yoshida:2025,Yoshida:2026}, so Jordan-block strata take the place of partial flag manifolds. Works in this direction include the construction of classifying spaces for nondegenerate non-Hermitian Hamiltonians~\cite{Wojcik:2020,Yang:2024} and a recent application of Jordan-block stratification to the topology of exceptional points~\cite{Konig:2026}. 

\begin{appendix}
\section{Cohomology groups of complex flag manifolds}
\label{app:flag_cohomology}

In this appendix we discuss the cohomology ring of the flag manifolds, their interpretation in terms of Chern classes and the corresponding Poincare polynomials. We start with the simpler example of the complete (or full) flag manifold and after that consider arbitrary flag manifolds, which are also called partial flag manifolds.

\subsection{The complete flag manifold}

Let $F_n = F(1,1,\ldots,1)\simeq \mathrm{U}(n)/\mathrm{U}(1)^{n}$ be the complete flag manifold.  A point of $F_n$ is, by definition, a sequence of complex vector subspaces~\cite{Hatcher}

\begin{equation*}
0 = V_0 \subset V_1 \subset V_2 \subset \cdots \subset V_n = \C^n,
\qquad
\dim_{\C} V_i = i.
\end{equation*}

Over $F_n$, there are several natural vector bundles.  First, let us introduce the rank $i$ tautological
subbundle denoted by $S_i$.  Its fiber over the flag $(V_1 \subset \cdots \subset V_n)$ is the vector space $V_i$. These bundles form a filtration 
\begin{equation}\label{eq:full_flag_filtration}
0 = S_0 \subset S_1 \subset S_2 \subset \cdots \subset S_n\simeq F_n\times\C^{n},
\end{equation}
where the last bundle is trivial, because its fiber is always $\C^n$. Second, we define the canonical line (rank one) bundles
\begin{equation*}
L_i = S_i/S_{i-1},
\qquad i=1,\ldots,n.
\end{equation*}
These are the bundles on which the groups $\mathrm{U}(1)$ act, and from the perspective of the topological band theory can be viewed as bundles of eigenvectors. Motivated by this analogy, in the following, we will sometimes refer to these bundles as bands. The line bundles $L_i$ are non-trivial and carry the first Chern class, which we denote as
\begin{equation*}
x_i = c_1(L_i) \in H^2(F_n;\Z).
\end{equation*}
These classes $x_1,\ldots,x_n$ are the main generators of the cohomology
ring of the flag manifold.

The filtration \eqref{eq:full_flag_filtration} says that the trivial bundle $S_n$ is built from
the line bundles $L_i$
\begin{equation*}
S_n = L_1 \oplus L_2 \oplus \cdots \oplus L_n.
\end{equation*}
This equality means that the total Chern class of $S_n$ is
the product of the total Chern classes of the quotient bundles $L_i$.  By the
Whitney product formula~\cite{MilnorStasheff:1974},

\begin{equation*}
c(S_n) = c(L_1)c(L_2)\cdots c(L_n).
\end{equation*}

Since $S_n$ is trivial, its total Chern class $c(S_n)$ is equal to $1$.  Also,
for a line bundle $L_i$ we have
\begin{equation*}
c(L_i) = 1+x_i.
\end{equation*}

Therefore we have the following equation on $x_i$
\begin{equation*}
(1+x_1)(1+x_2)\cdots(1+x_n) = 1.
\end{equation*}

Expanding the left-hand side gives
\begin{equation*}
1 + e_1(x_1,\ldots,x_n) + e_2(x_1,\ldots,x_n)
+ \cdots + e_n(x_1,\ldots,x_n) = 1,
\end{equation*}
where $e_j$ is the $j$-th elementary symmetric polynomial.  Hence

\begin{equation*}
e_1(x_1,\ldots,x_n) = e_2(x_1,\ldots,x_n)
= \cdots = e_n(x_1,\ldots,x_n) = 0.
\end{equation*}

So the triviality of the ambient bundle gives the elementary symmetric
relations among the Chern classes $x_i$.

The preceding calculations do not prove that there are no other generators and relations in the cohomology ring of the full flag manifolds. Nevertheless, it turns out that this description is full due to Borel's theorem \cite{Borel:1953}. Namely, it states that the integral cohomology ring of $F_n$ is

\begin{equation*}
H^*(F_n;\Z)
\cong
\frac{\Z[x_1,\ldots,x_n]}{(e_1,e_2,\ldots,e_n)},
\end{equation*}
where $x_i=c_1(L_i)$, and $e_j$ denotes the $j$-th elementary
symmetric polynomial in $x_1,\ldots,x_n$. Thus every cohomology class of $F_n$ can be written as a polynomial in the
Chern classes $x_1,\ldots,x_n$.

\subsection{From the ring to the Poincare polynomial}

The Poincare polynomial of a space $X$ is

\begin{equation}\label{eq:app_Poincare_polynom}
P_X(t) = \sum_{k\geq 0} b_k(X)t^k,
\end{equation}
where $b_k(X) = \operatorname{rank}_{\Z} H^k(X;\Z)$. For complex flag manifolds, the odd cohomology groups vanish.  Therefore the
Poincaré polynomial only contains even powers of $t$.

The Poincaré polynomial can be found using purely algebraic methods. On the algebraic side, the corresponding generating function is called the Hilbert-Poincaré series of the graded ring $H^*(F_n,\R)$, which is the generating function for the ranks of the submodules at the given degree and coincides with Eq.~\eqref{eq:app_Poincare_polynom}.
The polynomial ring $\Z[x_1,\ldots,x_n]$, with all variables in degree $2$, has Hilbert-Poincaré series
\begin{equation*}
P_{\Z[x_1,\ldots,x_n]}(t)
=
\frac{1}{(1-t^2)^n},
\end{equation*}
where each term $(1-t^2)^{-1}$ is the generating function for a ring over one generator. Because the generators are independent, the full generating function is a product of $n$ such terms.
The relation $e_j$ in turn has degree $2j$.  The sequence of homogeneous relations
$e_1,e_2,\ldots,e_n$ is regular \footnote{A sequence of homogeneous elements $f_1,\ldots,f_s$ in a graded ring
$A$ is called a regular sequence if $f_1$ is not a zero divisor in $A$, and, for every $j>1$, the image of $f_j$ is not a zero divisor
in $A/(f_1,\ldots,f_{j-1})$.
If \(\deg f_j=d_j\), then $P_{A/(f_1,\ldots,f_s)}(t)
= P_A(t)\prod_{j=1}^{s}(1-t^{d_j})$.}, so the quotient by these
relations multiplies the Hilbert-Poincaré series by

\begin{equation*}
(1-t^2)(1-t^4)\cdots(1-t^{2n}).
\end{equation*}

Therefore, the Poincaré polynomial for the complete flag manifold is given by the formula
\begin{equation*}
P_{H^*(F_n,\Z)}(t)=P_{F_n}(t)
=
\prod_{j=1}^{n}\frac{1-t^{2j}}{1-t^2}=[n]!_{t^2}.
\end{equation*}

Let us consider the simplest example.
The complete flag manifold in $\C^2$ is
$F_2 \simeq \mathbb{C}P^1$.
The formula gives
\begin{equation*}
P_{F_2}(t) = 1+t^2,
\end{equation*}
which agrees with the usual cohomology of the Riemann sphere.

\subsection{Partial flag manifolds}

The cohomology ring of the partial flag manifold as well as its Poincaré series can be described analogously to the case of the full flag manifold. The difference is that the relation on Chern classes is more complicated. Let $F_{\bf{n}}=F (n_1,n_2,\ldots,n_k)\simeq \frac{\mathrm{U}(n)}{\mathrm{U}(n_1)\times \mathrm{U}(n_2)\times\ldots \times \mathrm{U}(n_k)}$ be the partial complex flag manifold whose points are flags
\begin{equation}
0=V_0
\subset V_{1}
\subset\cdots\subset V_i\subset\cdots
\subset V_{k}=\mathbb{C}^n,
\qquad
\dim_{\mathbb{C}}V_{i}=\sum^i_{j=1} n_{j}.
\end{equation}

As in the complete flag-manifold case, there are the tautological and quotient bundles, where a tautological bundle $S_i$ assigns the vector space $V_i$ to the point in the flag manifold, and the quotient bundle $E_i=S_i/S_{i-1}$ is the quotient of two successive tautological bundles, with the action of the group $\mathrm{U}(n_i)$. The only essential difference from the complete flag case is that the
successive quotient bundles need not be line bundles. Therefore, it also admits higher-dimensional Chern classes, which we denote as
\begin{equation}
x_j^{(i)} = c_j(E_i)
\in
H^{2j}(F_{\bf{n}};\mathbb{Z}),
\qquad
1\leq j\leq n_i.
\end{equation}

Exactly as for the complete flag manifold, the filtration of the trivial
bundle implies that the product of Chern classes is trivial
\begin{equation}\label{eq:partial_flag_whitney}
\prod_{i=1}^{k}c(E_i)=c(F_{\bf{n}}\times \C^n)=1.
\end{equation}
Equivalently, we can rewrite this relation using Chern polynomials $c_t(E_i)$, which are convenient for keeping track of degrees,
\begin{equation}
\prod_{i=1}^{k}c_t(E_i)=1,
\end{equation}
where the Chern polynomial is defined as
\begin{equation}
c_t(E_i)
=
\sum_{j=0}^{n_i}x_j^{(i)}t^j
=
1+x_1^{(i)}t+\cdots+x_{n_i}^{(i)}t^{n_i}.
\end{equation}

Expanding the product on the left of Eq.~\eqref{eq:partial_flag_whitney}, we obtain
\begin{equation}
\prod_{i=1}^{k}c_t(E_i)
=1+\sum_{j=1}^{n}R_j t^j,
\end{equation}
where the polynomials $R_j$ have the form
\begin{equation}
R_j
=
\sum_{\substack{l_1+\cdots+l_{k}=j\\ l_i\geq 0}}
x_{l_1}^{(1)}
\cdots
x_{l_{k}}^{(k)},
\end{equation} 
with the conventions
$x_0^{(i)}=1$ and $x_l^{(i)}=0$ for $l>n_i$. 
Hence, we find the relations between generators of cohomology groups of the partial flag manifold
\begin{equation}
R_1=\cdots=R_n=0.
\end{equation}

Borel's presentation of the integral cohomology ring is therefore
\begin{equation}
H^*(F_{\bf{n}},\mathbb{Z})
\cong
\frac{
\mathbb{Z}
\bigl[
x_j^{(i)}
\mid
1\leq i\leq k,\;
1\leq j\leq n_i
\bigr]
}{
(R_1,\ldots,R_n)
}.
\end{equation}

In the case where every $n_i=1$, each quotient bundle is a line bundle $E_i=L_i$, which admits only the first Chern classe, and one recovers the description of the complete flag manifold.

To find the Poincaré polynomial of the partial flag manifold $F_{\bf{n}}$, we proceed as in the case of the complete flag manifold. The first step to describe the Hilbert-Poincaré
series of the ring $P_{H^*(F_{\bf{n}};\Z)}(t)$ is to write the generating series with omitted relations, which gives
\begin{equation}
\prod_{i=1}^{k}
\prod_{j=1}^{n_i}
\frac{1}{1-t^{2j}}.
\end{equation}
Then we quotient out the relations. Since the sequence $R_1,\ldots,R_n$ is regular and
$\deg R_j=2j$, we find
\begin{equation}
P_{H^*(F_{\bf{n}};\Z)}(t)=P_{F_{\bf{n}}}(t)
=
\frac{
\textstyle\prod_{j=1}^{n}(1-t^{2j})
}{
\textstyle
\prod_{i=1}^{k}
\prod_{j=1}^{n_i}(1-t^{2j})
}=\frac{[n]!_{t^2}}
{[n_1]!_{t^2}\cdots[n_{k}]!_{t^2}}.
\end{equation}

When the partition consists of two blocks, the partial flag manifold becomes Grassmannian. For example, let us consider the case of $F_{(1,n-1)}=\mathrm{U}(n)/\mathrm{U}(1)\times \mathrm{U}(n-1)=\mathbb{C}P^{n-1}$. Using the formula for the Poincaré polynomial, we obtain 
\begin{equation}
P_{\mathbb{C}P^{n-1}}(t)
=
1+t^2+t^4+\cdots+t^{2(n-1)},
\end{equation}
which shows that complex projective space has one generator in each even dimension.

\subsection{Schubert polynomial basis and projections of flag manifolds}
\label{app:schubert_basis}

As discussed in the previous sections, the cohomology groups of complex flag manifolds are described in terms of Chern classes of the tautological/quotient bundles. However, in Secs.~\ref{sec:class_A_cohomology} and~\ref{sec:class_A_higher}, we also need to compare the cohomology groups of different flag manifolds related by forgetful projections (band-merging maps). Specifically, the Mayer--Vietoris calculation over $\mathbb{Z}$ relies on three properties: forgetful pullbacks are injective, the images of $A = F(l+1,m)$ and $B = F(l,m+1)$ inside $A \cap B = F(l,1,m)$ intersect trivially in positive degrees, and the quotient of cohomology groups is torsion-free. Because the Whitney sum relations are non-linear and couple Chern classes of various degrees, these properties are not automatic from the Chern-class generators alone. They become transparent once we introduce a canonical basis of the cohomology group of the full flag manifold $H^*(F_n;\mathbb{Z})$, the basis of \emph{Schubert polynomials}~\cite{Bernstein:1973,Fulton:1997,Manivel:2001}.

Recall that $H^*(F_n;\mathbb{Z}) \cong \mathbb{Z}[x_1,\ldots,x_n]/(e_1,\ldots,e_n)$, where $x_r = c_1(L_r)$ is the first Chern class of the $r$-th band (quotient bundle). For each adjacent pair of bands ($1 \le r \le n - 1$), let $s_r$ swap the variables $x_r$ and $x_{r+1}$, and define the \emph{divided-difference operator} $\partial_r$ on $\mathbb{Z}[x_1,\ldots,x_n]$ by
\begin{equation}
 \partial_r f := \frac{f - s_r (f)}{x_r - x_{r+1}}.
 \label{eq:app_divided_diff}
\end{equation}
Since $f - s_r (f)$ vanishes whenever $x_r = x_{r+1}$, the numerator is always divisible by $x_r - x_{r+1}$, so $\partial_r$ lowers polynomial degree by $1$. Notice that $\partial_r f = 0$ if and only if $f$ is symmetric in $x_r$ and $x_{r+1}$; in particular, $\partial_r^2 = 0$, and $\partial_r$ preserves the ideal generated by symmetric polynomials $(e_1,\ldots,e_n)$. Moreover, the operators $\partial_r$ satisfy the same commutation and braid relations as adjacent transpositions in the symmetric group $S_n$~\cite{Fulton:1997,Manivel:2001}.

Schubert polynomials are indexed by permutations $w \in S_n$, written in one-line notation as $w(1)w(2)\cdots w(n)$ \cite{Macdonald:1991}. The \emph{length} $\ell(w)$ of a permutation $w$ is the number of pairs $a < b$ with $w(a) > w(b)$, which is the number of adjacent transpositions required to construct the permutation from the trivial one. The permutation length ranges from $\ell(\mathrm{id}) = 0$ for the trivial permutation $12\cdots n$ to $\ell(w_0) = n(n-1)/2$ for the reversed permutation $w_0 = n\cdots 21$. An adjacent position $r \in \{1,\ldots,n-1\}$ with $w(r) > w(r+1)$ is called a \emph{descent} of $w$; swapping $w(r)$ and $w(r+1)$ then gives a permutation $w s_r$ of length $\ell(w) - 1$. Starting from the single top monomial for $w_0$, the \emph{Schubert polynomials} $\mathfrak{S}_w \in \mathbb{Z}[x_1,\ldots,x_n]$ are defined recursively downward in length by~\cite{Fulton:1997,Manivel:2001,Macdonald:1991}
\begin{equation}
 \mathfrak{S}_{w_0}(x_1,\ldots,x_n) := x_1^{n-1} x_2^{n-2} \cdots x_{n-1},
 \qquad
 \mathfrak{S}_{w s_r} := \partial_r \mathfrak{S}_w \quad \bigl(w(r) > w(r+1)\bigr).
 \label{eq:app_schubert_def}
\end{equation}
Because the operators $\partial_r$ obey the braid relations of $S_n$, $\mathfrak{S}_w$ does not depend on the sequence of steps chosen from $w_0$ down to $w$. Each $\mathfrak{S}_w$ is a homogeneous polynomial of degree $\ell(w)$, terminating at $\mathfrak{S}_{\mathrm{id}} = 1$ in degree $0$. Remarkably, the Schubert polynomials of degree $k$ form a basis of the integral cohomology groups $H^{2k}(F_n;\mathbb{Z})$~\cite{Bernstein:1973,Fulton:1997,Manivel:2001}.

For applications in topological band theory, importantly, Eq.~\eqref{eq:app_schubert_def} describes how exchange of bands acts on the Schubert polynomials $\mathfrak{S}_w$. If $w$ has no descent at position $r$ [i.e. $w(r) < w(r+1)$], then $w s_r$ has a descent at $r$, and we have $\mathfrak{S}_w = \partial_r \mathfrak{S}_{w s_r}$. Applying $\partial_r$ again gives $\partial_r \mathfrak{S}_w = \partial_r^2 \mathfrak{S}_{w s_r} = 0$, which means that $\mathfrak{S}_w$ is symmetric in $x_r$ and $x_{r+1}$. Conversely, if $w(r) > w(r+1)$, then $\partial_r \mathfrak{S}_w = \mathfrak{S}_{w s_r} \neq 0$. Hence $\mathfrak{S}_w$ is symmetric in $(x_r, x_{r+1})$ precisely when $w(r) < w(r+1)$.

Now consider a partial flag manifold $F(n_1,\ldots,n_k)$, whose $n$ bands are grouped into $k$ consecutive blocks $E_1,\ldots,E_k$. Under the forgetful projection $\pi$ from the full flag manifold $F_n$ to the partial one $F(n_1,\ldots,n_k)$, the Chern classes $x^{(p)}_j=c_j(E_p)$ pull back to the elementary symmetric polynomials in the band variables of the $p$-th block. Whenever a permutation $w \in S_n$ is \emph{increasing within every band block} (meaning its descents occur only at indices corresponding to the open gaps between blocks), $\mathfrak{S}_w$ is symmetric in every adjacent pair inside each block; by the fundamental theorem of symmetric polynomials, $\mathfrak{S}_w$ is therefore a polynomial in the block Chern classes $x^{(p)}_j$, which are the generators of the cohomology ring of the partial flag manifold $H^*(F(n_1,\ldots,n_k);\mathbb{Z})$. In fact, $\pi^*$ embeds $H^*(F(n_1,\ldots,n_k);\mathbb{Z})$ isomorphically onto the subgroup of $H^*(F_n;\mathbb{Z})$ spanned by these block-increasing Schubert polynomials~\cite{Bernstein:1973,Fulton:1997,Manivel:2001}:
\begin{equation}
 \pi^* H^*\bigl(F(n_1,\ldots,n_k);\mathbb{Z}\bigr)
 = \bigoplus_{\substack{w \in S_n \text{ increasing} \\ \text{within each block}}}
   \mathbb{Z}\,\mathfrak{S}_w.
 \label{eq:app_partial_schubert}
\end{equation}
As a check, a permutation that is increasing on each block of size $n_p$ is fixed by choosing which entries belong to each block, giving $n!/(n_1!\cdots n_k!)$ basis elements whose length generating function reproduces the $q$-multinomial Poincaré polynomial $P_{F(n_1,\ldots,n_k)}(t)$ derived above~\cite{Fulton:1997,Manivel:2001}.

Equation~\eqref{eq:app_partial_schubert} gives the exact statement we need for band merging. Consider any forgetful projection $\rho \colon F_{\mathrm{fine}} \to F_{\mathrm{coarse}}$ that merges adjacent band blocks by closing one or more gaps. Every permutation that is increasing on each coarser block of $F_{\mathrm{coarse}}$ is automatically increasing on each finer block of $F_{\mathrm{fine}}$. Because the projection $F_n \to F_{\mathrm{coarse}}$ factors through $\rho $, the pullback $\rho ^*$ maps each Schubert polynomial of $H^*(F_{\mathrm{coarse}};\mathbb{Z})$ to the exact same Schubert polynomial in $H^*(F_{\mathrm{fine}};\mathbb{Z})$. Thus band merging embeds the Schubert basis of $F_{\mathrm{coarse}}$ as a subset of the Schubert basis of $F_{\mathrm{fine}}$.

To see this more concretely, consider the three-band case ($n = 3$, $l = m = 1$) of Sec.~\ref{sec:class_A_cohomology}, where $A \cap B = F(1,1,1)$, $A = F(2,1)$ (blocks $\{1,2\}$ and $\{3\}$), and $B = F(1,2)$ (blocks $\{1\}$ and $\{2,3\}$). Starting from $\mathfrak{S}_{321} = x_1^2 x_2$ and applying $\partial_1$ and $\partial_2$ via Eq.~\eqref{eq:app_schubert_def} yields all $3! = 6$ Schubert polynomials:
\begin{align*}
 \ell(w) = 0:\quad & \mathfrak{S}_{123} = 1 && (\text{in } A \text{ and } B), \\
 \ell(w) = 1:\quad & \mathfrak{S}_{132} = x_1 + x_2 = -x_3 && (\text{in } A), \\
                & \mathfrak{S}_{213} = x_1&& (\text{in } B), \\
 \ell(w) = 2:\quad & \mathfrak{S}_{231} = x_1 x_2 = x_3^2 && (\text{in } A), \\
                & \mathfrak{S}_{312} = x_1^2 && (\text{in } B), \\
 \ell(w) = 3:\quad & \mathfrak{S}_{321} = x_1^2 x_2 = -x_1^2 x_3 && (\text{only in } A \cap B).
\end{align*}
Here we used relations $x_1 + x_2 + x_3 = 0$, $x_1 x_2 = x_3^2$, and $x_1^3 = 0$. In degrees $2$ and $4$, the basis polynomials from $A$ and $B$ are disjoint and exhaust $H^{2i}(F_3;\mathbb{Z})$, giving $H^3(M) = H^5(M) = 0$. In degree $6$, the single remaining basis element $\mathfrak{S}_{321} = -x_1^2 x_3$ generates the torsion-free quotient $H^7(M) \cong \mathbb{Z}$, matching the multigap invariant $\omega_X = a_1^2 b_1$ in notation of Sec.~\ref{sec:class_A_invariants}.

For a general band partition $(l, m)$ in Sec.~\ref{sec:class_A_cohomology}, the Schubert basis of $u^* H^*(A;\mathbb{Z})$ consists of permutations increasing on $\{1,\ldots,l+1\}$ and $\{l+2,\ldots,n\}$, whereas that of $v^* H^*(B;\mathbb{Z})$ consists of permutations increasing on $\{1,\ldots,l\}$ and $\{l+1,\ldots,n\}$. A permutation belonging to both bases must satisfy $w(1) < w(2) < \cdots < w(n)$, leaving only the identity permutation $w = 12\cdots n$ in degree $0$. Therefore, in every positive degree $2i > 0$, $u^* H^{2i}(A;\mathbb{Z})$ and $v^* H^{2i}(B;\mathbb{Z})$ are spanned by disjoint subsets of the $\mathbb{Z}$-basis of $H^{2i}(A \cap B;\mathbb{Z})$. This immediately gives both facts used in Sec.~\ref{sec:class_A_cohomology}: $u^* - v^*$ is injective, and the remaining basis elements (permutations with descents at both indices $l$ and $l + 1$ corresponding to two gaps) directly form a $\mathbb{Z}$-basis of the quotient $H^{2i+1}(M;\mathbb{Z})$ in Eq.~\eqref{eq:A_triple_quotient}, ruling out torsion.

To see how this argument generalizes to higher-order degeneracies, let us return to the example of a fourfold degeneracy in Fig.~\ref{fig:higher_slicing}. Since the middle gap $\delta_{l+1}$ remains open throughout $X$, the two endpoints of $X$ have precisely the Schubert polynomials of $B$ in common, explaining the appearance of $P_B(t)$ in Eq.~\eqref{eq:higher_PX4}. The remaining basis elements of $X$ correspond to permutations with descents at both outer gaps. We need to understand which of these elements also come from $A$. Since the projection from $X$ to $A$ closes the middle gap, these are precisely the permutations without a descent at $l+1$. Thus, after taking the quotient, we are left with permutations having descents at all three internal gaps.

We can now repeat this argument for arbitrary $k$. Recall that at each step of the Mayer--Vietoris calculation in Sec.~\ref{sec:class_A_higher}, the spaces $A$ and $X$ differ only in that one additional gap remains open throughout $X$. In general, there can be several such gaps, which together determine a flag manifold common to all faces of the mapping simplex. Its cohomology forms a direct summand, as can be seen by restricting to any vertex. The remaining basis elements correspond to permutations with descents at all gaps labeling the vertices of the simplex and possibly also at the gaps that remain open throughout the simplex. Since the connecting homomorphism commutes with the pullbacks, the projection from $X$ to $A$ again selects precisely those permutations without a descent at the gap being closed. Consequently, at each step, we quotient out a subset of the $\mathbb{Z}$-basis and raise the degree of the remaining elements by one. Thus, no torsion arises, and after $k-2$ steps we are left with permutations $w$ whose descents occur precisely at the $k-1$ internal gaps, each contributing to degree $2\ell(w)+k-2$, in agreement with Eq.~\eqref{eq:higher_Poincare}.

\section{Free low-degree cohomology of real flag manifolds}
\label{app:real_flag_cohomology}

In this appendix we describe the free cohomology groups of real flag
manifolds up to degree four that are needed for calculations in $\mathrm{AI}$ class.\footnote{For a general treatment of the (co)homology groups of real flag manifolds, see Refs.~\cite{Ehresmann:1937,Kocherlakota:1995,CasianStanton:1999,Matszangosz:2021,Lambert:2024}.} For convenience, we work with real coefficients.  Let
\begin{equation}
 F_{\mathbb R}(n_1,\ldots,n_k)
 =\frac{\mathrm{O}(N)}{\mathrm{O}(n_1)\times\cdots\times \mathrm{O}(n_k)},
 \qquad N=\sum_{i=1}^{k}n_i,
\end{equation}
and let $E_i$ denote its tautological real bundles of ranks $n_i$.

The canonical description of compact homogeneous spaces due to Borel and Cartan gives the rational cohomology of ordinary real partial
flags~\cite{Borel:1953,He:2020}.  It separates the free cohomology into two
parts: an even part generated by Pontryagin classes similarly to Chern classes of complex flag manifolds, and the part captured by an exterior algebra generated by odd classes.  We refer to the odd generators as \emph{winding
classes}.  For lower degrees we consider, the Pontryagin part can contribute
only in degree four, whereas the winding part can contribute only in degree
three. The degree-four classes are given by the first Pontryagin classes $p_1(E_i)$ of the
tautological bundles with $n_i\geq2$.  Since the total sum of tautological bundles forms the trivial bundle,
\begin{equation}
 E_1\oplus\cdots\oplus E_k
 \simeq F_{\mathbb R}\times\mathbb R^N,
\end{equation}
the Whitney sum formula gives the single degree-four relation
\begin{equation}
 p_1(E_1)+\cdots+p_1(E_k)=0,
 \label{eq:real_flag_low_p1_relation}
\end{equation}
where $p_1(E_i)=0$ for $n_i=1$.  Similarly to the complex flag manifolds, there are no
further free generators or relations in this degree.

We now specialize to the flag manifold appearing in the $\mathrm{AI}$
discussion,
\begin{equation}
 X=F_{\mathbb R}(l,1,m).
\end{equation}
There is at most one low-degree winding class.  It has degree three only for
\begin{equation}
 (l,m)=(1,1),\ (2,1),\ (1,2),
\end{equation}
and all other winding classes have degrees higher than four~\cite{He:2020}.

We now describe this degree-three winding class. Consider first the minimal three-band flag $F_{\mathbb R}(1,1,1)$. Choosing a right-handed orthonormal eigenframe $g\in\mathrm{SO}(3)$ leaves only simultaneous sign flips of two eigenvectors as gauge freedom. Lifting further through the double cover $\pi\colon\mathrm{SU}(2)\to\mathrm{SO}(3)$ (with $\mathrm{SU}(2)\cong S^3$) yields
\begin{equation}
 F_{\mathbb R}(1,1,1)
 =\frac{\mathrm{O}(3)}{\mathrm{O}(1)^3}
 \cong\frac{\mathrm{SO}(3)}{D_2}
 \cong\frac{\mathrm{SU}(2)}{\mathsf Q_8},
 \label{eq:real_flag_three_band_quotient}
\end{equation}
where $D_2\cong\mathbb Z_2\times\mathbb Z_2$ is the four-element group of diagonal matrices in $\mathrm{SO}(3)$ and $\mathsf Q_8$ is the eight-element quaternion group. We denote the resulting $8$-to-$1$ quotient map by $p\colon\mathrm{SU}(2)\to F_{\mathbb R}(1,1,1)$. Since $\mathsf Q_8\subset\mathrm{SU}(2)$ acts freely by orientation-preserving right translations, $F_{\mathbb R}(1,1,1)$ is a closed orientable three-dimensional manifold. Its third cohomology group is therefore $\mathbb Z$, generated by the normalized volume form $\omega_X$ satisfying $\int_{F_{\mathbb R}(1,1,1)}\omega_X=1$.

We can construct $\omega_X$ directly from $\mathrm{SU}(2)\cong S^3$. To do that, we start from the standard Maurer-Cartan $3$-form on $\mathrm{SU}(2)$~\cite{Nakahara:2003},
\begin{equation}
 \Omega_3^{\mathrm{SU}(2)}
 =-\frac{1}{24\pi^2}\tr\!\left[(u^{\dagger}\mathrm{d}u)^{\wedge 3}\right],
 \qquad
 \int_{\mathrm{SU}(2)}\Omega_3^{\mathrm{SU}(2)}=1.
 \label{eq:SU2_winding_form}
\end{equation}
Because $\Omega_3^{\mathrm{SU}(2)}$ is invariant under the action of $\mathrm{SU}(2)$, it descends to both $\mathrm{SO}(3)$ and $F_{\mathbb R}(1,1,1)$ under the quotients by $\{\pm I_2\}$ and $\mathsf Q_8$. To express the descended form in terms of $g=\pi(u)\in\mathrm{SO}(3)$, observe that $\pi$ maps the spin-$1/2$ representation $u\in\mathrm{SU}(2)$ to the spin-$1$ representation $g\in\mathrm{SO}(3)$. 

First, we write the matrix Maurer--Cartan $1$-form as
\begin{equation*}
 \theta=-\mathrm{i}\sum_{a=1}^{3}\alpha_a J_a
\end{equation*}
in terms of angular-momentum generators satisfying $[J_a,J_b]=\mathrm{i}\epsilon_{abc}J_c$.
Next, using the antisymmetry of the wedge product and the commutation relations, we obtain
\begin{equation*}
 \tr(\theta^{\wedge 3})
 =\frac{\mathrm{i}}{2}\sum_{a,b,c}\tr\bigl([J_a,J_b]J_c\bigr)\,\alpha_a\wedge\alpha_b\wedge\alpha_c
 =-\Bigl(\sum_{a=1}^{3}\tr(J_a^2)\Bigr)\alpha_1\wedge\alpha_2\wedge\alpha_3.
\end{equation*}
Thus this $3$-form scales with the representation solely through the trace $\tr(J_a^2)$. Comparing spin-$1/2$ [$\tr(J_a^2)=1/2$] with spin-$1$ [$\tr(J_a^2)=2$] representations therefore yields a factor of $4$
\begin{equation}
 \pi^*\!\left(\tr\!\left[(g^T\mathrm{d}g)^{\wedge 3}\right]\right)
 =4\,\tr\!\left[(u^{\dagger}\mathrm{d}u)^{\wedge 3}\right].
 \label{eq:SO3_SU2_MC_ratio}
\end{equation}
Additionally, taking into account the covering degrees ($2$ for $\pi$ and $8=|\mathsf Q_8|$ for $p$), we obtain the normalized volume forms on $\mathrm{SO}(3)$ and $F_{\mathbb R}(1,1,1)$
\begin{equation}
 \Omega_3^{\mathrm{SO}(3)}
 =-\frac{1}{48\pi^2}\tr\!\left[(g^T\mathrm{d}g)^{\wedge 3}\right],
 \qquad
 \omega_X
 =-\frac{1}{12\pi^2}\tr\!\left[(g^T\mathrm{d}g)^{\wedge 3}\right],
 \label{eq:SO3_and_F111_volume_forms}
\end{equation}
where $\omega_X$ reproduces Eq.~\eqref{eq:omega_PT_plus_three} of Sec.~\ref{sec:invariants}. By construction, these forms pull back along $\pi$ and $p$ to $2\,\Omega_3^{\mathrm{SU}(2)}$ and $8\,\Omega_3^{\mathrm{SU}(2)}$, respectively. Thus $\omega_X$ directly measures the winding class, explaining its name. 

Finally, for the four-band flag manifold $F_{\mathbb R}(2,1,1)$, forgetting the splitting of the three-band $(2+1)$ block yields the bundle
\begin{equation}
\mathbb{R}P^{2}\longrightarrow
 F_{\mathbb R}(2,1,1)
 \xrightarrow{\,f\,}F_{\mathbb R}(3,1)
 \cong\mathbb{R}P^{3}\cong\mathrm{SO}(3).
 \label{eq:real_flag_four_band_fibration}
\end{equation}
Because $\mathbb{R}P^{2}$ has vanishing cohomology groups with real coefficients, pullback $f^*$ gives an isomorphism between $H^3(\mathrm{SO}(3);\mathbb R)$ and $H^3\bigl(F_{\mathbb R}(2,1,1);\mathbb R\bigr)$. The degree-three winding class of $F_{\mathbb R}(2,1,1)$ is therefore represented by $f^*\Omega_3^{\mathrm{SO}(3)}$, pulled back from $F_{\mathbb R}(3,1)$ (as used in App.~\ref{app:AI_class}). The case of $F_{\mathbb R}(1,1,2)$ follows by exchanging the outer blocks.

\section{Exactness of Mayer--Vietoris sequence for $\mathrm{AIII}$ class}\label{app:poincare_property_AIII}

In this appendix, we show that the map $H^i(A,\mathbb{Z})\oplus H^i(B,\mathbb{Z})\rightarrow H^i(A\cap B,\mathbb{Z})$ for the double mapping cylinder in class $\mathrm{AIII}$ (Secs.~\ref{sec:AIII_simplest} and~\ref{sec:AIII_4fold}) is injective onto a direct summand for all $i>0$.

\subsection{The relevant spaces and the gluing maps}

Let us recall that the relevant Grassmannian can be identified with the projective complex space as $\mathrm{U}(n)/(\mathrm{U}(1)\times \mathrm{U}(n-1))\simeq \C P^{n-1}.$
The three spaces in the double mapping cylinder are
\be
X=A\cap B=\C P^{n-1}\times \mathrm{U}(n),
\qquad
A=\mathrm{U}(n),
\qquad
B=\C P^{n-1}\times \mathrm{SU}(n).
\ee
Here, $X$ is the middle space, $A$ is the standard classifying space in $\mathrm{AIII}$ class and $B$ describes the stratum with two energies equal to zero.

Since $\C P^{n-1}$ is a complex projective space, each point in $\C P^{n-1}$ is a complex line $L$ in the complex space $\C^n$. Let $P_L$ be the orthogonal projector
onto $L$. We define the following auxiliary operator
\be
h_L(\lambda)=\lambda P_L+(1-P_L),
\qquad
\lambda\in \mathrm{U}(1).
\ee
The operator $h_L(\lambda)$ acts by multiplication by $\lambda$ on vectors in $L$ and by the
identity on the orthogonal space $L^\perp$.\footnote{Such maps were, for example, studied in Refs.~\cite{Yokota:1956,James:1959,James:1976}.} This operator allows us to describe the maps from the middle space $X$ to spaces $A$ and $B$.

The left gluing map is the forgetful projection
\be
u:X\to A,
\qquad
u(L,z)=z,
\ee
where we use that a point in $X$ is described by a pair $(L,z)$,  with $z\in \mathrm{U}(n)$.
In turn, the right gluing map is
\be
v:X\to B,
\qquad
v(L,z)=\bigl(L,h_L((\det z)^{-1})z\bigr),
\ee
where the determinant argument makes the second component lie in $\mathrm{SU}(n)$.

To analyze the homomorphisms between relevant cohomology groups, we introduce one more coordinate
\be
w=h_L((\det z)^{-1})z\in \mathrm{SU}(n),
\ee
which is related to $z$ as
\be
z=h_L(\det z)w.
\ee
Since $\det z\in \mathrm{U}(1)=S^1$, we can rewrite the middle space as
\be
X=\C P^{n-1}\times \mathrm{U}(n)
\simeq
\C P^{n-1}\times \mathrm{SU}(n)\times S^1.
\ee
Denoting the phase in $S^1$ as $\lambda$, the two gluing maps expressed in coordinates $w$ and $\lambda$ become
\be
u(L,w,\lambda)=h_L(\lambda)w.
\ee
and
\be
v(L,w,\lambda)=(L,w).
\ee

Thus $v$ is the projection $\C P^{n-1}\times \mathrm{SU}(n)\times S^1\to \C P^{n-1}\times \mathrm{SU}(n)$, while $u$ multiplies
the $\mathrm{SU}(n)$ coordinate by the phase acting on the line $L$. On the cohomological level, the pullback $v^*$ of the projection map $v$ is simply the inclusion of $H^*(B;\mathbb{Z})$ into $H^*(X;\mathbb{Z})$, and is easy to understand. However, the map $u$ acts in a nontrivial way and can combine classes coming from all the $L$, $w$, and $\lambda$ parts. In the following, we will show that this map indeed generates a nontrivial pullback in cohomology, such that the relevant Mayer--Vietoris maps $H^i(A;\mathbb{Z})\oplus H^i(B;\mathbb{Z})\rightarrow H^i(X;\mathbb{Z})$ are injective onto a direct summand for all $i>0$.

\subsection{Cohomology rings of $\mathrm{U}(n)$ and $\mathrm{SU}(n)$}

To proceed with the calculation of the homomorphisms of cohomology groups induced by attaching maps between strata, we need to first describe the cohomology of the spaces $\mathrm{U}(n)$ and $\mathrm{SU}(n)$. First, we recall the definition of the odd Chern character, which depends on the vector bundle $E$ and its automorphism $\rho$~\cite{Karoubi:1978,Getzler:1993,Prodan:2016}. The Chern character $\operatorname{Ch}_{\rm odd}(E,\rho)$ describes class $\mathrm{AIII}$, where the bundle automorphism is defined between bundles spanned by bands with positive and negative energies.  Sometimes, the bundle notation is omitted when it is not necessary. When the bands are flattened, the automorphism can be represented by a map
$\rho:Y\to \mathrm{U}(n)$, and the odd Chern character is a weighted sum of odd cohomology classes in
$H^{\rm odd}(Y,\mathbb Q)$, which are the winding classes from the perspective of topological band theory.

For $\mathrm{U}(n)$, the components of the odd Chern character (winding classes)
generate its cohomology ring. Specifically, one can choose integral generators
\be
x_{2j-1}\in H^{2j-1}(\mathrm{U}(n),\mathbb Z),
\qquad
j=1,\ldots,n,
\ee
so that
\be
H^*(\mathrm{U}(n),\mathbb Z)
\cong
\Lambda(x_1,x_3,\ldots,x_{2n-1})
\ee
where $\Lambda(x_1,x_3,\ldots,x_{2n-1})$ means antisymmetric algebra over $\mathbb{Z}$ generated by variables $(x_1,x_3,\ldots,x_{2n-1})$, and the universal odd Chern character is
\be
\operatorname{Ch}^{\mathrm{U}(n)}_{\rm odd}
= \sum_{j=1}^{n}
\frac{(-1)^{j-1}}{(j-1)!}\,x_{2j-1}
\quad
\text{in }H^{\rm odd}(\mathrm{U}(n),\mathbb R).
\ee
With this normalization, $x_1$ is the ordinary 1D winding class,
while $x_3,x_5,\ldots,x_{2n-1}$ are the higher winding classes, and the odd Chern character is defined as
\begin{equation}
\operatorname{Ch}_{\rm odd}(E,\rho)=\rho^*\operatorname{Ch}^{\mathrm{U}(n)}_{\rm odd}.
\end{equation}

For $\mathrm{SU}(n)$, the 1D winding class disappears. Specifically, one can consider the inclusion $i:\mathrm{SU}(n)\hookrightarrow \mathrm{U}(n)$. Then $i^*x_1=0$, 
and for $j=2,\ldots,n$, we define $y_{2j-1}=i^*x_{2j-1}$. These classes generate the cohomology ring of $\mathrm{SU}(n)$
\be
H^*(\mathrm{SU}(n),\mathbb Z) \cong \Lambda(y_3,y_5,\ldots,y_{2n-1}).
\ee
In other words, the cohomology ring of $\mathrm{SU}(n)$ is generated by the higher winding classes, with the ordinary 1D winding removed.

\subsection{Tautological line bundle and pullback of $H^{*}(\mathrm{U}(n),\mathbb{Z})$}\label{app:AIII_pullbacks}

Let $\tau\to \C P^{n-1}$
be the tautological line bundle of the Grassmannian $\frac{\mathrm{U}(n)}{\mathrm{U}(1)\times \mathrm{U}(n-1)}\simeq \C P^{n-1}$. The direct (i.e. Whitney) sum of $\tau$ with the tautological bundle $Q\to \C P^{n-1}$ coming from the action of $\mathrm{U}(n-1)$ is trivial
\be
\tau\oplus Q=\C P^{n-1}\times \C^n.
\ee
Let us denote the generator of the second cohomology group of $\C P^{n-1}$ as
\be
\beta=-c_1(\tau)\in H^2(\C P^{n-1},\mathbb Z),
\ee
where we keep the minus sign for convenience.

Now consider the map
\be
\theta:\C P^{n-1}\times S^1\to \mathrm{U}(n),
\qquad
\theta(L,\lambda)=h_L(\lambda),
\ee
which is the automorphism of the trivial bundle $\tau\oplus Q$ acting by multiplication by $\lambda\in S^1\cong\mathrm{U}(1)$ on $\tau$ and as an identity on $Q$.

To evaluate the pullback of cohomology groups along $\theta$, we use the multiplicative property of the odd Chern character~\cite{AtiyahHirzebruch:1961,Karoubi:1978,Melrose:2008}. For complex vector bundles $E$ and $F$ over a common base space and an automorphism $\rho$ of the bundle $F$, the odd Chern character of the tensor product satisfies
\be
\operatorname{Ch}_{\rm odd}(E\otimes F,\,{\rm id}_E\otimes\rho)
=
\operatorname{Ch}(E)\,\operatorname{Ch}_{\rm odd}(F,\rho),
\label{eq:odd_Chern_mixed_product}
\ee
where $\operatorname{Ch}(E)$ is the usual Chern character of $E$.

We apply Eq.~\eqref{eq:odd_Chern_mixed_product} on the base space $\C P^{n-1}\times S^1$, whose points are pairs $(L,\lambda)$ with $L\in\C P^{n-1}$ and $\lambda\in S^1\cong \mathrm{U}(1)$. Take $E=\tau$ to be the line bundle on $\C P^{n-1}\times S^1$ coming from the tautological line bundle on $\C P^{n-1}$, and take $F=(\C P^{n-1}\times S^1)\times\C$ to be the trivial complex line bundle equipped with the automorphism $\rho$ that multiplies the fiber over $(L,\lambda)$ by $\lambda$. Because $F$ is a trivial complex line bundle, tensoring with $F$ leaves $\tau$ unchanged ($\tau\otimes F\cong\tau$), and the product automorphism ${\rm id}_\tau\otimes\rho$ reduces to multiplication by $\lambda$ on each fiber of $\tau$, i.e., $\lambda\,{\rm id}_\tau$. On the trivial line bundle $F$, $\rho$ acts solely through the circle/phase coordinate $\lambda$, so $\operatorname{Ch}_{\rm odd}(F,\rho)$ is determined by the identity map $S^1\to\mathrm{U}(1)$; since this map carries only the ordinary 1D winding class $\sigma\in H^1(S^1,\mathbb{Z})$, we have $\operatorname{Ch}_{\rm odd}(F,\rho)=\sigma$. Equation~\eqref{eq:odd_Chern_mixed_product} therefore gives
\be
\operatorname{Ch}_{\rm odd}(\tau,\lambda\,{\rm id}_\tau)
=
\operatorname{Ch}(\tau)\,\sigma.
\label{eq:odd_Chern_phase_property}
\ee

We can apply this formula to the map $\theta$, which gives
\be
\begin{aligned}
\theta^*\operatorname{Ch}^{\mathrm{U}(n)}_{\rm odd}
&=\operatorname{Ch}_{\rm odd}(\theta)
=\operatorname{Ch}_{\rm odd}(\tau\oplus Q,(\lambda\,{\rm id}_{\tau})\oplus {\rm id}_Q) \\
&=\operatorname{Ch}_{\rm odd}(\tau,\lambda\,{\rm id}_{\tau})+\operatorname{Ch}_{\rm odd}(Q,{\rm id}_Q)
=\operatorname{Ch}(\tau)\,\sigma,
\end{aligned}
\ee
where in the last steps, we use the additivity of the odd Chern character and the trivial action of the automorphism ${\rm id}_Q$.
Since $\operatorname{Ch}(\tau)=e^{c_1(\tau)}=e^{-\beta}$, we get $\theta^*\operatorname{Ch}_{\rm odd}
= e^{-\beta}\sigma$.
Expanding both the odd Chern character of $\mathrm{U}(n)$ and its pullback to $\C P^{n-1}\times S^1$, we obtain
\begin{gather}
e^{-\beta}\sigma
=
\sum_{j=1}^{n}
\frac{(-1)^{j-1}}{(j-1)!}\,
\beta^{j-1}\sigma\\
\operatorname{Ch}_{\rm odd}
=
\sum_{j=1}^{n}
\frac{(-1)^{j-1}}{(j-1)!}\,x_{2j-1}.
\end{gather}
Comparing the terms, we obtain the key identity
\be
\theta^*(x_{2j-1})
=
\beta^{j-1}\sigma,
\qquad
j=1,\ldots,n.
\ee

Although the odd Chern character is defined over real (or rational) coefficients, this formula determines the pullback over integer coefficients as well. Indeed,
\be
H^{2j-1}(\C P^{n-1}\times S^1,\mathbb Z)
=
\mathbb Z\{\beta^{j-1}\sigma\}
\ee
is free of rank one, and the rational coefficient is equal to $1$. Hence the
integral coefficient is also $1$, up to the sign convention for the chosen
generators. In other words, the phase $\lambda$ has ordinary winding class $\sigma$, but because it acts on the moving tautological line $\tau$, it also produces the higher winding classes $\beta^{j-1}\sigma$.

We now apply this result to the map $u:\C P^{n-1}\times \mathrm{SU}(n)\times S^1\to \mathrm{U}(n)$ defined by the formula $u(L,w,\lambda)=h_L(\lambda)w$.
In cohomology, the factor $w\in \mathrm{SU}(n)$ contributes the higher winding classes $
(y_3,y_5,\ldots,y_{2n-1})$, while the factor $h_L(\lambda)$ contributes the tautological-line winding terms $\beta^{j-1}\sigma$.

Since the odd generators of $H^*(\mathrm{U}(n),\mathbb{Z})$ are primitive with respect to
multiplication in $\mathrm{U}(n)$, the two contributions add. Hence, we find
\begin{gather}
    \begin{cases}
    u^*(x_1)=\sigma\\
    u^*(x_{2j-1})=y_{2j-1}+\beta^{j-1}\sigma, \quad j=2,\ldots,n.
    \end{cases}
\end{gather}
The sign of the second term depends on the orientation convention for
$\beta$ and $\sigma$, but the coefficient is $\pm1$. The sign is irrelevant for the injectivity argument below.

In turn, because $v:\C P^{n-1}\times \mathrm{SU}(n)\times S^1\to \C P^{n-1}\times \mathrm{SU}(n)$ is a projection, its pullback is simply the inclusion of cohomology groups
\be
v^*:H^*(\C P^{n-1}\times \mathrm{SU}(n),\mathbb{Z})\hookrightarrow H^*(\C P^{n-1}\times \mathrm{SU}(n),\mathbb{Z})\otimes \Lambda(\sigma).
\ee

\subsection{Injectivity of the Mayer--Vietoris map in cohomology}

We now show directly that the Mayer--Vietoris homomorphism of cohomology groups $H^i(A,\mathbb{Z})\oplus H^i(B,\mathbb{Z})\rightarrow H^i(X,\mathbb{Z})$ is injective onto a direct summand for every $i>0$.

Before proceeding, we recall what are the relevant cohomology rings, which are
\begin{equation}
H^*(A,\mathbb{Z})=H^*(\mathrm{U}(n),\mathbb{Z})
=\Lambda(x_1,x_3,\ldots,x_{2n-1}),
\end{equation}
\begin{equation}
H^*(B,\mathbb{Z})=H^*(\C P^{n-1}\times \mathrm{SU}(n),\mathbb{Z})=\mathbb Z[\beta]/(\beta^n)\otimes\Lambda(y_3,y_5,\ldots,y_{2n-1}),
\end{equation}
and, by the K\"unneth formula,
\begin{equation}
H^*(X,\mathbb{Z})
=
H^*(B\times S^1,\mathbb{Z})
=
H^*(B,\mathbb{Z})\otimes \Lambda(\sigma).
\end{equation}
From the formula it also follows that every cohomology class $\alpha\in H^i(X,\mathbb{Z})$ can be written uniquely as $\alpha=r+t\sigma$ with $r\in H^i(B,\mathbb{Z}),\, t\in H^{i-1}(B,\mathbb{Z})$ and $\sigma\in H^1(S^1,\mathbb{Z}).$

The homomorphism $\Phi: H^i(A,\mathbb{Z})\oplus H^i(B,\mathbb{Z})
\rightarrow
H^i(X,\mathbb{Z})$ of cohomology groups in the Mayer--Vietoris sequence is given by the pullbacks of $u$ and $v$ as $\Phi(a,b)=u^*(a)-v^*(b)$. Since the map $v^*$ is the inclusion of $H^i(B,\mathbb{Z})$, it covers the entire part that does not include $\sigma$ and cannot produce a factor containing $\sigma$. Hence, for $\Phi$ to be injective onto a direct summand for $i>0$, it is enough to show that the $\sigma$-component of $u^*$ maps $H^i(A,\mathbb{Z})$ injectively onto a direct summand of $H^{i-1}(B,\mathbb{Z})\sigma$.

The basis of the cohomology ring $H^*(A,\mathbb{Z})$ in positive degrees consists of monomials $x_I=\prod_{j\in I}x_{2j-1}$ indexed by nonempty subsets $I\subset\{1,\ldots,n\}$. Since the pullback of a cup product is the cup product of the pullbacks, the image of each monomial is $u^*(x_I)=\prod_{j\in I}(y_{2j-1}+\beta^{j-1}\sigma)$, with the convention $y_1=0$. Because $\sigma^2=0$, every nonzero term linear in $\sigma$ has the form $\pm\beta^{k-1}\sigma\prod_{j\in I\setminus\{k\}}y_{2j-1}$ with $k\in I$ (for $1\in I$, only $k=1$ survives since $y_1=0$, and in all cases $0\le k-1<n$ so $\beta^{k-1}\neq 0$). Each such term uniquely remembers the original index set $I$: the power of $\beta$ recovers $k$, while the remaining $y_{2j-1}$ factors recover $I\setminus\{k\}$. Thus the $\sigma$-components of $u^*(x_I)$ for distinct nonempty subsets $I$ are nonempty sums of pairwise disjoint basis monomials of $H^{i-1}(B,\mathbb{Z})\sigma$ with coefficients $\pm 1$. They are therefore linearly independent over $\mathbb{Z}$ and span a direct summand, which means that $\Phi$ is injective onto a direct summand for every $i>0$. Consequently, the cohomological Mayer--Vietoris sequence splits into short exact sequences for all $i>0$, all integral cohomology groups of $M$ are torsion-free.

\section{Calculation of Mayer--Vietoris sequence for $\mathrm{AI}$ class}\label{app:AI_class}

\subsection{Calculation with $\mathbb Z_2$ coefficients}

In this Appendix we calculate the lowest degree homology for the classifying space of triple degeneracy for $\mathrm{AI}$ class.
We start by recalling the homology groups with $\mathbb Z_2$ coefficients, which admit a description similar to that of the $\mathrm{A}$ class. Specifically, it is known that $\mathbb Z_2$ Poincare polynomial of
a real flag manifold is the $q$-multinomial coefficient with $q=t$ \cite{Hatcher}
\be
P^{\mathbb{Z}_2}_{F_{\mathbb R}(n_1,\ldots,n_r)}(t)
=
\frac{[n]!_t}
{[n_1]!_t\cdots [n_r]!_t}.
\ee

For the three real flag manifolds in the double mapping cylinder,
we have the same Poincare polynomials as in $\mathrm{A}$ class, but with variable $t$ instead of $t^2$
\be
P_X(t)
=
\frac{[n]!_t}{[l]!_t[m]!_t},
\quad
P_A(t)
=
\frac{[n]!_t}{[l+1]!_t[m]!_t},
\quad
P_B(t)
=
\frac{[n]!_t}{[l]!_t[m+1]!_t}.
\ee

The maps $u:X\to A,\,
v:X\to B$ are the two projections of real flag manifolds. With $\mathbb Z_2$
coefficients, the same projection argument as in the complex case shows that in the Mayer--Vietoris sequence with $\mathbb Z_2$
coefficients, the first non-zero term appears in degree $4$. Hence one obtains for a Poincaré polynomial
\be
P^{\mathbb{Z}_2}_{M}(t)
=
1+t^4+\mathcal O(t^5).
\ee
Therefore
\be
H_i(M,\mathbb Z_2)=0,
\qquad
0<i<4,
\ee
and
\be
H_4(M,\mathbb Z_2)\cong \mathbb Z_2.
\ee

\subsection{Calculation of the free part}

We continue with the calculation of the free part of the homology group. To do this, it is enough to work with real (equivalently, rational)
coefficients. As in the case of other classes, we will use the cohomology description and the fact that the cohomology groups of the real flag manifolds are largely generated by characteristic classes (App.~\ref{app:real_flag_cohomology}). Specifically, the fourth cohomology group with real coefficients of a real flag manifold is
generated by the first Pontryagin classes of the tautological blocks of rank at
least $2$, subject to the relation that their sum is zero (see App.~\ref{app:real_flag_cohomology}).

We apply this property to the three spaces characterizing the double mapping cylinder
\be
A=F_{\mathbb R}(l+1,m),
\qquad
B=F_{\mathbb R}(l,m+1),
\qquad
X=F_{\mathbb R}(l,1,m).
\ee
Over $X$, the tautological splitting of bands is $E_l\oplus L\oplus E_m=\mathbb R^n$. Since $L$ is a real line bundle, the corresponding Pontryagin class vanishes $p_1(L)=0$. Therefore, for the three spaces in the double mapping cylinder,
\begin{equation}
 H^4(A;\R)
 =
 \begin{cases}
 \R,&m\geq2,\\
 0,&m=1,
 \end{cases}
\qquad\qquad
H^4(B;\R)
 =
 \begin{cases}
 \R,&l\geq2,\\
 0,&l=1,
 \end{cases}
\end{equation}
and
\begin{equation}
H^4(X;\R)
 =
 \begin{cases}
 \R,&l\geq2\ \text{and}\ m\geq2,\\
 0,&\text{otherwise}.
 \end{cases}
 \label{eq:H4_flag_ranks}
\end{equation}

There is one additional low-degree cohomology group.  The free cohomology of a general real flag manifold can contain odd ``winding'' generators in addition to characteristic classes \cite{He:2020}.  For the middle flag $X=F_\R(l,1,m)$, the third cohomology group is
\begin{equation}
 H^3(X;\R)\cong
 \begin{cases}
 \R,&(l,m)=(1,1),(2,1),(1,2),\\
 0,&\text{otherwise}.
 \end{cases}
 \label{eq:H3_middle_low_cases}
\end{equation}
The case $(1,1)$ is the three-band example identified with $S^4$ (see~Sec.~\ref{sec:AI_class_3x3}).  The two cases $(2,1)$ and $(1,2)$ are the additional four-band exceptional cases that should be analyzed separately. We start with the generic higher-dimensional case, where the third cohomological winding class is absent.

\paragraph{Generic case.}

Suppose first that $l,m\geq2$.  Then $H^3(X;\R)=0$.  Let
\begin{equation}
 E_l\oplus L\oplus E_m\simeq X\times\R^n
\end{equation}
be the tautological bundles over $X$.  Since $p_1(L)=0$, the Whitney sum formula together with the naturality property\footnote{Naturality property of the characteristic classes means that $c(f^*E)=f^*c(E)$, for a characteristic class $c$, a map $f:Y\rightarrow X$ and a bundle $E$ over $X$.} of characteristic classes gives
\begin{equation}
 u^*p_1(E_l\oplus L)=p_1(E_l),
 \qquad
 v^*p_1(E_l)=p_1(E_l),
\end{equation}
where the right parts lie in cohomology of $X$ being pullbacks of cohomology of Grassmannians $A$ and $B$.
Equivalently, after choosing generators of the one-dimensional groups in Eq.~\eqref{eq:H4_flag_ranks}, the degree-four cohomology map is described as
\begin{equation}
 H^4(A;\R)\oplus H^4(B;\R)
 \longrightarrow H^4(X;\R),
 \qquad
 (a,b)\longmapsto a-b.
 \label{eq:generic_H4_map}
\end{equation}
Dually, the homology map
\begin{equation}
 H_4(X;\R)
 \longrightarrow
 H_4(A;\R)\oplus H_4(B;\R)
\end{equation}
has image isomorphic to $\R$.  Since $H_3(X;\R)=0$, the homology Mayer--Vietoris sequence gives
\begin{equation}
 H_4(M(l,m);\R)
 \cong
 \frac{\R\oplus\R}{\R}
 \cong\R.
 \label{eq:H4_generic_localized}
\end{equation}

If one of $l,m$ equals $1$ and the other is at least $3$, the same conclusion is even simpler.  For example, if $m=1$ and $l\geq3$, then
\begin{equation}
 H_4(X;\R)=H_4(A;\R)=0,
 \qquad
 H_4(B;\R)\cong\R,
 \qquad
 H_3(X;\R)=0,
\end{equation}
so the Mayer--Vietoris sequence immediately gives
\begin{equation}
H_4(M;\R)\cong\R.
\end{equation}

\paragraph{Exceptional four-band cases $(l,m)=(2,1)$ and $(l,m)=(1,2)$.} Since the two cases are symmetric, we can consider only the case $(l,m)=(2,1)$.
\begin{equation}
 X=F_\R(2,1,1),
 \qquad
 A=F_\R(3,1)\simeq\mathbb{R}P^3,
 \qquad
 B=F_\R(2,2)=\operatorname{Gr}_2(\mathbb R^4).
\end{equation}
In this case
\begin{equation}
 H_3(X;\R)\cong\R,
 \qquad
 H_3(A;\R)\cong\R,
 \qquad
 H_3(B;\R)=0,
\end{equation}
so it is not enough to look only at the map in degree four.  We must show that the map
\begin{equation}
 u_*:H_3(X;\R)\longrightarrow H_3(A;\R)
\end{equation}
is an isomorphism.

A point of the flag manifold $X$ is an orthogonal decomposition of the vector space
\begin{equation}
 \mathbb R^4=E_2\oplus L\oplus E_1,
\end{equation}
and the forgetful map is
\begin{equation}
 u(E_2,L,E_1)=(E_2\oplus L,E_1).
\end{equation}
We can make the identification $A=F_\R(3,1)\simeq \mathbb RP^3$ since $A$ is completely defined by the line $E_1$. Then we choose an orthogonal complex structure
\begin{equation}
 J:\mathbb R^4\longrightarrow\mathbb R^4,
 \qquad
 J^2=-1.
\end{equation}
For every unoriented line $\ell\subset\mathbb R^4$, the line $J\ell$ is orthogonal to $\ell$.  Hence the map
\begin{equation}
 s(\ell)=\bigl((\ell\oplus J\ell)^\perp,J\ell,\ell\bigr)
 \label{eq:section_21}
\end{equation}
defines a continuous section
\begin{equation}
 s:A\longrightarrow X,
 \qquad
 u\circ s=\operatorname{id}_A.
\end{equation}
Therefore
\begin{equation}
 u_*\circ s_*=\operatorname{id}_{H_3(A;\R)},
\end{equation}
and, since both groups are free of rank one, $u_*$ is an isomorphism.

The relevant part of the homological Mayer--Vietoris sequence is now
\begin{equation}
 0=H_4(X;\R)
 \longrightarrow
 0\oplus\R
 \longrightarrow
 H_4(M(2,1);\R)
 \longrightarrow
 \R
 \xrightarrow{\ \simeq\ }
 \R\oplus0.
\end{equation}
Exactness therefore gives
\begin{equation}
 H_4(M(2,1);\R)\cong\R.
 \label{eq:H4_21}
\end{equation}

\paragraph{The minimal case $(l,m)=(1,1)$}

For completeness, the smallest case can also be read directly from the same exact sequence.  Here
\begin{equation}
 A=B=\mathbb{R}P^2,
 \qquad
 X=F_\R(1,1,1)\simeq S^3/\mathsf{Q}_8,
\end{equation}
where $\mathsf{Q}_8$ is the eight-element quaternion group.  Therefore
\begin{equation}
 H_4(A;\R)=H_4(B;\R)=H_4(X;\R)=0,
\end{equation}
while
\begin{equation}
 H_3(X;\R)\cong\R,
 \qquad
 H_3(A;\R)=H_3(B;\R)=0.
\end{equation}
Mayer--Vietoris gives
\begin{equation}
 H_4(M;\R)\cong H_3(X;\R)\cong\R.
\end{equation}
This is the homological version of the identification in the minimal case $M(1,1)\simeq S^4$ (Sec.~\ref{sec:AI_class_3x3}).

Combining all cases, we have proved
\begin{equation}
 H_i(M(l,m);\R)=0,
 \qquad 0<i<4,
\end{equation}
and
\begin{equation}
 H_4(M(l,m);\R)\cong\R
 \label{eq:AI_localized_result}
\end{equation}
for every $l,m\geq1$.

\subsection{Removing possible torsion in degree $4$}

It remains to check that the degree-$4$ group is not
$\mathbb Z\oplus(\mathbb Z_2)^r$ with some extra torsion.

The real flag manifolds have only $\mathbb Z_2$-torsion~\cite{Lambert:2024,Hudson:2024},
\be
H_i(F_{\mathbb R}(n_1,\ldots,n_r);\mathbb Z)
=
\mathbb Z^{\beta_i}\oplus(\mathbb Z_2)^{T_i},
\ee
where $\beta_i$ are Betti numbers and $T_i$ are the ranks of $\mathbb{Z}_2$-torsion.
Moreover, the Mayer--Vietoris sequence for the double mapping cylinder produces no odd torsion in these degrees, so only $2$-primary torsion can appear.\footnote{Formally, we can repeat the calculation of the previous subsection over the
ring $\mathbb{Z}[1/2]$, which eliminates $2$-torsion while preserving any odd
torsion. Because the Pontryagin Whitney sum formula holds identically over $\mathbb{Z}[1/2]$~\cite{MilnorStasheff:1974} (with $p_1$ primitive
over $\mathbb{Z}[1/2]$) and the  section~\eqref{eq:section_21} already splits
over $\mathbb{Z}$, the gluing maps introduce no odd-integer factors, giving
$H_i(M;\mathbb{Z}[1/2])=0$ for $0<i<4$ and
$H_4(M;\mathbb{Z}[1/2])\cong\mathbb{Z}[1/2]$.}

But we already found
\be
H_4(M;\mathbb Z_2)\cong \mathbb Z_2.
\ee
On the other hand, the calculation of the free part gives
\be
H_4(M;\mathbb Z)
=
\mathbb Z\oplus T
\ee
for some finite torsion group $T$. Since
\be
H_3(M;\mathbb Z)=0,
\ee
the universal coefficient theorem gives
\be
H_4(M;\mathbb Z_2)
\cong
H_4(M;\mathbb Z)\otimes \mathbb Z_2.
\ee
If $T$ contained any non-zero $2$-torsion, then the right-hand side would have
dimension larger than $1$ over $\mathbb Z_2$. Since its dimension is exactly
$1$, we must have $T=0$.

Therefore
\be
H_4(M;\mathbb Z)\cong \mathbb Z.
\ee

Combining the previous steps, we obtain
\be
H_i(M;\mathbb Z)=0,
\qquad
0<i<4,
\ee
and the lowest non-trivial homotopy group is
\be
\pi_{4}(M)\cong H_4(M;\mathbb Z)\cong \mathbb Z.
\ee

We have found that the $\mathbb Z_2$-torsion of the real flag manifolds does not produce a lower
topological charge for any splitting of the bands for the triple degeneracy.

\subsection{Normalization of the band invariant}
\label{sec:AI_integral_normalization}

In this section we discuss the normalization of the generator $\omega_M$ of $H^4(M;\mathbb{Z})$
\begin{equation}
 \left\langle f^*\omega_M,[S^4]\right\rangle=1,
 \qquad f:S^4\longrightarrow M,
 \label{eq:AI_unit_meridian}
\end{equation}
when expressing $\omega_M$ in terms of Pontryagin classes. To establish such normalization, we focus on the four-band case. The factor relating this charge to the Pontryagin classes follows from
the integral Mayer--Vietoris sequence. In the four-band case,
$A=\mathbb{R}P^3$, $B=\operatorname{Gr}_2(\R^4)$, and
$X\simeq\mathbb{R}P^3\times\mathbb{R}P^2$. Their integral homology gives
\begin{equation}
 \begin{aligned}
 H_4(X)&=\Z_2,& H_4(A)\oplus H_4(B)&=\Z,\\
 H_3(X)&=\Z\oplus\Z_2,& H_3(A)\oplus H_3(B)&=\Z.
 \end{aligned}
 \label{eq:AI_four_band_integral_groups}
\end{equation}
where the generator of $H_4(A)\oplus H_4(B)$ is the fundamental class of $B$, which we denote as $\nu_B$.
The map out of $H_4(X)$ is zero because its target has no torsion.
In degree three, the section in Eq.~\eqref{eq:section_21} makes the map
onto the free summand surjective, leaving precisely $\Z_2$ as its kernel.
Using $H_4(M(2,1);\Z)=\Z$, exactness therefore reduces the sequence to
\begin{equation}
 0\longrightarrow\Z
 \xrightarrow{\ j_{B*}\ }\Z
 \longrightarrow\Z_2\longrightarrow0,
 \label{eq:AI_integral_normalization_sequence}
\end{equation}
where $\nu_M$ is the primitive four-cycle of $M(2,1)$. Hence
$j_{B*}(\nu_B)=2\nu_M$, with compatible orientations.

The Pontryagin class satisfies $\int_Bp_1(E_2)=1$.
Thus $\omega_{M(2,1)}|_B=2p_1(E_2)$. Passing to real coefficients removes the
$\Z_2$ cokernel in Eq.~\eqref{eq:AI_integral_normalization_sequence}
and hides this factor. The naturality property of the Pontryagin classes, together with another four-band case,
fixes the normalization for every nonminimal $(l,m)$
\begin{equation}
 \left.\omega_M\right|_A=2p_1(E_{l+1}),\qquad
 \left.\omega_M\right|_B=2p_1(E_l).
 \label{eq:AI_charge_restrictions}
\end{equation}

\section{Alexander duality and homology groups of classifying spaces of higher-order degeneracies}\label{app:alexander_duality}

In this appendix, we compute the homology groups of the classifying spaces of higher-order degeneracies in classes $\mathrm{A}$, $\mathrm{AII}$, $\mathrm{AI}$, and $\mathrm{AIII}$ using Alexander duality. This provides an independent check of the Mayer--Vietoris results in Secs.~\ref{sec:class_A}--\ref{sec:class_AIII} and establishes the integral homology groups quoted in Sec.~\ref{sec:AI_higher}.

\subsection{One-point compactification and Alexander duality}

For a maximal degeneracy in a symmetry-constrained matrix space $\mathcal{M}_n$ of real dimension $D$, the defect subspace $\mathcal{M}_{\mathrm{def}}$ consists solely of the zero matrix $H = 0$. Removing this single point immediately shows that the minimal classifying space [such as $M^{(n)}(1, 1)$ in classes $\mathrm{A}$, $\mathrm{AII}$, and $\mathrm{AI}$] retracts onto a $(D - 1)$-dimensional sphere $S^{D-1}$.

A similar direct calculation is possible for an $(n - 1)$-fold degeneracy, and more generally whenever the removed defect space has a known cohomology, by using Alexander duality~\cite{Hatcher}. For any compact subspace $K \subset S^D$ and any coefficient ring $R$, Alexander duality relates the homology of the complement to the cohomology of the removed subspace\footnote{Formally, Alexander duality~\cite{Hatcher} and the suspension isomorphism $\widetilde{H}^{r+1}(\Sigma Y; R) \cong \widetilde{H}^r(Y; R)$ are stated for reduced (co)homology groups $\widetilde{H}_*$ and $\widetilde{H}^*$. Because reduced and usual groups coincide in all strictly positive degrees, in which we are interested, we write the usual groups $H_*$ and $H^*$ throughout this appendix.}
\begin{equation}\label{eq:alexander_duality}
 H_q(S^D \setminus K; R) \cong H^{D - q - 1}(K; R),
 \qquad 0 < q < D - 1.
\end{equation}
When $R = \mathbb{Z}$ and the coefficient ring is clear from context, we suppress $R$.

To apply Eq.~\eqref{eq:alexander_duality} to a classifying space $M = \mathcal{M}_n \setminus \mathcal{M}_{\mathrm{def}}$, we first compactify the linear matrix space $\mathcal{M}_n \cong \mathbb{R}^D$ by adding a point at infinity to form the sphere $S^D = \mathcal{M}_n \cup \{\infty\}$. Removing the defect matrices together with this point leaves the same complement, $M = S^D \setminus K$, where $K = \mathcal{M}_{\mathrm{def}} \cup \{\infty\}$.

The structure of $K$ is especially simple because every defect condition we consider is invariant under overall rescaling $H \mapsto c H$. Geometrically, $\mathcal{M}_{\mathrm{def}}$ is therefore a union of rays emerging from the zero matrix $H = 0$: if we normalize the sum of the energy gaps to $1$, the nonzero defect matrices form a compact space $Y$, and all of $\mathcal{M}_{\mathrm{def}}$ is the cone $(* \leftarrow Y)$ whose apex $*$ is $H = 0$. Adding the point at infinity collapses the outer end to a second apex, turning $K = \mathcal{M}_{\mathrm{def}} \cup \{\infty\}$ into the suspension $\Sigma Y = (* \leftarrow Y \to *)$.

Combining Eq.~\eqref{eq:alexander_duality} with the suspension isomorphism $H^{r+1}(\Sigma Y; R) \cong H^r(Y; R)$ yields the general relation
\begin{equation}\label{eq:alexander_suspension}
 H_q(M; R)
 = H_q\bigl(S^D \setminus \Sigma Y; R\bigr)
 \cong H^{D - q - 1}(\Sigma Y; R)
 \cong H^{D - q - 2}(Y; R)
\end{equation}
for $0 < q < D - 2$. This construction applies across all local AZ symmetry classes; below, we illustrate it on the simplest nontrivial case in classes $\mathrm{A}$, $\mathrm{AII}$, $\mathrm{AI}$, and $\mathrm{AIII}$.

\subsection{Class \texorpdfstring{$\mathrm{A}$}{A}}

In class $\mathrm{A}$, the space $\mathcal{M}_n$ of $n \times n$ traceless Hermitian matrices has real dimension $D = n^2 - 1$. Recall from Sec.~\ref{sec:class_A_higher} that $M^{(k)}(l, m)$ denotes the classifying space of a $k$-fold degeneracy $\lambda_l = \cdots = \lambda_{l+k-1}$ with $l - 1$ bands above and $m - 1$ bands below. Consider an $(n - 1)$-fold degeneracy in $n$ bands, specifically $M^{(n-1)}(2, 1)$ excluding $\lambda_2 = \cdots = \lambda_n$.

The defect locus of $M^{(n-1)}(2, 1)$ consists of all matrices in $\mathcal{M}_n$ with $\lambda_1 \ge \lambda_2 = \cdots = \lambda_n$. It is therefore the cone
\begin{equation*}
 \mathcal{M}_{\mathrm{def}} = \bigl(* \longleftarrow F(1, n - 1)\bigr),
\end{equation*}
where the apex $*$ is the zero-matrix stratum $(n)$ carrying the trivial flag $\mathrm{U}(n)/\mathrm{U}(n)$, and the base of the cone is $Y = F(1, n - 1) \cong \mathbb{C}P^{n-1}$ (obtained by setting the single nonzero gap $\lambda_1 - \lambda_2 = 1$). Adding the point at infinity produces the suspension
\begin{equation*}
 \mathcal{M}_{\mathrm{def}} \cup \{\infty\}
 = \Sigma F(1, n - 1)
 = \bigl(* \longleftarrow F(1, n - 1) \longrightarrow *\bigr).
\end{equation*}
Applying Eq.~\eqref{eq:alexander_suspension} over $\mathbb{Z}$ with $D = n^2 - 1$ gives
\begin{equation*}
 H_q\bigl(M^{(n-1)}(2, 1)\bigr)
 \cong H^{n^2 - q - 3}\bigl(F(1, n - 1)\bigr)
 \cong H_{n^2 - q - 3}\bigl(F(1, n - 1)\bigr),
 \qquad 0 < q < n^2 - 3.
\end{equation*}
In the last step, we used the universal coefficient theorem~\cite{Hatcher}: because the integral homology of the complex flag manifold $F(1, n - 1)$ is finitely generated and torsion-free, its cohomology and homology groups are isomorphic in every degree. Rephrasing this result in terms of Poincaré polynomials yields
\begin{equation}\label{eq:Adual_n-1}
 P_{M^{(n-1)}(2, 1)}(t)
 = 1 + t^{n^2 - 3}\Bigl[P_{F(1, n - 1)}(t^{-1}) - 1\Bigr].
\end{equation}

As an explicit check, consider the triple degeneracy in four bands ($n = 4$, $k = 3$), corresponding to $M^{(3)}(2, 1)$. From the Mayer--Vietoris formula Eq.~\eqref{eq:pp_triple} (see Sec.~\ref{sec:class_A_cohomology}), the left-hand side of Eq.~\eqref{eq:Adual_n-1} is
\begin{equation*}
 P_{M^{(3)}(2, 1)}(t) = 1 + t^7 + t^9 + t^{11}.
\end{equation*}
On the other hand, Eq.~\eqref{eq:pp_flags} gives $P_{F(1, 3)}(t) = 1 + t^2 + t^4 + t^6$, so the right-hand side of Eq.~\eqref{eq:Adual_n-1} evaluates to
\begin{equation*}
 1 + t^{13}\bigl(t^{-2} + t^{-4} + t^{-6}\bigr) = 1 + t^7 + t^9 + t^{11},
\end{equation*}
in exact agreement.

\subsection{Class \texorpdfstring{$\mathrm{AII}$}{AII}}

In class $\mathrm{AII}$, traceless $n \times n$ quaternionic Hermitian matrices (describing $2n \times 2n$ Kramers-degenerate Hamiltonians) form a real vector space of dimension $D = 2n^2 - n - 1$. The construction proceeds in the same way as in class $\mathrm{A}$, with complex flag manifolds replaced by quaternionic partial flag manifolds $F(n_1, \ldots, n_r) = \mathrm{Sp}(n)/[\mathrm{Sp}(n_1) \times \cdots \times \mathrm{Sp}(n_r)]$, whose integral homology is again finitely generated and torsion-free.

For the $2(n - 1)$-fold degeneracy of the lower $n - 1$ Kramers pairs, with classifying space $M^{(n-1)}(2, 1)$, the defect locus is the cone over the quaternionic projective space $F(1, n - 1) \cong \mathbb{H}P^{n-1}$. Applying Eq.~\eqref{eq:alexander_suspension} over $\mathbb{Z}$ with $D = 2n^2 - n - 1$ gives
\begin{equation*}
 H_q\bigl(M^{(n-1)}(2, 1)\bigr)
 \cong H_{2n^2 - n - q - 3}\bigl(F(1, n - 1)\bigr),
 \qquad 0 < q < 2n^2 - n - 3.
\end{equation*}
In terms of Poincaré polynomials, this relation reads
\begin{equation}\label{eq:Adual_n-1_AII}
 P_{M^{(n-1)}(2, 1)}(t)
 = 1 + t^{2n^2 - n - 3}\Bigl[P_{F(1, n - 1)}(t^{-1}) - 1\Bigr].
\end{equation}

As an explicit check, consider the sixfold degeneracy of three Kramers pairs in a model of four Kramers pairs ($n = 4$, $k = 3$), corresponding to $M^{(3)}(2, 1)$. From Eqs.~\eqref{eq:quater_flags} and~\eqref{eq:M3_Poincare_AIII}, the left-hand side of Eq.~\eqref{eq:Adual_n-1_AII} is
\begin{equation*}
 P_{M^{(3)}(2, 1)}(t) = 1 + t^{13} + t^{17} + t^{21}.
\end{equation*}
On the other hand, Eq.~\eqref{eq:quater_flags} gives $P_{F(1, 3)}(t) = 1 + t^4 + t^8 + t^{12}$, so the right-hand side of Eq.~\eqref{eq:Adual_n-1_AII} evaluates to
\begin{equation*}
 1 + t^{25}\bigl(t^{-4} + t^{-8} + t^{-12}\bigr) = 1 + t^{13} + t^{17} + t^{21},
\end{equation*}
confirming Eq.~\eqref{eq:Adual_n-1_AII}.

\subsection{Class \texorpdfstring{$\mathrm{AI}$}{AI}}\label{app:alexander_AI}

We now apply Eq.~\eqref{eq:alexander_suspension} both over $\mathbb{Z}_2$ and over $\mathbb{Z}$ to an $(n - 1)$-fold degeneracy in $n \times n$ traceless real symmetric matrices (supporting Sec.~\ref{sec:AI_higher}). The matrix space $\mathcal{M}_n^{\mathbb{R}}$ has real dimension $D = n(n + 1)/2 - 1$. For the $(n - 1)$-fold degeneracy $\lambda_2 = \cdots = \lambda_n$, with classifying space $M^{(n-1)}(2, 1)$, the defect locus is the cone over the real projective space $F_{\mathbb{R}}(1, n - 1) \cong \mathbb{R}P^{n-1}$. Adding the point at infinity turns the removed subspace into the suspension $\Sigma \mathbb{R}P^{n-1}$.

Over $\mathbb{Z}_2$, the universal coefficient theorem gives $H^r(\mathbb{R}P^{n-1}; \mathbb{Z}_2) \cong H_r(\mathbb{R}P^{n-1}; \mathbb{Z}_2)$ without any torsion degree shift. Equation~\eqref{eq:alexander_suspension} over $\mathbb{Z}_2$ therefore yields
\begin{equation}\label{eq:Adual_n-1_AI_Z2_hom}
 H_q\bigl(M^{(n-1)}(2, 1); \mathbb{Z}_2\bigr)
 \cong H^{D - q - 2}\bigl(\mathbb{R}P^{n-1}; \mathbb{Z}_2\bigr)
 \cong H_{D - q - 2}\bigl(\mathbb{R}P^{n-1}; \mathbb{Z}_2\bigr)
\end{equation}
for $0 < q < D - 2$. Since $D - 2 = n(n + 1)/2 - 3$, Eq.~\eqref{eq:Adual_n-1_AI_Z2_hom} takes the same Poincaré-polynomial form as Eqs.~\eqref{eq:Adual_n-1} and~\eqref{eq:Adual_n-1_AII}:
\begin{equation}\label{eq:Adual_n-1_AI}
 P^{\mathbb{Z}_2}_{M^{(n-1)}(2, 1)}(t)
 = 1 + t^{\frac{n(n+1)}{2} - 3}\Bigl[P^{\mathbb{Z}_2}_{F_{\mathbb{R}}(1, n - 1)}(t^{-1}) - 1\Bigr],
\end{equation}
where $P^{\mathbb{Z}_2}_{F_{\mathbb{R}}(1, n - 1)}(t) = 1 + t + \cdots + t^{n-1}$ by Eq.~\eqref{eq:AI_Z2_flag_poincare}. Setting $k = n - 1$, the lowest nontrivial power on the right-hand side of Eq.~\eqref{eq:Adual_n-1_AI} is $(D - 2) - (n - 1) = k(k + 1)/2 - 2 = d(k)$, matching Eq.~\eqref{eq:AI_higher_Z2_poincare} of the main text.

As an explicit check, consider the triple degeneracy in four bands ($n = 4$, $k = 3$, $D = 9$), corresponding to $M^{(3)}(2, 1)$. From Eq.~\eqref{eq:AI_Z2_flag_poincare}, the relevant flag polynomials are
\begin{align*}
 P^{\mathbb{Z}_2}_{F_{\mathbb{R}}(2,1,1)}(t) &= 1 + 2t + 3t^2 + 3t^3 + 2t^4 + t^5, \\
 P^{\mathbb{Z}_2}_{F_{\mathbb{R}}(3,1)}(t) &= 1 + t + t^2 + t^3, \qquad
 P^{\mathbb{Z}_2}_{F_{\mathbb{R}}(2,2)}(t) = 1 + t + 2t^2 + t^3 + t^4.
\end{align*}
Substituting these into the double-mapping-cylinder formula Eq.~\eqref{eq:AI_Z2_triple_poincare} gives
\begin{equation*}
 P^{\mathbb{Z}_2}_{M^{(3)}(2, 1)}(t) = 1 + t^4 + t^5 + t^6.
\end{equation*}
On the other hand, the right-hand side of Eq.~\eqref{eq:Adual_n-1_AI} evaluates to
\begin{equation*}
 1 + t^7\bigl(t^{-1} + t^{-2} + t^{-3}\bigr) = 1 + t^4 + t^5 + t^6,
\end{equation*}
in exact agreement.

Because $\mathbb{Z}_2$ coefficients ignore orientability, Eq.~\eqref{eq:Adual_n-1_AI} does not distinguish whether the lowest integral homology group $H_{d(k)}\bigl(M^{(k)}(2, 1); \mathbb{Z}\bigr)$ is $\mathbb{Z}$ or $\mathbb{Z}_2$. Applying Eq.~\eqref{eq:alexander_suspension} directly over $\mathbb{Z}$ resolves this distinction:
\begin{equation}\label{eq:Adual_n-1_AI_Z}
 H_q\bigl(M^{(n-1)}(2, 1); \mathbb{Z}\bigr)
 \cong H^{D - q - 2}\bigl(\mathbb{R}P^{n-1}; \mathbb{Z}\bigr),
 \qquad 0 < q < D - 2.
\end{equation}
Recall that for $r > 0$, the integral cohomology $H^r(\mathbb{R}P^{n-1}; \mathbb{Z})$ equals $\mathbb{Z}_2$ for even $r$ between $2$ and $n - 1$, equals $\mathbb{Z}$ when $r = n - 1$ and $n$ is even, and vanishes otherwise~\cite{Hatcher}. Setting $k = n - 1$, the lowest nontrivial degree $q = d(k)$ corresponds to the top degree $r = k$, yielding
\begin{equation*}
 H_{d(k)}\bigl(M^{(k)}(2, 1); \mathbb{Z}\bigr)
 \cong H^k(\mathbb{R}P^k; \mathbb{Z})
 \cong \begin{cases}
  \mathbb{Z}, & k \text{ odd}, \\
  \mathbb{Z}_2, & k \text{ even},
 \end{cases}
\end{equation*}
which directly exhibits the odd/even parity noted in Sec.~\ref{sec:AI_higher}. Specifically, Eq.~\eqref{eq:Adual_n-1_AI_Z} gives the positive-degree integral homology groups
\begin{align*}
 H_4\bigl(M^{(3)}(2, 1); \mathbb{Z}\bigr) &\cong \mathbb{Z}, &
 H_8\bigl(M^{(4)}(2, 1); \mathbb{Z}\bigr) &\cong \mathbb{Z}_2,
\end{align*}
for $n = 4$ and $n = 5$, respectively.

\subsection{Class \texorpdfstring{$\mathrm{AIII}$}{AIII}}

In class $\mathrm{AIII}$, the $2n \times 2n$ Hamiltonians are parametrized by an unconstrained complex $n \times n$ off-diagonal block, so the matrix space has real dimension $D = 2n^2$. Because a $2k$-fold zero-energy degeneracy ($1 \le k \le n$) is pinned at $E = 0$, there is no band block below the degeneracy, leaving only $m - 1 = n - k$ spectator positive-energy levels ($n = k + m - 1$). Adapting the notation $M^{(k)}(l, m)$ to this one-sided spectrum, we denote the classifying space of a $2k$-fold zero-energy degeneracy in $2n \times 2n$ Hamiltonians by $M^{(k)}(m)$. In particular, $M^{(n)}(1) \simeq S^{2n^2 - 1}$ is the minimal model, while $M^{(n-1)}(2)$ is the classifying space of a $2(n - 1)$-fold zero-energy degeneracy with one extra pair of bands.

For $M^{(n-1)}(2)$ ($n \ge 2$), the defect locus consists of matrices $q \in \mathbb{C}^{n \times n}$ with $\operatorname{rank} q \le 1$, which forms the cone
\begin{equation*}
 \mathcal{M}_{\mathrm{def}} = \bigl(* \longleftarrow G(n - 1; 1)\bigr),
\end{equation*}
where the apex $*$ is $q = 0$ and the base of the cone is the rank-$1$ stratum of Sec.~\ref{sec:AIII_attached} (obtained by setting the single nonzero singular value to $1$):
\begin{equation*}
 G(n - 1; 1)
 = \frac{\bigl[\mathrm{U}(n)/\mathrm{U}(n - 1)\bigr] \times \bigl[\mathrm{U}(n)/\mathrm{U}(n - 1)\bigr]}{\mathrm{U}(1)}
 = \frac{S^{2n-1} \times S^{2n-1}}{\mathrm{U}(1)}.
\end{equation*}
Adding the point at infinity produces the suspension
\begin{equation*}
 \mathcal{M}_{\mathrm{def}} \cup \{\infty\}
 = \Sigma G(n - 1; 1)
 = \bigl(* \longleftarrow G(n - 1;1) \longrightarrow *\bigr).
\end{equation*}

Projecting onto the first factor (modulo the diagonal $\mathrm{U}(1)$ phase) expresses $G(n - 1; 1)$ as an $S^{2n-1}$-bundle over $F(1, n - 1) \cong \mathbb{C}P^{n-1}$. Since $\dim_{\mathbb{R}} \mathbb{C}P^{n-1} = 2n - 2 < 2n$, the Euler class of this $S^{2n-1}$-bundle vanishes identically in $H^{2n}(\mathbb{C}P^{n-1}; \mathbb{Z}) = 0$. By the Gysin exact sequence~\cite{Hatcher,BottTu:1982}, the integral (co)homology of $G(n - 1; 1)$ is therefore finitely generated and torsion-free, with the same Poincaré polynomial as the product $F(1, n - 1) \times S^{2n-1}$:
\begin{equation}\label{eq:AIII_G_n-1_1_poincare}
 P_{G(n-1; 1)}(t)
 = P_{F(1, n - 1)}(t)\, P_{S^{2n-1}}(t)
 = \bigl(1 + t^2 + \cdots + t^{2n-2}\bigr)\bigl(1 + t^{2n-1}\bigr).
\end{equation}

Applying Eq.~\eqref{eq:alexander_suspension} over $\mathbb{Z}$ with $D = 2n^2$ and using the universal coefficient theorem for the torsion-free space $G(n - 1; 1)$, we obtain
\begin{equation*}
 H_q\bigl(M^{(n-1)}(2)\bigr)
 \cong H_{2n^2 - q - 2}\bigl(G(n - 1;1)\bigr),
 \qquad 0 < q < 2n^2 - 2.
\end{equation*}
In terms of Poincaré polynomials, this relation becomes
\begin{equation}\label{eq:Adual_n-1_AIII}
 P_{M^{(n-1)}(2)}(t)
 = 1 + t^{2n^2 - 2}\Bigl[P_{G(n-1; 1)}(t^{-1}) - 1\Bigr].
\end{equation}
Since the highest power in Eq.~\eqref{eq:AIII_G_n-1_1_poincare} is $(2n - 2) + (2n - 1) = 4n - 3$, the lowest nontrivial power in Eq.~\eqref{eq:Adual_n-1_AIII} is $(2n^2 - 2) - (4n - 3) = 2(n - 1)^2 - 1$. Setting $k = n - 1$, this gives $H_{2k^2 - 1}\bigl(M^{(k)}(2); \mathbb{Z}\bigr) \cong \mathbb{Z}$ (with all lower positive-degree groups vanishing) for every $k \ge 1$, in agreement with the expectation in Sec.~\ref{sec:AIII_higher}.

As an explicit check, consider the fourfold zero-energy degeneracy in a six-band model ($n = 3$, $k = 2$, $D = 18$), corresponding to $M^{(2)}(2)$ (whose stratification diagram is shown in Fig.~\ref{fig:Lambda_4_strata_6bands}). Evaluating the full Mayer--Vietoris formula Eq.~\eqref{eq:poincare_M_Aiii} in Sec.~\ref{sec:AIII_4fold} yields the left-hand side
\begin{equation*}
 P_{M^{(2)}(2)}(t) = 1 + t^7 + t^9 + t^{11} + t^{12} + t^{14}.
\end{equation*}
On the other hand, Eq.~\eqref{eq:AIII_G_n-1_1_poincare} gives $P_{G(2; 1)}(t) = (1 + t^2 + t^4)(1 + t^5) = 1 + t^2 + t^4 + t^5 + t^7 + t^9$, so the right-hand side of Eq.~\eqref{eq:Adual_n-1_AIII} evaluates to
\begin{equation*}
 1 + t^{16}\bigl(t^{-2} + t^{-4} + t^{-5} + t^{-7} + t^{-9}\bigr)
 = 1 + t^7 + t^9 + t^{11} + t^{12} + t^{14},
\end{equation*}
in exact agreement.

\end{appendix}

\bibliography{bib}

\end{document}